\documentclass{aa}

\usepackage{graphicx}
\usepackage{txfonts}
\usepackage{hyperref}
\usepackage{xspace}
\usepackage{xcolor}
\usepackage{placeins}
\newcommand\gaia{\textit{Gaia}\xspace}
\newcommand\gdr[1]{\gaia~DR#1}
\newcommand\gbp{\ensuremath{G_{\rm BP}}\xspace}
\newcommand\grp{\ensuremath{G_{\rm RP}}\xspace}
\newcommand\grvs{\ensuremath{G_{\rm RVS}}\xspace}
\newcommand\teff{\ensuremath{T_{\rm eff}}\xspace}
\newcommand\logg{\ensuremath{\log g}\xspace}
\providecommand{\kms}{\,\ensuremath{\mathrm{km\,s^{-1}}}\xspace}
\providecommand{\mas}{\,\ensuremath{\mathrm{mas}}\xspace}
\providecommand{\masyr}{\,\ensuremath{\mathrm{mas\,yr^{-1}}}\xspace}
\providecommand{\muas}{\,\ensuremath{\mu\textnormal{as}}\xspace}

\newcommand\secref[1]{Sect.~\ref{#1}}
\newcommand\figref[1]{Fig.~\ref{#1}}
\newcommand\figureref[1]{Figure~\ref{#1}}

\newcommand\tabref[1]{Table~\ref{#1}}
\newcommand\new[1]{#1}
\makeatletter
\DeclareRobustCommand*{\fieldName}[1]{%
  \begingroup\@fieldName\scantokens{\texttt{#1}\noexpand}\endgroup}
\begingroup\lccode`\~=`\_\relax
   \lowercase{\endgroup\def\@fieldName{\catcode`\_=\active \let~\_}}
\makeatother

\begin{document}

\title{\textit{Gaia}\ Data Release 4}
\subtitle{Catalogue validation}

\author{
C.~Fabricius\inst{\ref{inst:ieec},\ref{inst:iccub},\ref{inst:fqa}}\corrauth{claus@fqa.ub.edu},
C.~Babusiaux\inst{\ref{inst:IPAG}} \email{carine.babusiaux@univ-grenoble-alpes.fr},
X.~Luri\inst{\ref{inst:ieec},\ref{inst:iccub},\ref{inst:fqa}}\email{xluri@fqa.ub.edu},
M.~Manteiga\inst{\ref{inst:cigus}}\email{minia.manteiga@udc.es},
T.~Muraveva\inst{\ref{inst:bologna}}\email{tatiana.muraveva@inaf.it},
C.~Reyl\'e\inst{\ref{inst:utinam}}\email{celine@obs-besancon.fr},
F.~Spoto\inst{\ref{inst:cfa}}\email{federica.spoto@cfa.harvard.edu},
A.~Vallenari\inst{\ref{inst:padova}}\email{antonella.vallenari@inaf.it},
%
%
F.~Anders\inst{\ref{inst:fqa},\ref{inst:iccub},\ref{inst:ieec}}\email{fanders@fqa.ub.edu},
T.~Antoja\inst{\ref{inst:fqa},\ref{inst:iccub},\ref{inst:ieec}}\email{tantoja@fqa.ub.edu},
F.~Arenou\inst{\ref{inst:UNIDIA},\ref{inst:LIRA}}\email{Frederic.Arenou@obspm.fr},
C.~Boeche\inst{\ref{inst:padova}}\email{corrado.boeche@inaf.it},
D.~Bossini\inst{\ref{inst:UNIpadova}}\email{diego.bossini@inaf.it},
G.~Busso\inst{\ref{inst:ioa}}\email{giorgia@ast.cam.ac.uk},
J.~M.~Carrasco\inst{\ref{inst:fqa},\ref{inst:iccub}}\email{carrasco@fqa.ub.edu},
F.~Figueras\inst{\ref{inst:fqa},\ref{inst:iccub},\ref{inst:ieec}}\email{cesca@fqa.ub.edu},
A.~Garcia-Serrano\inst{\ref{inst:ieec},\ref{inst:iccub},\ref{inst:fqa}}\email{agarcias@icc.ub.edu},
A.~Garofalo\inst{\ref{inst:bologna}}\email{alessia.garofalo@inaf.it},
\'O.~Jim\'enez-Arranz\inst{\ref{inst:lund}}\email{oscar.jimenez_arranz@fysik.lu.se},
C.~Jordi\inst{\ref{inst:ieec}}\email{carme@fqa.ub.edu},
I.~N.~Kallimanis\inst{\ref{inst:padova}, \ref{inst:UNIpadova}}\email{ioannis.kallimanis@inaf.it},
G.~Lecoutre\inst{\ref{inst:utinam}}\email{gautier.lecoutre@univ-fcomte.fr},
A.~Masip\inst{\ref{inst:dapcom},\ref{inst:iccub},\ref{inst:ieec}}\email{amasip@fqa.ub.edu},
A.~Mohandasan\inst{\ref{inst:utinam}}\email{anjana.mohandasan@univ-fcomte.fr},
L.~Monti\inst{\ref{inst:bologna}}\email{lorenzo.monti@inaf.it},
P.~Ramos\inst{\ref{inst:naoj}}\email{pau.ramos@nao.ac.jp},
A.~C.~Robin\inst{\ref{inst:utinam}}\email{annie.robin@obs-besancon.fr},
M.~Romero-G\'omez\inst{\ref{inst:ieec},\ref{inst:iccub},\ref{inst:fqa}}\email{mromero@fqa.ub.edu},
L.~Sairam\inst{\ref{inst:ioa}}\email{ls2071@cam.ac.uk},
M.~Sch\"olch\inst{\ref{inst:ieec},\ref{inst:iccub},\ref{inst:fqa}}\email{marie.schoelch@fqa.ub.edu},
M.~Semczuk\inst{\ref{inst:ieec},\ref{inst:iccub},\ref{inst:fqa}}\email{msemczuk@fqa.ub.edu},
M.~Weiler\inst{\ref{inst:ieec},\ref{inst:iccub},\ref{inst:fqa}}\email{mweiler@fqa.ub.edu},
A.~\v{Z}upi\'c\inst{\ref{inst:udc},\ref{inst:citic}}\email{azupic@icc.ub.edu}
}

\institute{
Institut d'Estudis Espacials de Catalunya (IEEC), Esteve Terradas 1, 08860 Castelldefels, Spain
\label{inst:ieec}
\and
Institut de Ci\`{e}ncies del Cosmos (ICCUB), Universitat  de  Barcelona  (UB), Mart\'{\i} i  Franqu\`{e}s  1, 08028 Barcelona, Spain
\label{inst:iccub}
\and
Departament de F\'{\i}sica Qu\`{a}ntica i Astrof\'{\i}sica (FQA), Universitat de Barcelona (UB), Mart\'{\i} i Franqu\`{e}s 1, 08028 Barcelona, Spain
\label{inst:fqa}
\and
Univ. Grenoble Alpes, CNRS, IPAG, 38000 Grenoble, France
\label{inst:IPAG}
\and
CIGUS CITIC, Department of Nautical Sciences and Marine Engineering, University
 of A Coru\~na, Paseo de Ronda 51, 15071, A Coru\~na, Spain
\label{inst:cigus}
\and
INAF - Osservatorio di Astrofisica e Scienza dello Spazio di Bologna, via Piero Gobetti 93/3, 40129 Bologna,  Italy                                        
\label{inst:bologna}
\and
Universit\'e Marie et Louis Pasteur, CNRS, Observatoire des Sciences de l’Univers THETA Franche-Comt\'e Bourgogne, Institut UTINAM, Observatoire de Besan\c{c}on, BP~1615, 25010 Besan\c{c}on Cedex, France
\label{inst:utinam} 
\and
Harvard-Smithsonian Center for Astrophysics, 60 Garden St., MS 15, Cambridge, MA 02138, USA\label{inst:cfa}
\and
INAF, Osservatorio Astronomico di Padova, Vicolo Osservatorio, Padova, I-35131, Italy
\label{inst:padova}
\and UNIDIA, Observatoire de Paris, Universit\'{e} PSL, CNRS, 5 Place Jules Janssen, 92190 Meudon, France\label{inst:UNIDIA}
\and
LIRA, Observatoire de Paris, Universit\'{e} PSL, Sorbonne
Universit\'{e}, Universit\'{e} Paris Cit\'{e}, CY Cergy Paris
Universit\'{e}, CNRS, 5 Place Jules Janssen, 92190 Meudon, France
\label{inst:LIRA}
\and
Universit\`a di Padova, Dipartimento di Fisica e Astronomia G. Galilei, Padova, Italy
\label{inst:UNIpadova}
\and
Institute of Astronomy, University of Cambridge, Madingley Road, Cambridge CB30HA, United Kingdom
\label{inst:ioa}
\and
Lund Observatory, Division of Astrophysics, Department of Physics, Lund University, Box 43, 22100 Lund, Sweden
\label{inst:lund}
\and
DAPCOM Data Services, Vilabella 5-7, 08500 Vic (Barcelona), Spain
\label{inst:dapcom}
\and
National Astronomical Observatory of Japan, 2-21-1 Osawa, Mitaka, Tokyo 181-8588, Japan
\label{inst:naoj}
\and
Universidade da Coru\~na (UDC), Department of Computer Science and Information Technologies, Campus de Elvi\~na s/n, 15071, A Coru\~na, Galicia, Spain
\label{inst:udc}
\and
CIGUS CITIC, Centre for Information and Communications Technologies Research, Universidade da Coru\~na, Campus de Elvi\~na s/n, 15071 A Coru\~na, Galicia, Spain
\label{inst:citic}
}

   \date{ }

\abstract
{The fourth \gaia data release consists of more than a hundred tables produced by a dozen pipelines and is therefore of high complexity. Before publication, these data have undergone a dedicated, transversal validation process providing crosschecks between pipelines.}
{The aim of this paper is to demonstrate the strengths and limitations of the data found during this process and to provide recommendations for its usage.}
{The validation includes an analysis of the completeness of the catalogue and of its contents in order to detect anomalies, either individual errors or statistical properties, and also uses comparisons to external data and to models. The methods used to study the properties of accuracy and precision of the data are described and their results discussed.  Particular emphasis is given to the caveats and limitations for the statistical use of the data in scientific exploitation.}
{The completeness has increased significantly with respect to \gdr{3} in terms
of angular resolution, and the magnitude limit for full astrometric solutions
is well beyond 20\,mag except in extremely dense areas. The release includes
a fraction of bad or spurious data, but also the means to extract samples of 
high purity. 
\new{
The astrometric validation reveals a tendency towards underestimated uncertainties and a systematic shift towards smaller parallax values. In photometry, some inconsistencies between spectra and broad-band photometry are found towards the faint end. Extinction estimates also show a tendency towards higher values than expected.
}

 }{} 


   \titlerunning{\textit{Gaia}\ DR4 -- Catalogue validation}
   \authorrunning{C. Fabricius et al.}

   \maketitle
\nolinenumbers

\section{Introduction}

The \gaia space telescope \citep{2016A&A...595A...1G} was scanning the
sky from mid 2014 to early 2025, determining astrometric and photometric data,
as well as low dispersion spectra for 2000 million sources, including stars,
solar system objects, galaxies, and quasars, and on top, high dispersion spectra and
radial velocities for the brighter sources.  The data analysis covers not only
the basic data but also determines orbits, variability, 
astrophysical parameters, and chemical abundances for stars, the properties of extra-galactic sources, etc.

The \gaia data release number 4 \citep{DR4-DPACP-297}, or \gdr{4},
covers the first 5.5 years of data collection and thereby the full,
nominal mission. It has therefore the ambition to cover everything, i.e.\ the
detailed results from all data analysis pipelines. Compared to \gdr{3}
\citep{DR3-DPACP-185}, the release now includes the astrometric,
photometric, and spectroscopic epoch data, and it includes all 2793 million
detected sources, i.e.\ also the ones with very few observations and the ones
that were later deemed spurious.

The main table, \texttt{gaia\_source}, only includes sources meeting certain
quality criteria and therefore only contains 2000 million sources.  
It is now generated through a consolidation process, where the best astrometric
solution, the best photometry, etc. is selected for each source among the
properties measured/inferred by different pipelines analysing each given
source.

Each pipeline is doing its own validation before delivering data for the
release and using its own internal data model. The aim of the present paper is
to show the results of a more transversal validation looking at the data
already converted to the final data model, and which are present in the tables
ready to be released, and comparing results from different pipelines for the
same source.

\gdr{4} comprises 122 tables with a total of more than 4500 columns, and some
tables contain more than a hundred thousand million rows.  The general
validation presented in this work is not intended to cover each end every
field, but focuses on tables and fields of more general interest, and gives
weight to situations where the transversality is especially relevant, the
product of each pipeline already being thoroughly validated internally by the
pipeline owner.

\section{Gaia data processing\label{sec:process}}

\begin{figure*}
  \sidecaption
  \includegraphics[width=12cm]{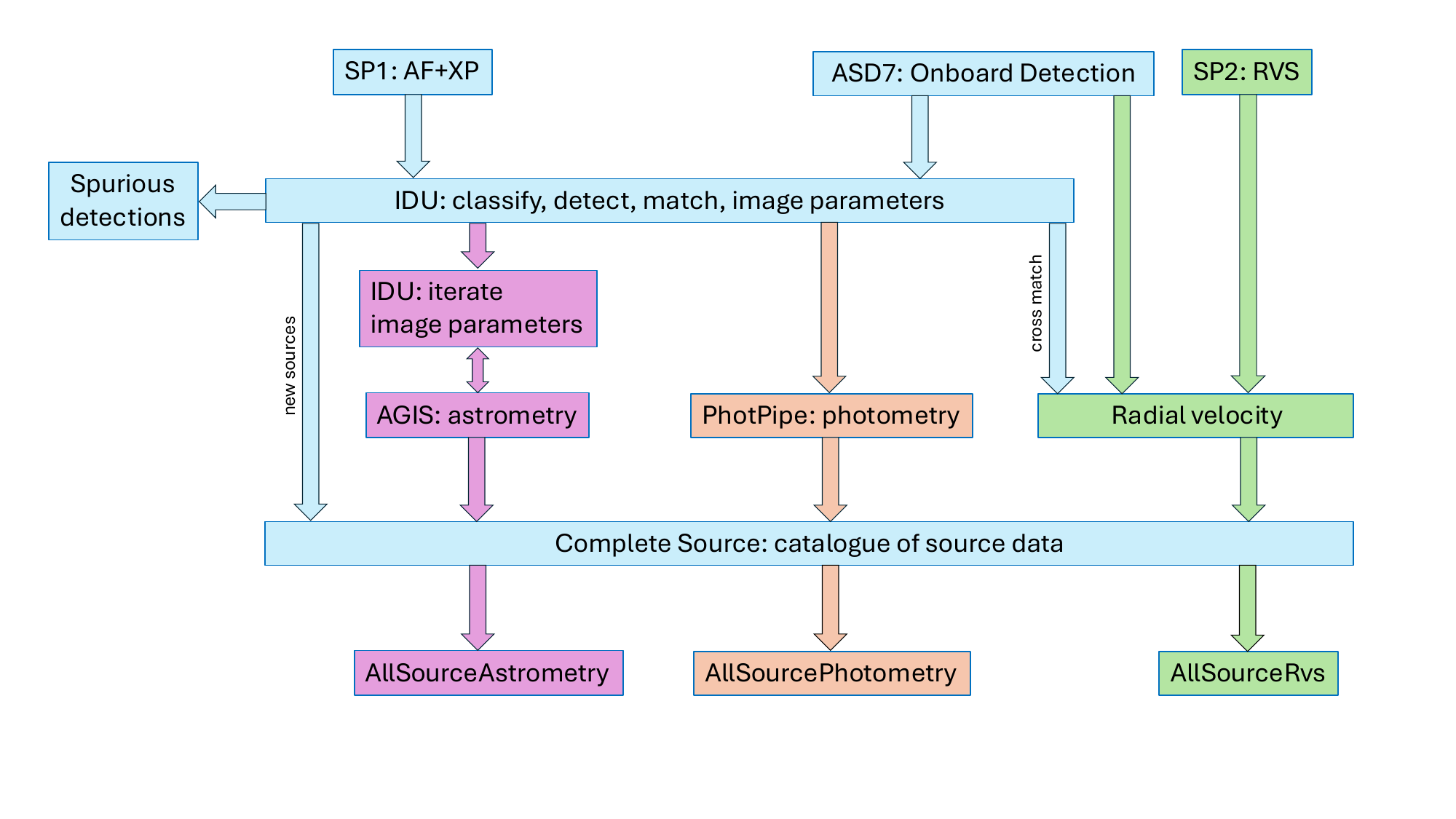}
  \caption{Schematic view of the data flow for the main pipelines.
  Telemetry packages (SP1, ASD7, SP2) are turned into useful image parameters
  and cross-matches in IDU, which are subsequently analysed in the astrometric,
  photometric and other pipelines, and the new source solutions will update
  the Complete Source catalogue. The published 
  \fieldName{all_source_astrometry}, \fieldName{all_source_photometry}, 
  \fieldName{all_source_rvs} tables contain all solutions -- good and bad --
  from the Complete Source.}
  \label{fig:dataflow}
\end{figure*}

The \gaia instrument consists of two telescopes arranged perpendicularly
to the \gaia spin axis and with a common focal plane. During the spin
period of six hours, the telescopes cover partly overlapping great-circle
bands, 0.7\degr\ wide, at the same time as the axis precesses 1\degr.  A star
image will drift through the focal plane in a bit more than one minute,
crossing a sky mapper (SM) CCD, nine CCDs in the astrometric field (AF), a blue
(BP) and red (RP) spectrophotometer, and -- when eligible -- also three radial
velocity spectrometer (RVS) CCDs. On an average day this will amount to
70\,million focal plane transits. 

Most of the \gaia CCDs are not read out completely, but only for small
windows centred on the expected position of the star, where the prediction is
based on the detection in the sky mappers, which are the only CCDs read out
fully. This arrangement helps reducing the data flow and keeping the readout
noise low.  An overview of the \gaia instrument, the way observations
were acquired and the strategy for sending data to ground can be found in
\cite{2026gdr4.reptE...1D}. 

\subsection{The core pipelines\label{sec:cpipe}}

The backbone of the data processing consists of four core pipelines: the
intermediate data update, IDU \citep{2026dr4reptE...3C}, analysing the raw CCD
data from \gaia; the astrometric global iterative solution, AGIS
\citep{DR4-DPACP-208}, doing the core astrometric solution; the photometric
pipeline,
PhotPipe \citep{2026dr4reptE...5B}, taking care of the photometry and low-dispersion spectra; and finally
the pipeline for radial velocity and high-dispersion spectra \citep{2026dr4reptE...6S}.  The data flow is
illustrated in Fig.~\ref{fig:dataflow}.  The data from the spacecraft arrives
in telemetry packets (SP1, ASD7, SP2) and must first go through several initial
steps, not shown in the figure.  Early in a processing cycle, IDU 
will identify spurious detections,
typically from spikes around bright sources, which are consequently not
processed any further.  IDU will then analyse the AF windows, identifying one
or more `peaks', i.e.\ stellar images, and derive their transit times and
fluxes. This whole set of detections is then cross-matched for the whole
mission duration, and groups (or `clusters') of transit peaks are each
associated with a source.  This may be a source already known in the source
list, or a new source created based on the result of the cross-match. For close
pairs of sources, \gaia may resolve them as separate peaks in some transits,
but not in others, depending on the scanning direction.  Peaks that are matched
to more than one source are flagged as `blended' and will often have image
parameters, i.e.\ transit time and flux, of poor quality.

Once the cross-matches are established, they remain unchanged for the whole
processing cycle. For transits identified with sources from the previous
cycle, colours from that cycle will be available. Using these colours, IDU will
derive new image parameters for all transits, and these
parameters are then fed into the various pipelines as illustrated in the
figure. The pipelines will also use the first solution from the main astrometric
pipeline (AGIS) when predicting the location of sources within the windows.

In the case of AGIS, several iterations are
carried out, feeding new astrometric parameters back to the IDU calibrations
and the image parameter determination. This is very beneficial for the
astrometry, and it is possible because AGIS is a relatively fast process.
However, this also means that the final astrometric solution will be slightly
different from the one used by the other pipelines, but the differences are
nearly always too small to be relevant for the other pipelines. Another risk
is that peaks that were marginally detected in the first IDU run may no longer
be found in later runs, or new peaks will turn up. This can lead to
inconsistencies between epoch data from AGIS compared to epoch data from other
pipelines.

The internal source list (`Complete Source') contains the updated source data for all
the 2793 million sources identified by IDU, and the full list is published, no
matter the quality of the solutions, in the tables
\fieldName{all_source_astrometry}, \fieldName{all_source_photometry}, and
\fieldName{all_source_rvs}. The Complete Source was initialised before the
start of the mission from an Initial Gaia Source List based on existing
sky surveys, and as of \gdr{4} only little more than 50\,000 sources remain in
Complete Source with their original data. These data are most likely wrong, and
the sources were not confirmed by AGIS. They are a tiny fraction of the 484
million sources in \fieldName{all_source_astrometry} that are flagged as
spurious.

\subsubsection{\new{The colour parameters}} 

\new{When deriving image parameters, IDU needs the source colour in order to
select an appropriate \new{point spread function} (PSF) or \new{line spread function} (LSF) model \citep{DR4-DPACP-195}. The colour
parameter used is the effective wavenumber, $\nu_{\rm eff}$, derived from the
XP spectra in the previous cycle (DR3). The value used is recorded in
\texttt{gaia\_source} as \texttt{nu\_eff\_used\_in\_astrometry} with a default
of $1.43\,\mu{\rm m}^{-1}$.}

\new{In order to take residual chromaticity effects into account, and to handle
sources with no known colour, AGIS includes a \texttt{pseudocolour} as an
unknown in addition to position, parallax, and proper motion, thus providing
six parameters. This pseudo-colour is normally in good agreement with the
$\nu_{\rm eff}$ used in IDU.  There is also a tight relation between $\nu_{\rm
eff}$ and $G_{\rm BP}-G_{\rm RP}$, but the former is more convenient when
modelling chromatic effects.}

\subsection{The object pipelines\label{sec:opipe}}

Several pipelines are dedicated to finding additional information for the
sources from Complete Source. This includes characterising light-curves,
deriving astrophysical parameters, and classifications and studying non-single
star source models. None of these pipelines intend to introduce additional
sources, and the several dozen tables they produce, fit directly into the
\fieldName{all_source}-tables.

The source environment analysis (SEAPipe), cf.\ \cite{DR4-DPACP-283}, takes a
fresh look at the window samples for each source, known as the parent source,
and while it uses the IDU calibrations, it does not use the image parameters.
Processing on a source by source basis, rather than the transit by transit
basis of IDU, it has the potential to resolve close source pairs, and find
astrometric and photometric parameters for each component.  The challenge is to
avoid systematic differences relative to AGIS and PhotPipe.  Because it
introduces new components, it cannot use the source identifiers
(\texttt{source\_id}) from Complete Source. The latter are multiples of 128,
and the SEAPipe components get identifiers adding 1, 3, 5, etc.\ to the
\fieldName{source_id} of the parent source, always producing an odd number.

The \gaia observational strategy comes short in the densest fields. To fill out
the gaps, and to estimate the general completeness, a special set of SM
observations were acquired. As mentioned, the SM CCDs are read out fully, but
the data are not transmitted to ground. An exception was established for nine
specific fields, so that the SM data were not lost whenever these fields were
observed. The SM CCDs have less resolution and higher readout noise than the AF
CCDs, but this still constitutes a valuable dataset, and the results of the
data processing are given in the \fieldName{crowded_field_source} table.  The
service-interface-function crowded field pipeline (SIF CF), cf.\
\cite{DR4-DPACP-204}, is independent and
uses its own \fieldName{source_id}s. They are even numbers, just as the
Complete Source, but recognisable through the coding of bits 32-34\footnote{({source\_id}\ $>>32$) \& 7 = 6.}.

A dedicated effort was also required to cover the brightest stars, which
normally go undetected due to the massive saturation they produce in the SM.
Sets of windows were commanded from ground in dedicated campaigns,
relying on the predictability of the \gaia scanning law. The results are in the
\fieldName{bright_source_astrometry} table, which -- by construction -- offers
no photometry.

Solar system objects (SSOs) are in a first instance processed by IDU as any
other object and will typically create a new Complete Source \new{entry} in each transit.
The resulting sources are flagged in \fieldName{all_source_astrometry} as
SSOs and spurious. The SSO transits are processed in dedicated SSO pipelines
producing several SSO tables, cf.\ \secref{sec:sso}.

A special pipeline is dedicated to looking for candidate gravitational lenses.
It works directly from the onboard detections, circumventing IDU processes
completely. The resulting tables are discussed in \secref{sec:eo}.

Finally, higher level pipelines study the interstellar medium, and the total
Galactic extinction, combining data from many sources.

\subsection{Gaia source table\label{sec:gs}}

In previous data releases, the \fieldName{gaia_source} table provided the
results contained in Complete Source, but only for sources meeting certain
quality criteria. In \gdr{4}, the ambition is to publish everything, and that
has led to the \fieldName{all_source}-tables. At the same time, we now have
substantial results from the non-single star processes, from SEAPipe and from
the SIF CF analysis. This has given rise to the idea of a consolidated
\fieldName{gaia_source}, still with only results of certain quality, but taking
the best solution for every source and thereby mixing the results of several
pipelines. Users preferring the single-pipeline approach, can easily build
their own traditional \fieldName{gaia_source} by joining several tables. An
example of how to do that is provided in Appendix A of \cite{DR4-DPACP-297}.

Mixing several pipelines, that do not even have common source identifiers, is
highly non-trivial. A source in \fieldName{gaia_source} may carry information
from Complete Source, like radial velocity or colour, identified through the
corresponding \fieldName{source_id}, but the astrometry could come from SEAPipe
or the SIF CF, using different identifiers. In \fieldName{gaia_source}, we
therefore have both the Complete Source identifier, when relevant, and the
identifier from the table providing the astrometry.  There is a similar
identifier for the photometry, which, however, is redundant in \gdr{4}.

\section{Catalogue completeness}\label{sec:complete}

The completeness of \gdr{4} can be studied in several ways, e.g.\ in terms of
angular resolution, of magnitude range in areas of different density or
comparing to the expectations from galaxy models. Another factor to take into
account is that the \texttt{gaia\_source} table will -- by construction -- in
certain situations refrain from including valid data.

\subsection{Completeness in angular separation}

\begin{figure}[ht!]
   \centering
   \includegraphics[width=0.9\hsize]{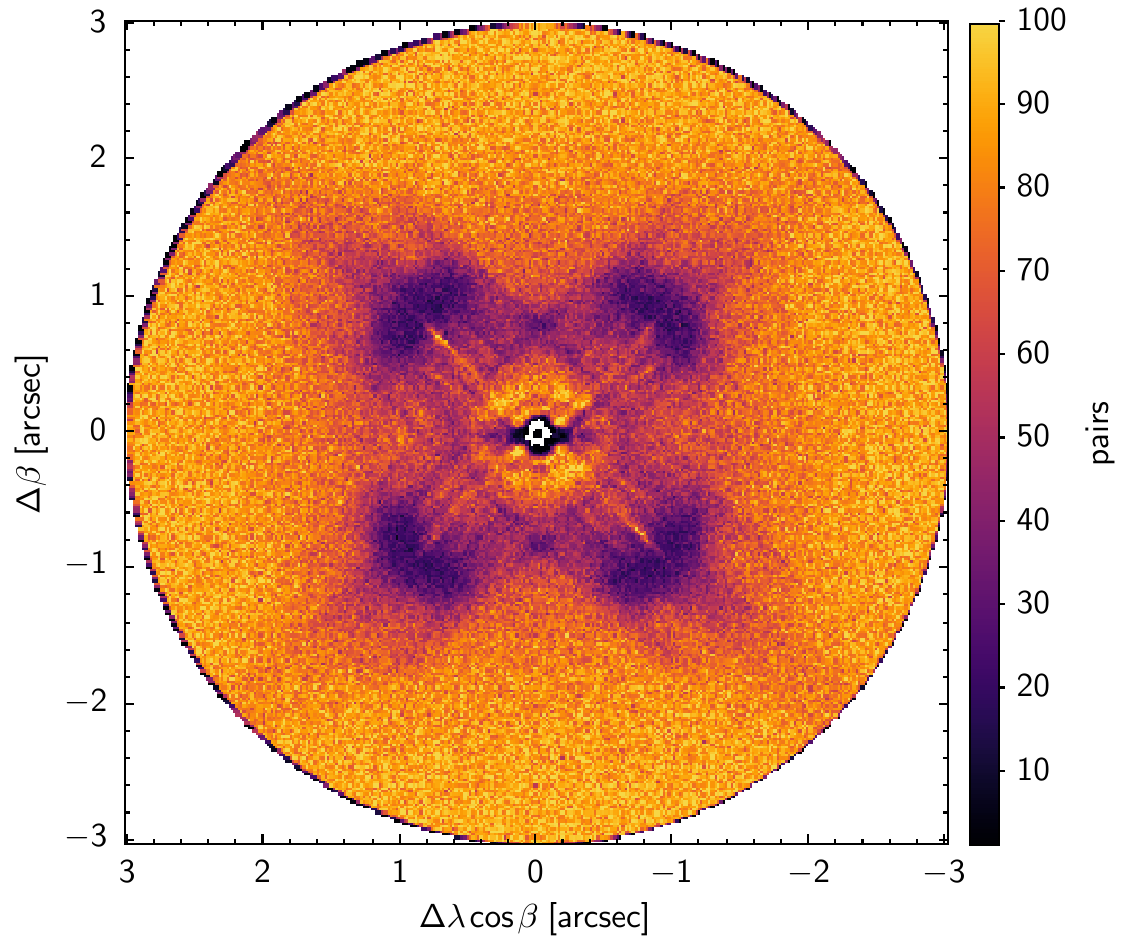}
   \includegraphics[width=0.9\hsize]{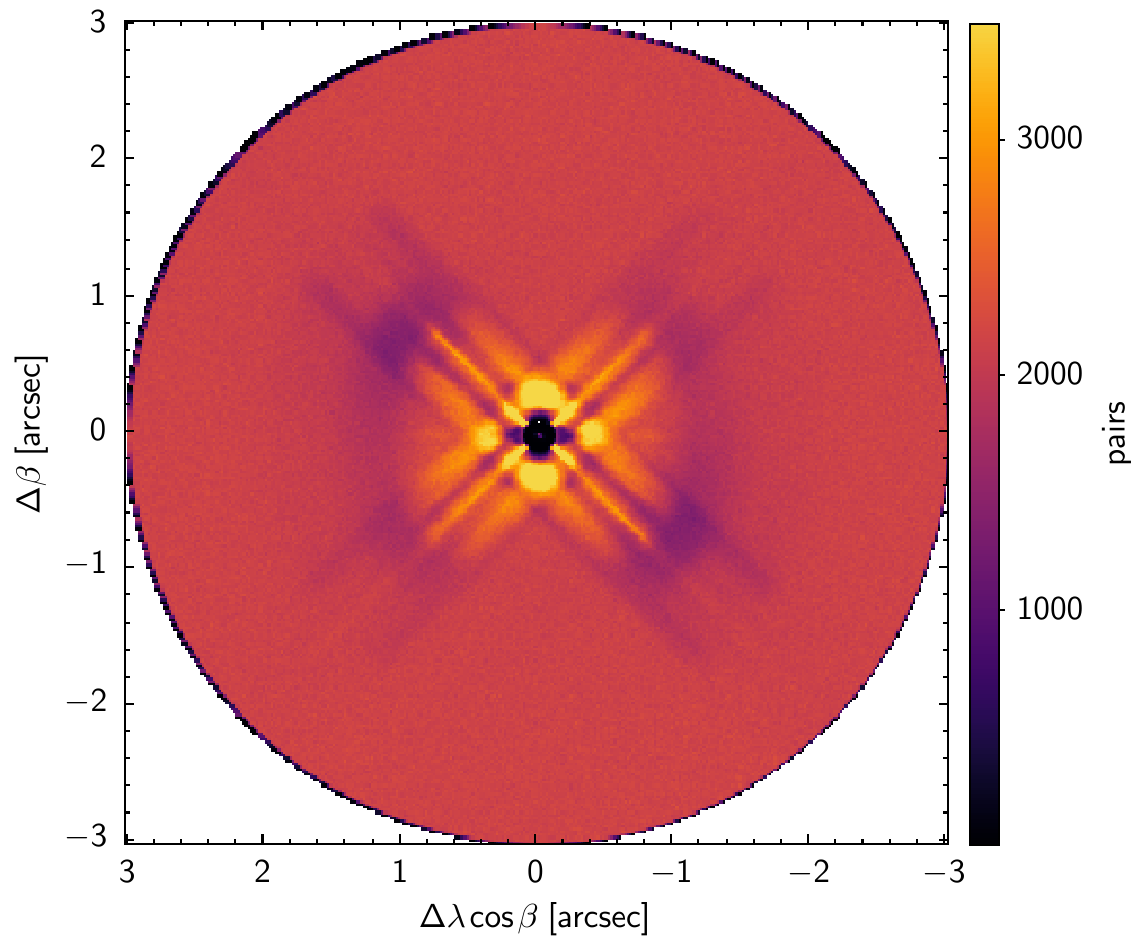}
   \includegraphics[width=0.9\hsize]{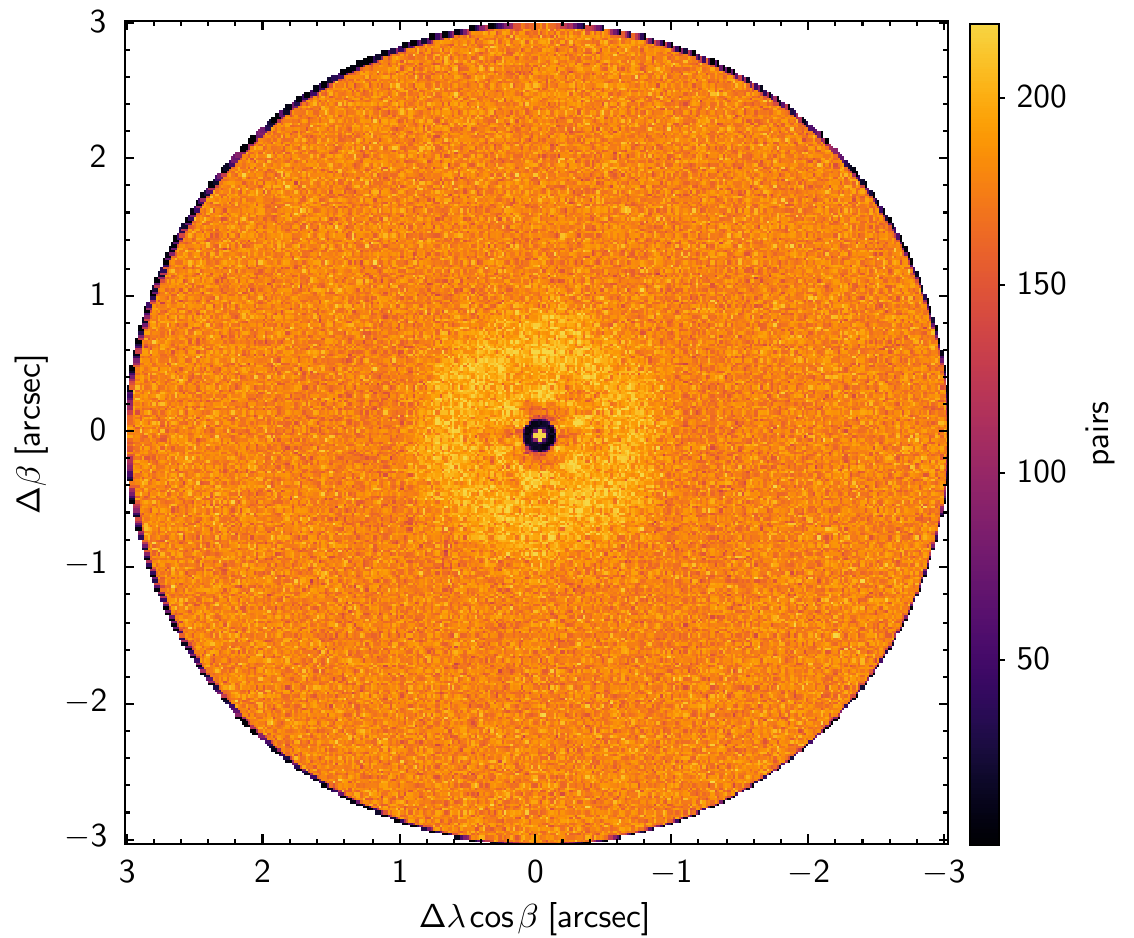}
   \caption{Density of fainter neighbour sources in \texttt{gaia\_source} 
      considering only sources with a full astrometric solution. The 
      relative positions of the sources are expressed in ecliptic coordinates.
      {\em Top:} neighbours to sources of intermediate brightness 
      ($G$: 13--16) in the ecliptic plane; 
      {\em Middle:} neighbours to sources fainter than $G=16$\,mag 
      in the ecliptic plane; 
      {\em Bottom:} neighbours to sources fainter than $G=16$\,mag 
      at the south ecliptic pole.}
   \label{fig:pair_diagram}
\end{figure}

A simple way to check the angular resolution of \gaia is to look at the
distribution of distances between neighbouring sources. We will here look at
sources from \texttt{gaia\_source} with full astrometric solutions, i.e.\
including parallax and proper motion, considering different ecliptic latitudes
and different ranges of brightness. 

The ecliptic latitude is important because
the scanning law is defined in terms of the ecliptic, and the condition that
the spin axis is always at an angle of 45\degr\ to the Sun. This means that the
great circle of the scan is always inclined at least 45\degr\ with respect to
the ecliptic. For a source near the ecliptic, the distribution of scan angles
is therefore highly non-uniform and with preferred values near 45\degr. On the
other hand, at the ecliptic poles, the scan angle has no preferred direction.

The source brightness is also important because brighter sources ($G < 16$\,mag)
are assigned wider observation windows on-board than fainter sources, viz.\
1\farcs1 vs.\ 0\farcs7. These wider windows more easily prevent neighbour
sources from having complete windows of their own.

These effects can be seen in \figref{fig:pair_diagram}, where the top panel
shows the density of neighbours to brighter sources in a belt of ecliptic
latitude below 5\degr, while the middle panel shows neighbours to fainter
sources in the same belt. The brighter sources create blind spots at distances
around one arcsecond in the diagonal directions, while these spots are much
shallower around the fainter sources. The faint sources, however, show a
diagonal pattern of over-densities in the central region, suggesting the
presence of artefacts. The lower panel also shows neighbours to faint sources,
but in a 5\degr\ radius around the south ecliptic pole, including parts of the 
LMC. Here the distribution is very uniform, as expected from the more uniform
coverage of scan angles. Common for all three cases is the presence of 
a modest number of very close neighbours, i.e.\ at separations below
0\farcs12. 
\new{These are duplicated sources which failed to
be removed from \texttt{gaia\_source} before its publication.
For the catalogue as a whole, there are less than 120\,000 of these very close source pairs, so only
0.01\% of the catalogue sources are affected
by duplication. All but one involve astrometry from SIF CF or SEAPipe, and
none of them are pairs of AGIS sources. The one exception is an AGIS-NSS pair separated 115\,mas.}

A presentation of the distinction between unresolved, blended, multi-peak, and isolated AGIS solutions using wide binaries is available in \cite{DR4-DPACP-234}. 

\subsection{Dense areas}

\begin{figure}[ht!]
   \centering
   \includegraphics[width=\hsize]{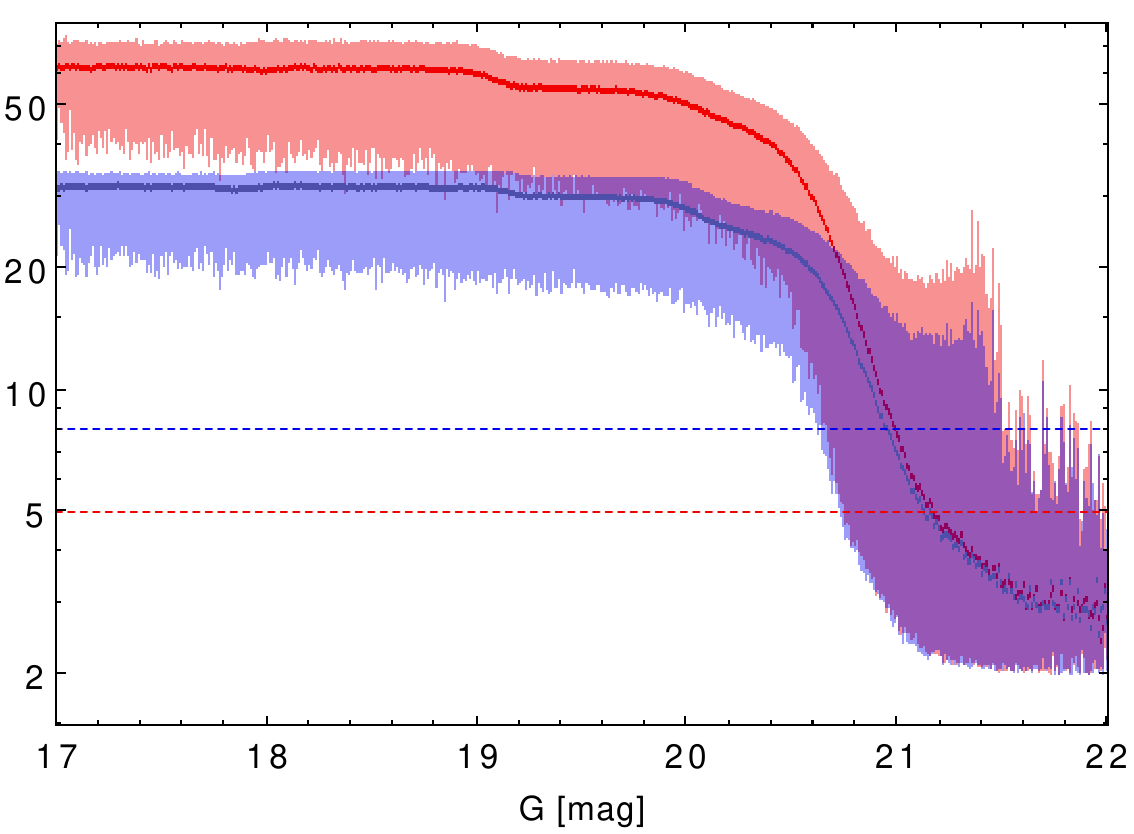}
   \includegraphics[width=\hsize]{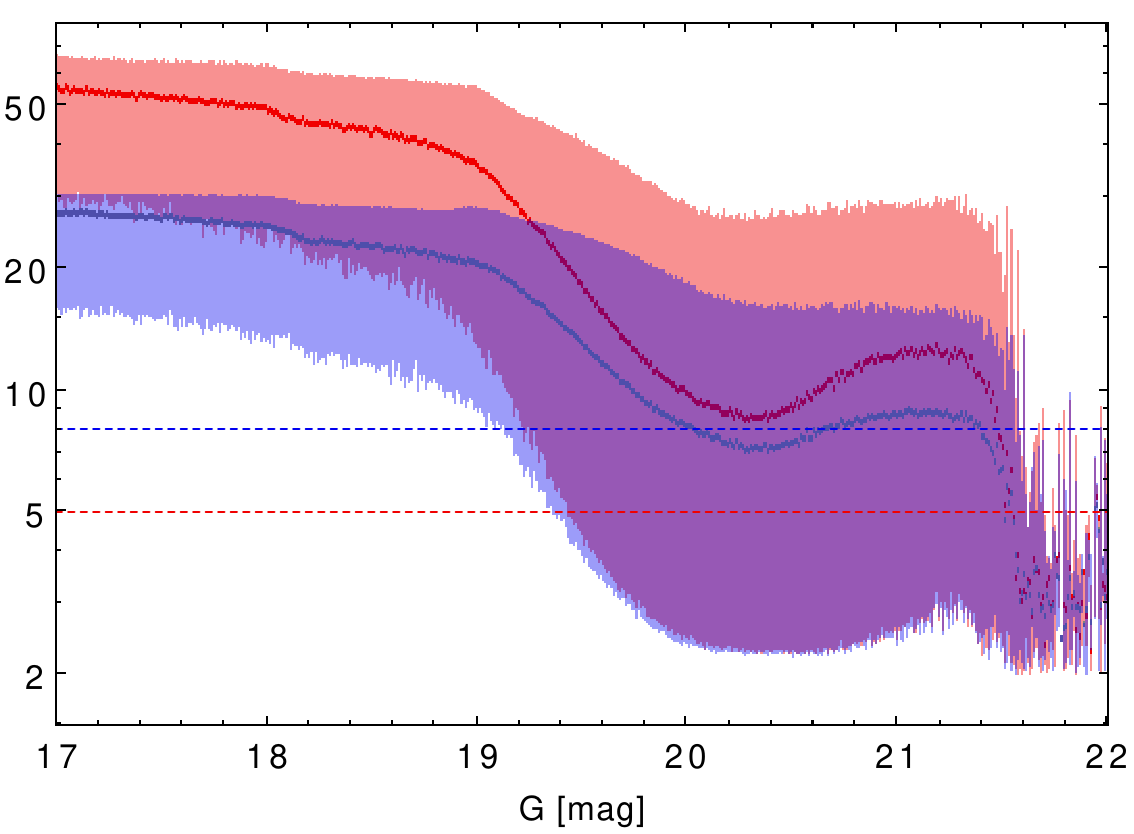}
   \caption{Median number of transits (red) and visibility periods (blue)
   in \texttt{all\_source\_astrometry} either eligible for \texttt{gaia\_source}
   or only discarded because they had very few transits. The shaded areas
   cover percentiles 3 to 97. For clarity, a random number between 0 and 1 has 
   been added.
   The dashed lines show the thresholds of 5 transits for inclusion in
   \texttt{gaia\_source} and 8 visibility periods for having a 6p solution.
      {\em Top:} a dense area at $(l, b) = (330\degr, -4\degr)$;
      {\em Bottom:} an area in Baade's window.}
   \label{fig:dense_areas}
\end{figure}

In dense areas, not all sources can have a useful observation in each transit,
and especially the fainter sources may never reach the required minimum of
transits (5) for entering \texttt{gaia\_source}, or the required minimum of
\texttt{visibility\_periods\_used} (8) for an astrometric solution that
includes parallax and proper motion.  \figureref{fig:dense_areas} shows the
number of valid transits and valid visibility periods, versus magnitude, in two
dense fields. In the top panel a dense field and in the bottom an area
in Baade's window, i.e.\ a very dense field. The number of observations is fairly stable until we reach
a turn-off magnitude where the number begins to drop steeply.  It seems clear
from the figure that we can maintain a sufficiently high level of observations
until about $G = 20.6$\,mag in the dense case, and until about $G = 19.2$\,mag
for a field as dense as Baade's window.

\begin{figure}
    \centering
    \includegraphics[width=\hsize]{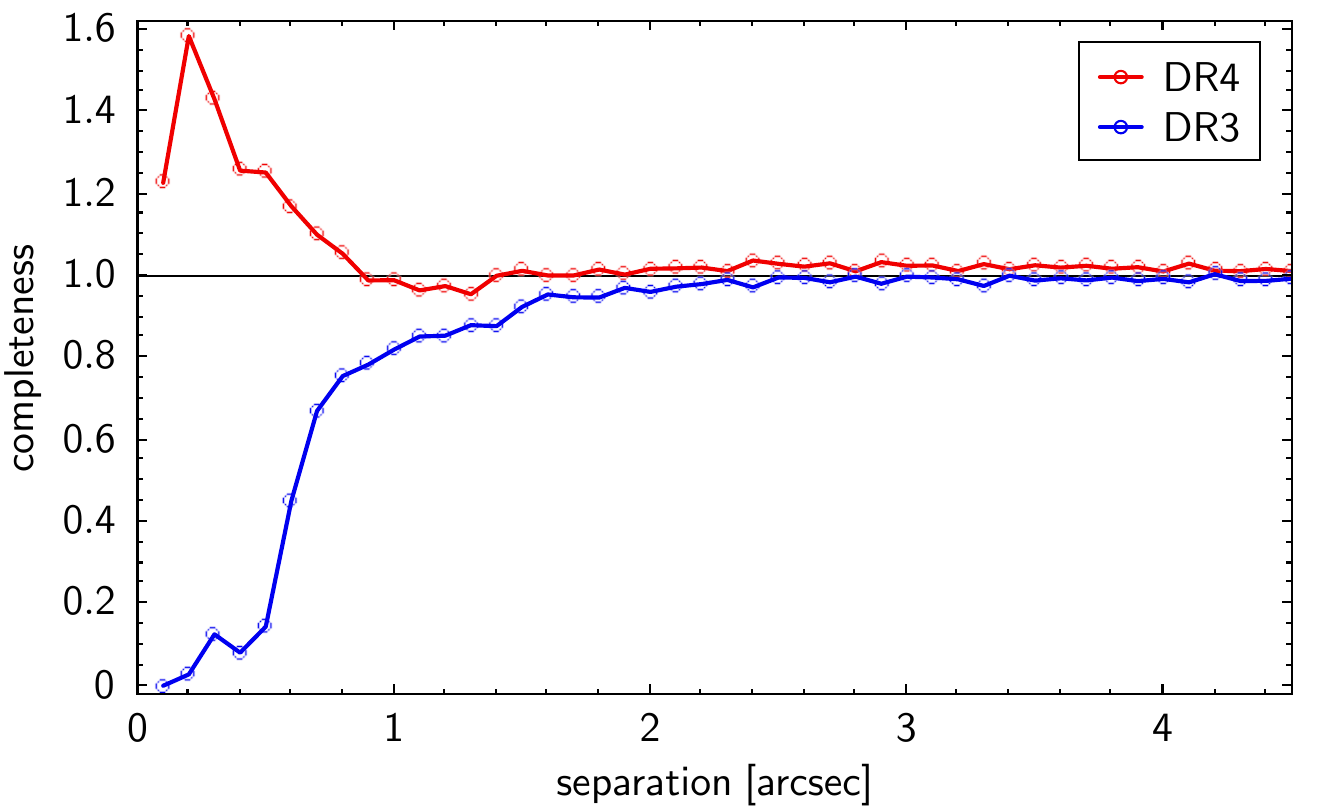}
    \caption{Histogram of source pair distances in a circular field of radius 
    $0.5\degr$ centred at $(l,b)=(330\degr, -4\degr)$, for \gdr{3} (blue) and 
    \gdr{4} (red), both normalised using the expected number of pairs for a 
    random distribution of sources.}
    \label{fig:completeness_comparison}
\end{figure}

A dedicated effort has been made in \gdr{4} in order to increase the
completeness at small angular separation, especially by the IDU close-pairs,
SEAPipe, and SIF CF processing. In \figref{fig:completeness_comparison} we show
the completeness for the same dense circular field of radius $0.5\degr$ centred 
at $(l,b)=(330\degr, -4\degr)$ for both \gdr{3} and \gdr{4}, where it is clear
that the resolution has increased with respect to \gdr{3} \new{for separations between about 0\farcs2 and 0\farcs8. 
Although not a direct measure of completeness, the normalised pair counts
reveal an excess of close pairs relative to a random source distribution over
the separation range targeted by SEAPipe and IDU close-pairs. 
At separations below 0\farcs12,} 
 however, there is  an \new{artificial} over-density caused by duplicated sources
that failed to be merged.

\subsection{Internal completeness of gaia\_source}

The \texttt{gaia\_source} table would ideally be a complete and consistent
compilation of astrometry and photometry from all pipelines, and this is indeed
nearly the case, but only nearly. Several conditions may interfere with the
compilation.

\subsubsection{Sources with no photometry or few transits}

To be admitted to \texttt{gaia\_source}, a source must have both valid astrometry
and valid $G$ photometry.  We have 8.7 million sources with
acceptable astrometry from AGIS, but no $G$ photometry. They can be recognised
in \texttt{all\_source\_astrometry} by having \texttt{quality\_flag} 0 (good
solution) and the flag \texttt{in\_gaia\_source} false. They all have a crude
magnitude in the form of \texttt{raw\_g\_mean\_mag}. Similarly, solutions from
\texttt{bright\_source\_astrometry} are not admitted because the bright-star
pipeline does not provide photometry.

AGIS considers, that only sources with at least five useful transits can be
trusted, and even if this may be a prudent precaution in many contexts, sources
with, say, three or four transits may carry useful information, e.g.\ on
completeness. These almost-good-enough sources carry a \texttt{quality\_flag}
of 4.

\subsubsection{Compilation issues\label{sssec:compi}}

The compilation process is delicate and complex, and logical conditions that
make good sense in most cases may occasionally backfire. In other cases,
the relevant pipelines were still incomplete.

A frequent problem is which solution to prefer when positions for two sources
nearly coincide. These may be solutions from the same pipeline or from
different pipelines. The three pipelines, AGIS, SIF CF, and SEAPipe will of
course often provide solutions for the same source, and only one should be
preferred, but then, the source may have a neighbour and the different angular
resolutions of the pipelines contribute to making the final decision
complicated. We have therefore cases, where, e.g.\ two AGIS sources with
relatively poor astrometry lose the competition to the same SIF CF source,
giving us two entries in \texttt{gaia\_source} with identical astrometry.

In other cases, typically involving secondary SEAPipe sources, the logic says
AGIS solutions should be preferred, but it may later turn out that the AGIS
solution cannot be admitted. The result is that neither the AGIS nor the
SEAPipe solution will enter \texttt{gaia\_source}. There are around two
million such cases.

When AGIS produces duplicated solutions, i.e.\ separated less than 120\,mas,
the solution with the best astrometric solution is preferred. This means that
the \texttt{source\_id} of the winner will enter \texttt{gaia\_source} with
solutions from photometric and spectroscopic pipelines associated with that
identifier, while the corresponding solutions associated with the identifier of
the losing source will not enter. This is unfavourable in the relatively few
cases, where the losing source had, e.g.\ a radial velocity and the winner did
not.

\subsection{Star counts from simulations}

\begin{figure}[ht]
\begin{center}
\includegraphics[trim=0 50 0 0,clip,width=\hsize]{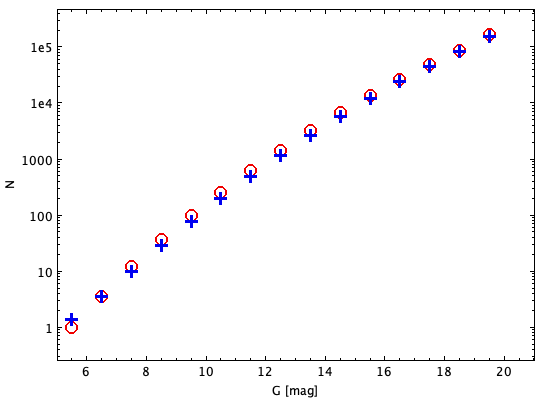}
\includegraphics[trim=0 0 0 8,clip,width=\hsize]{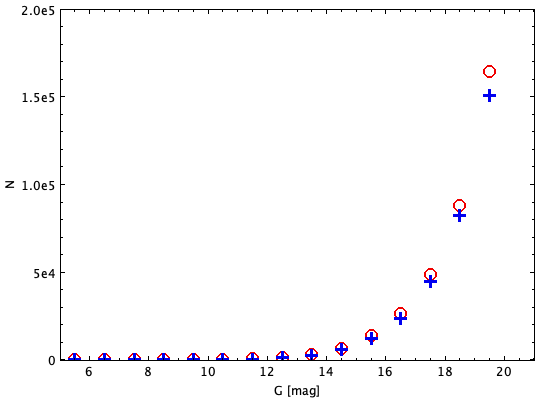}
\caption{Average of the star counts over the whole sky as a function of magnitude in DR4 (Plus sign), and GOG (circles) in log scale (top) and linear scale (bottom). }\label{fig:counts_by_mag}
\end{center}
\end{figure}

Comparing the number of sources in position on the sky with predictions from the simulated catalogues, the \texttt{gum\_mw} and
\texttt{gaia\_source\_simulation} tables, from the \gaia object generator (GOG), may help identifying regions with incompleteness.
Global star counts as a function of G magnitude over the whole sky are presented in \figref{fig:counts_by_mag}. \new{From comparing data with the model expectation, there is no indication that globally the data are incomplete up to 20, as seen in the log figure. However the model slightly overestimates the counts at all magnitudes by a few percent.}

\subsection{Completeness on globular cluster fields}
\begin{figure}[ht]
\begin{center}
\includegraphics[width=\hsize]{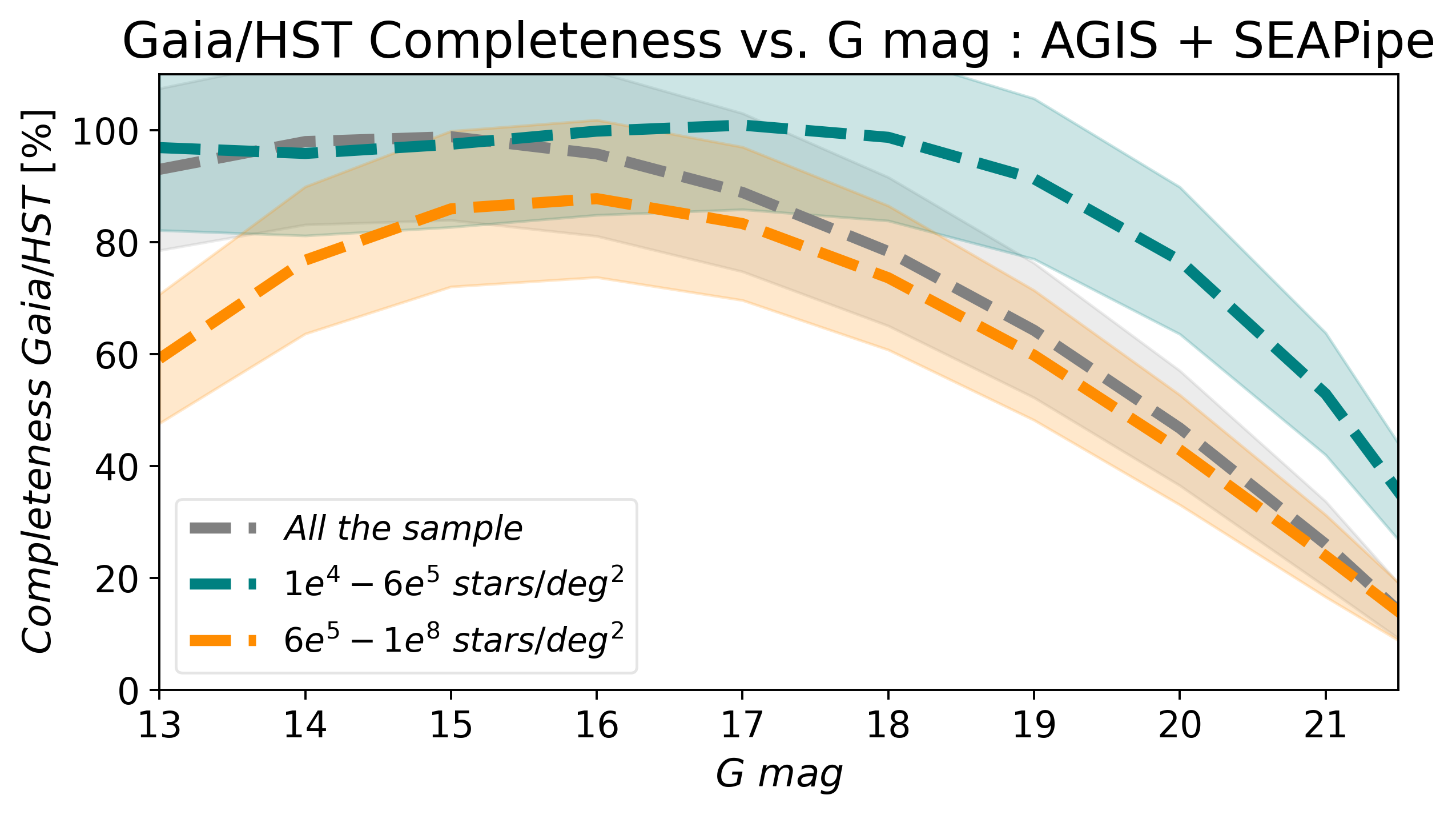}
\caption{Completeness as a function of $G$ for the whole sample (grey
dashed line), low star density  \new{($10^4$--$6\cdot10^5$ stars/deg$^2$,
blue-green dashed
line), and high star density ($6\cdot10^6$--$10^8$ stars/deg$^2$, orange dashed
line).}}
\label{fig:global_complmag_den_agis_seapipe}
\end{center}
\end{figure}

We measured the completeness of the sources detected on the field of 23 different
globular clusters (GCs) with astrometric and photometric data from \citet{2022ApJ...934..150L}. 
We considered the \texttt{gaia\_source} table and
selected the sources with ${\tt phot\_g\_n\_obs}>1$ and
${\tt astrometry\_origin} \neq {\tt `crowded\_field\_source'}$ found in
the GC fields. The completeness percentage is reported in 
Fig.~\ref{fig:global_complmag_den_agis_seapipe} for
two different star densities and the whole sample. For lower densities
($10^4$ to $6\cdot10^5$ stars/deg$^2$) the completeness is close to 100\%
for $G<18$ and then it declines to 50\% at $G\sim21$. At higher
densities ($6\cdot10^5$ to $10^8$ stars/deg$^2$) the completeness is lower
with a peak around 80\% at $G\sim16$.

\section{Astrometry\label{sec:agis}}

We discuss in this section the \gdr{4} astrometry with emphasis on the main
source table, \texttt{gaia\_source}. The core astrometric solution from the
AGIS pipeline include the astrometric calibrations, the reconstructed attitude
of the instrument, and the source solutions for 2720 million sources in the
\texttt{all\_source\_astrometry} table. 

The AGIS solutions constitute the bulk of the astrometry in
\texttt{gaia\_source} with 1901 out of 2000 million sources.
Because each pipeline has its own needs and preferences, some fields in
\texttt{gaia\_source} are not always populated.
Table~\ref{tab:ast_origin} shows the contributions from each pipeline and
whether they determine certain key astrometric parameters.

\begin{table}[ht!]
\caption{Pipelines providing astrometry in \texttt{gaia\_source}, 
number of entries, $N$, pseudo colour, $\nu_{\rm eff}$, 
\texttt{astrometric\_sigma5d\_max}, $\sigma_{\rm 5d, max}$, 
\texttt{astrometric\_excess\_noise}, $\epsilon$, and the new field
\texttt{tentative\_parallax\_bias}, $Z$. For AGIS, we distinguish the 
two-parameter (2p) and six-parameter (6p) solutions.}
\label{tab:ast_origin}    
\centering               
\begin{tabular}{l r c c c c}
\hline\hline           
Pipeline & $N$ & $\nu_{\rm eff}$ & $\sigma_{\rm 5d, max}$ & $\epsilon$ & $Z$ \\
\hline
AGIS 6p             & 1759\,M &     X &         X  &   X & X \\
AGIS 2p             &  142\,M &       &         X  &     &   \\
SEAPipe             &   81\,M &       &            &     &   \\
SIF CF              &   10\,M &     X &         X  &     &   \\
NSS 2-body orbit    &    4\,M &       &            &     & X \\
NSS Acceleration    &    3\,M &       &            &     & X \\
NSS Multiple orbits &   14\,k &       &            &     & X \\
NSS VIM FL          &    3\,k &       &            &     & X \\
\hline                  
\end{tabular}
\end{table}

\subsection{Mean astrometry\label{ssec:astr}}

\begin{figure}[ht!]
   \centering
   \includegraphics[width=\hsize]{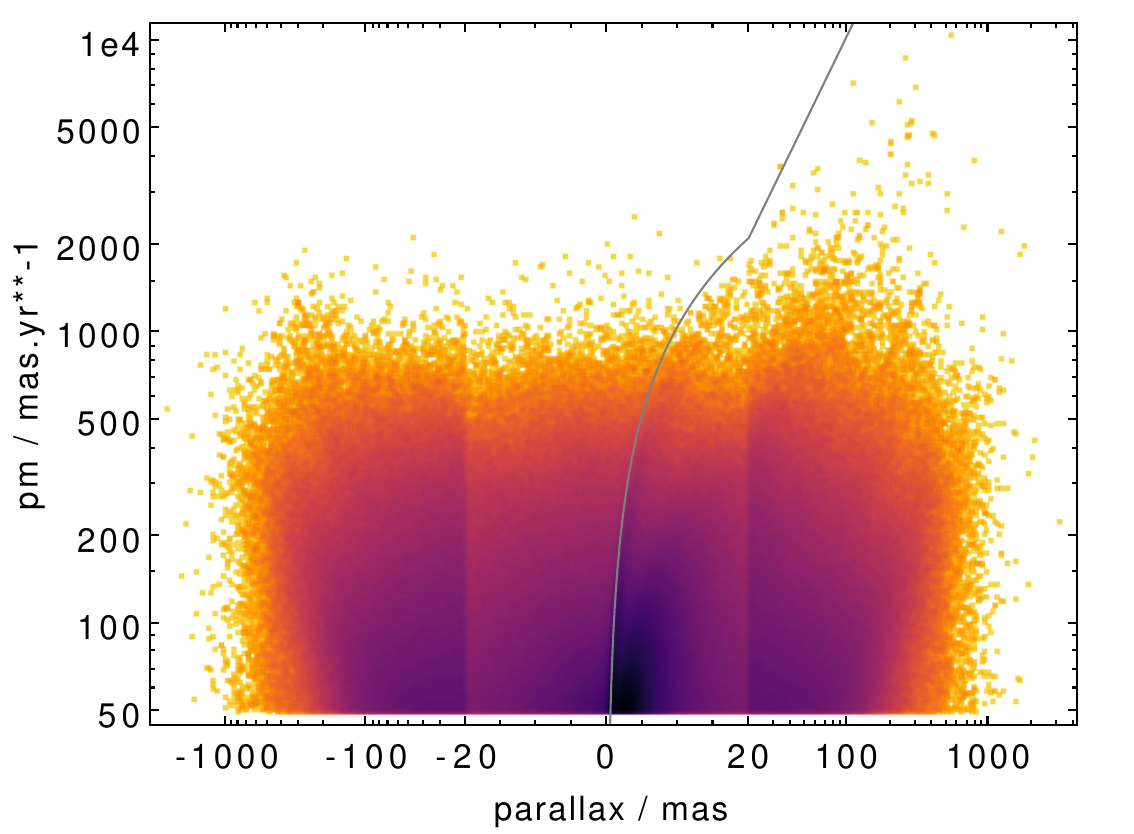}
   \includegraphics[width=\hsize]{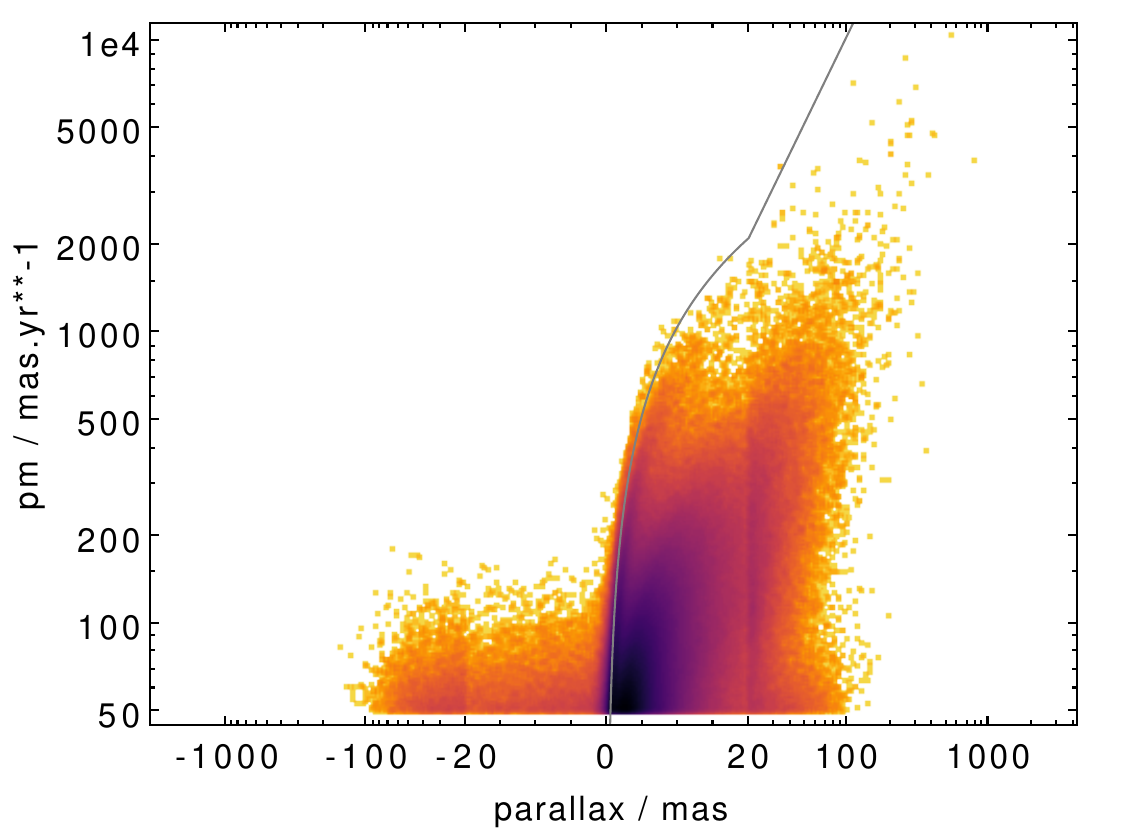}
   \includegraphics[width=\hsize]{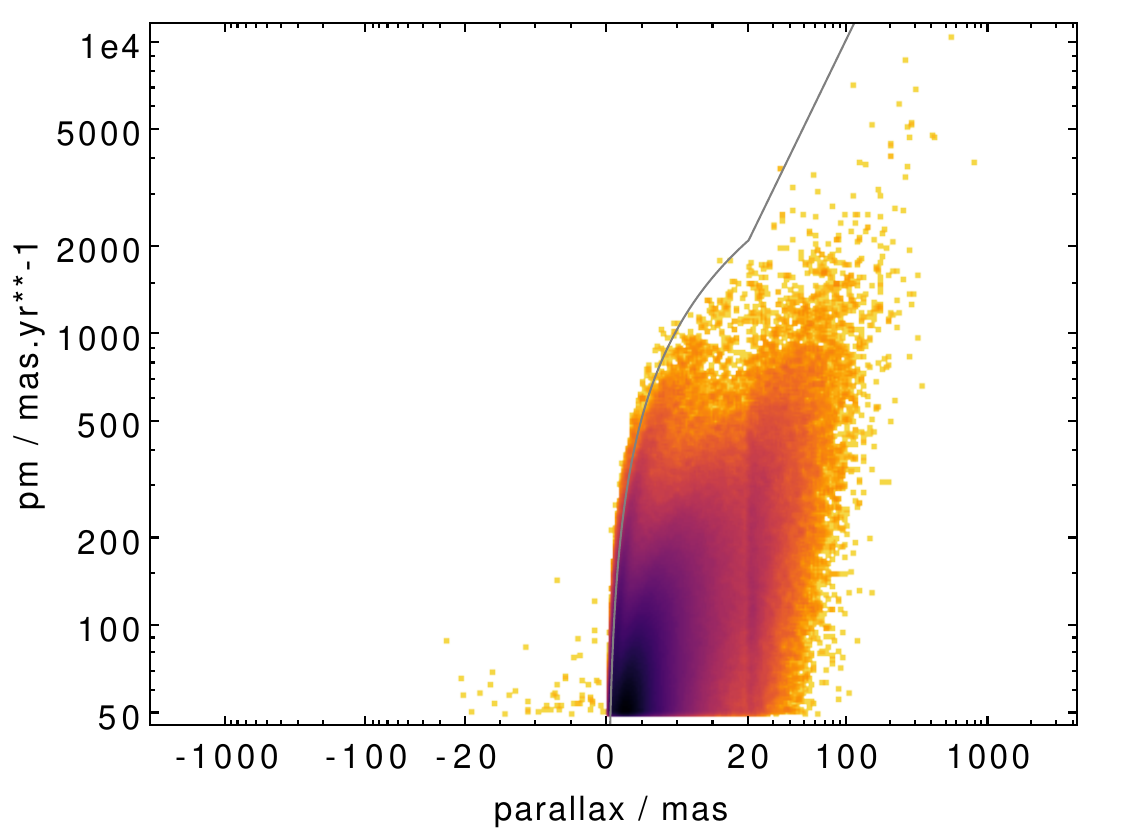}
      \caption{Proper motion versus parallax for sources in \texttt{gaia\_source} with large proper motion. The abscissa is `symlog', linear between $-20$ and
$+20$, and logarithmic outside. The grey line is the locus of a transversal
velocity of 500\kms. {\em Top:} all sources; {\em Middle:} removing `unreliable' astrometry; {\em Bottom:} applying additional filters (see text).} 
   \label{fig:pm_plx}
\end{figure}

Astrometric solutions are sometimes led astray, typically from disturbances
from neighbouring sources, e.g.\ using image parameters for a blend of two
sources, or if the solution is based on marginal or spurious detections.
Mistakes in the assignment of transits to a source may also cause trouble.  The
high number of spurious, high proper motion sources concentrated in the
Galactic Bulge illustrates this issue, cf.\ \secref{sec:agissimu}.
For this reason, a flag (\texttt{unreliable\_astrometry}) has been introduced
as detailed in \cite{DR4-DPACP-208}. The flag indicates a high probability that
the solution is not reliable, but the flag being false or absent does not
indicate the contrary.  \figureref{fig:pm_plx} shows the effect of this flag
for sources with high proper motion, more specifically the 7.0 million sources
with motions above 50\masyr. In the top panel, we see a large population of
sources with unrealistically large, negative parallaxes, and a similar
population with positive parallaxes. Underneath, however, there is a population
of good solutions. In the middle panel, we have removed solutions flagged as
'unreliable', and we are left with 3.2 million sources. This greatly improves
the distribution, but there is still a small wing of spurious, negative
parallaxes, and presumably a similar wing of spurious, positive parallaxes. A
stronger filter is applied in the bottom panel, removing also solutions with
\texttt{astrometric\_sigma5d\_max} larger than 10\,mas, those with absolute
value of \texttt{parallax\_over\_error} below 5 and those based on blended
transits. This leaves us with 2.7 million sources with just a handful of
negative parallaxes and presumably a very clean sample. The downside of such
strong filtering is that many good solutions may be lost, including those from
pipelines where the parameters used in the filter are not provided.  It is
important to realise, that removing solutions with, e.g.\ a large
\texttt{astrometric\_sigma5d\_max} is not equivalent to keeping only those
where it is small, because in the latter case also solutions where it is not
provided would be removed.  This is just an example of how a sample may be
cleaned, and the best way will be different depending on the use-case. 

\subsubsection{\new{Tentative parallax bias}\label{ssec:tbias}}

\new{ Studies of the AGIS parallaxes for QSOs, clusters, and binaries show the
presence of a clear bias, which is of the order $-60\muas$. In
\cite{DR4-DPACP-207} it is tentatively modelled as a function of sky position,
colour, and magnitude.  The model value is included in \texttt{gaia\_source} for AGIS solutions as
the \texttt{tentative\_parallax\_bias}. It is tentative in the sense, that the
reason behind the bias is not well understood and that it can therefore be
modelled in many different ways, and may depend on other parameters as well.  Users
are therefore encouraged to consider other ways to estimate the bias.  }

\new{The \texttt{tentative\_parallax\_bias} is a bias in the AGIS parallax
and must therefore be subtracted from the measured value to obtain a corrected
parallax.}

\subsection{Astrometric zero point and precision of the parallaxes\label{ssec:azero}}
\begin{figure*}
\begin{center}
\includegraphics[width=14cm]{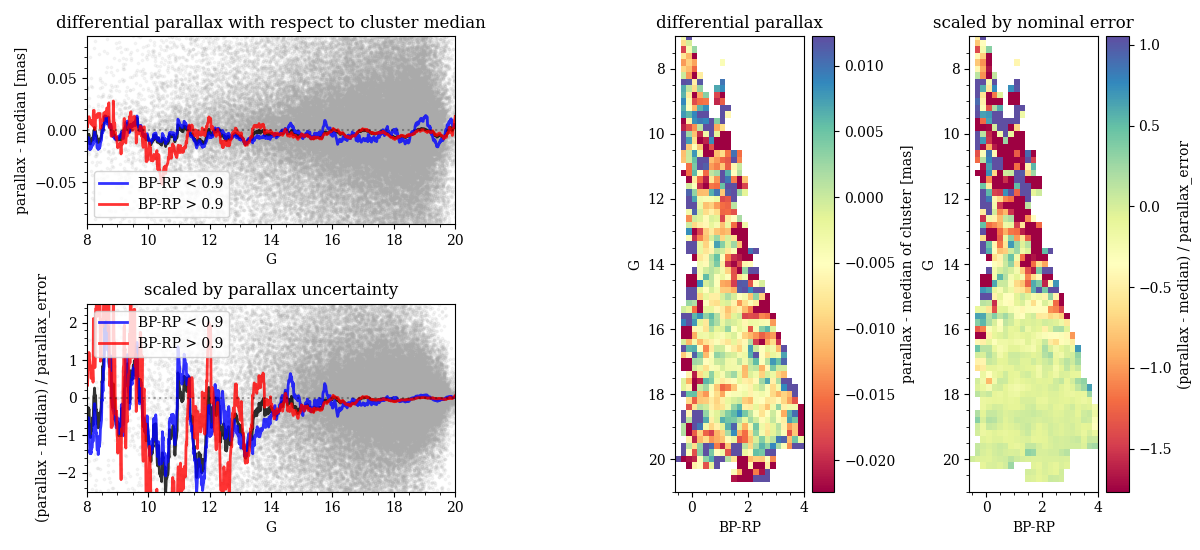}\\
\end{center}
\caption{Colour and $G$ magnitude  trend of the single star  parallax
difference to the cluster  median for all the cluster
members. {\em Left:} $\Delta_{par}$ (top) and
$\Delta_{\rm par}$ scaled to the nominal uncertainties  (bottom) versus $G$ for
the whole sample of clusters.  Solid lines indicate the 
\new{LOWESS} of the
stars having $\gbp-\grp > 0.9$ (red line) and $\gbp-\grp < 0.9$ (blue line).  {\em Right:} CMD where the colour shows the differential parallax
to the median. The rightmost plot shows the differences normalised to the
nominal uncertainties.  \new{In all the plots the parallaxes are corrected for the \texttt{tentative\_parallax\_bias}.}}
\label{fig:differential_parallax_ErrZeroPointAGISnominal}
\end{figure*}

To test the reliability of the parallaxes, we considered the parallaxes of 
members of open clusters and compared them to the median parallax of the host
open cluster, since all the members have the same parallax.  We used a sample of 2043 open clusters
including 125\,000 members from the \citet{2020A&A...640A...1C} catalogue that have \gaia\
parallaxes. 
The quantity $\Delta_{\rm par}=$\ (star parallax $-$ median parallax) is plotted as
a function of ($\gbp-\grp$) and $G$ in \figref{fig:differential_parallax_ErrZeroPointAGISnominal},
and also shown normalised to the nominal parallax uncertainties.
\new{The solid lines are LOWESS curves \citep[locally weighted scatterplot
smoothing, implemented in the python package
statmodels][]{seabold2010statsmodels} that trace the
$\Delta_{\rm par}$ as a function of $G$ for different colour intervals.}
The two panels to the right present the CMD where the colour shows the differential parallax to the median. \new{In all the plots, we subtract  the
\texttt{tentative\_parallax\_bias}}.
When plotted versus $G$, we detect discontinuities in the zero point at
the bright end, $G < 10.5$, (of the order of $ 0.015$\mas) for very red sources
at $\gbp-\grp \sim $2-2.5.
For $G > 10.5$ the zero point stays close to zero with fluctuations for stars
brighter than $G \sim 12$, showing an improvement with respect to \gdr{3}.
When divided by the nominal uncertainty, these patterns disappear at the
faint end, but are still evident at the bright end. \new{ The correction to the parallaxes introduced by the zero point does not completely eliminate these patterns.}

\begin{figure}
\begin{center}
\includegraphics[width=6cm]{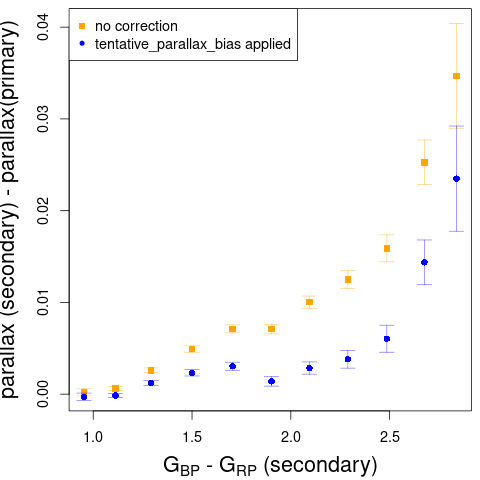}\\
\end{center}
\caption{Differences \new{in \masyr} between the parallaxes of the wide binaries of \cite{2021MNRAS.506.2269E}  as a function of the colour of the secondary. Only systems with primaries within $0.8<\gbp-\grp<1.2$ and $G>14$ are used
\new{. The results are presented with and without the \fieldName{tentative_parallax_bias} correction.}}
\label{fig:widebinaries_redplxbias}
\end{figure}

Comparison of parallaxes of wide binaries from \cite{2021MNRAS.506.2269E} shows a global improvement of correcting the parallax with the \fieldName{tentative_parallax_bias}, except for the red stars (Fig.~\ref{fig:widebinaries_redplxbias}). We also note that the pseudo-colour, as derived through the 6p solution, relation with $\gbp-\grp$ is slightly different for blue and red stars depending if the source had a default \fieldName{nueff_used_in_astrometry} or not, pointing towards calibration difficulties for the extreme colours. 
The wide binary test sees the proximity bias described in Appendix B.6 of \cite{DR4-DPACP-207} but \cite{DR4-DPACP-234} shows that the issue does not seem to be due to an issue with the epoch astrometry but could be more related to the presence of orbital signal in the sample.

\begin{figure}
\begin{center}
\includegraphics[width=9cm]{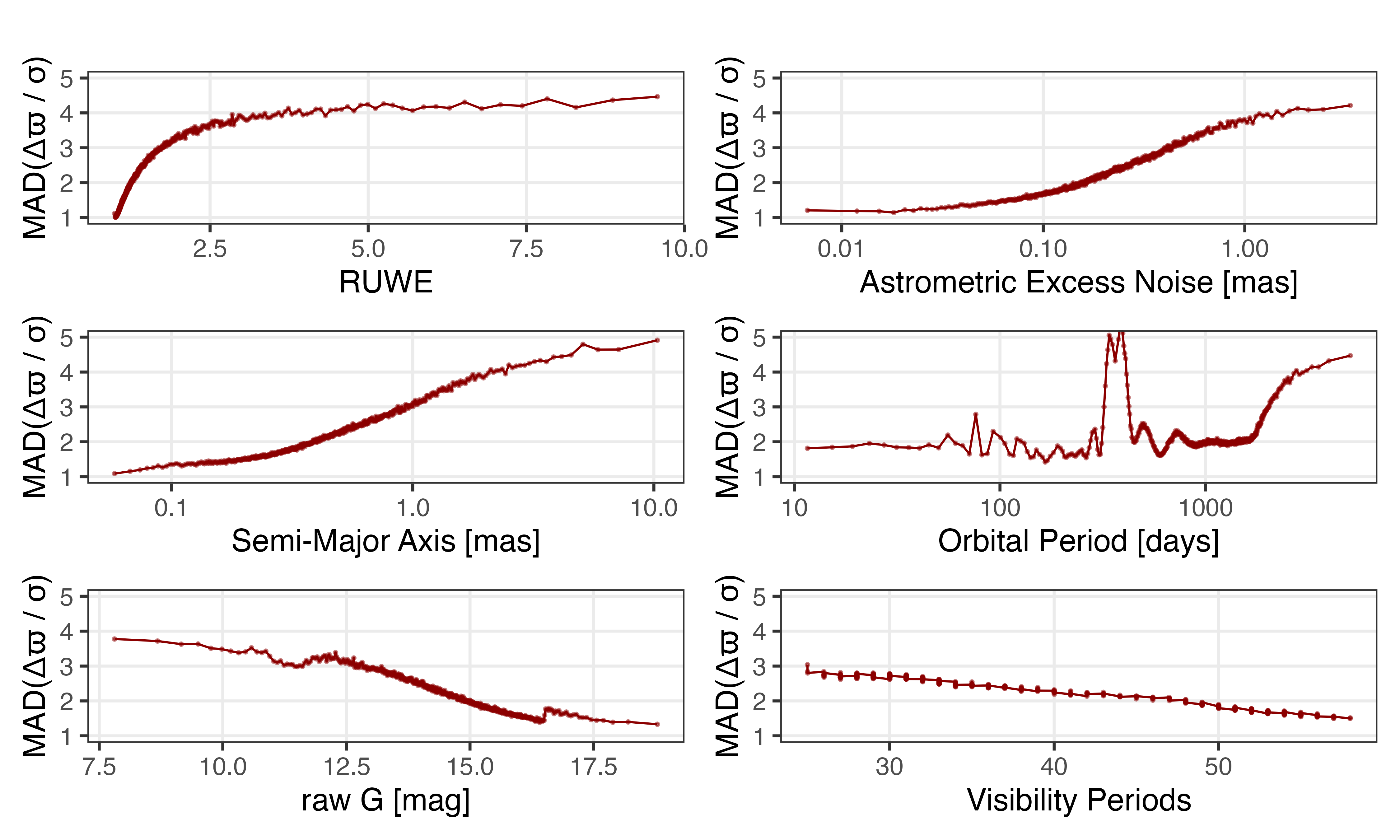}\\
\end{center}
\caption{Robust running dispersion between the NSS and AGIS parallaxes normalised by uncertainty, as a function of several parameters, for sources with orbital solutions. Dispersions have been re-scaled so as to be unity for small semi-major axis.}
\label{fig:nssminusagisplx}
\end{figure}

It was shown with DR3 parallaxes \citep{ElBadry2025} that sources with poor astrometric fits had their parallax uncertainties underestimated by a factor up to 4, that can be calibrated as a function of the \fieldName{ruwe}, \new{i.e.\ the re-normalised unit-weight error (RUWE)}. To check whether this underestimation was still present on \gdr{4} parallaxes, the astrometry of sources having an \texttt{`Orbital'} solution were compared to their corresponding single star AGIS solution. For this purpose, the difference between NSS and AGIS parallaxes divided by the quadratic sum of the respective uncertainties has been computed and its robust dispersion estimated. As the correlations between both parallaxes are unknown, but significant, this value has been \new{divided by the dispersion (=0.71)} for sources with a very small semi-major axis for which it is assumed that the AGIS solution did not suffer from the binary nature. 
The result, Fig.~\ref{fig:nssminusagisplx} (upper left), shows that the factor 4 underestimation is still present, the excess noise allowing as well as the RUWE to calibrate the underestimation of the uncertainty, Fig.~\ref{fig:nssminusagisplx} (upper right). The main contribution to the underestimation is the semi-major axis, although orbital period around one year produces a large expected effect. Less expected, the decrease with magnitude is probably indirectly related to semi-major axis size as bright stars are relatively closer. The bump around $G=16.5$ delineates  the input NSS samples, selected for completeness in magnitude up to $G=16.5$ vs.\ completeness in distance for fainter stars. The reason for the decrease with visibility periods, Fig.~\ref{fig:nssminusagisplx} (lower right), is unclear. Not shown here, the underestimation of proper motion uncertainties is similar to the one for parallaxes.
The underestimation of errors is discussed using epoch data in \secref{sec:epoch_ast}.

\subsection{Comparison to HST proper motions}\label{sect_pm_HST}
\begin{figure}
 \begin{center}
\includegraphics[width=\hsize]{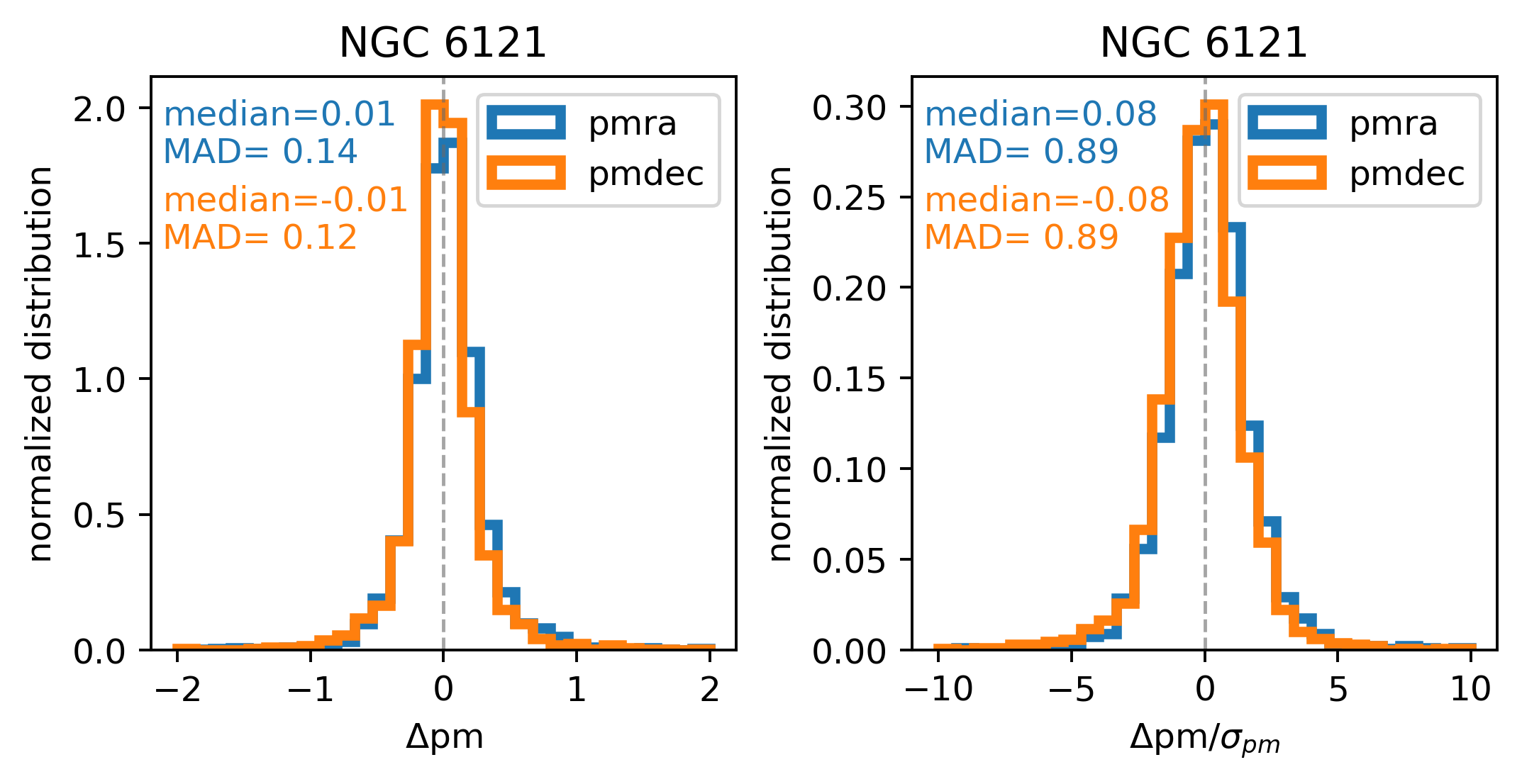}\\
\end{center}
\caption{{\em Left:} distributions of the residuals, \gaia\ minus HST, of the proper motions ($\Delta$pm)
in RA and DEC. The statistics are expressed in \masyr. {\em Right:} the same divided by the expected errors. We report
the  \new{median and MAD} of the distributions.}
\label{fig:gaia_source_NGC6121_hist_Delta_pm_vs_HST}
\end{figure}

Proper motions from the Hubble Space Telescope (HST) measured by \cite{2022ApJ...934..150L}, hereafter
L22, for several globular clusters were compared to the proper motions in table
\texttt{gaia\_source} with no distinction between pipelines.
\new{L22 measure relative proper motions with respect to the local mean motion of each cluster and then they  placed them on an absolute frame   deriving the zero points from  \gaia\ EDR3 (see their Table~A1). This means that the zero point difference just reflects the difference between \gaia\ DR4 and EDR3 astrometry. However the width of the distribution still remains informative}.
 For the sake of brevity
we report here the results of only NGC~6121 (M4).
The HST median proper motion errors (for both RA and DEC) reported in L22 are $\sim0.12$\masyr. 
The cross-match in RA and DEC coordinates between the \gaia\ data and the L22
data for NGC~6121 finds 2860 stars after selecting only the stars with
flag \texttt{unreliable\_astrometry = false}.
In \figref{fig:gaia_source_NGC6121_hist_Delta_pm_vs_HST} we show the
distributions of the residuals between the \gaia\ and HST proper motions in
RA and DEC, and the same residuals divided by the expected errors. 
\new{The latter are evaluated as the square root of the sum of the squared
errors of the HST and \gaia\ proper motions.} The
 \new{median absolute deviation (MAD)} of the residuals is $\sim0.13$\masyr.
\new{Given that the relation between
the standard deviation and the MAD of a unit Gaussian
distribution is $MAD \simeq 0.67$, from the right panel of \figref{fig:gaia_source_NGC6121_hist_Delta_pm_vs_HST}
we infer that the uncertainties are  underestimated by a factor 1.3.}

\begin{figure}
 \begin{center}
\includegraphics[width=\hsize]{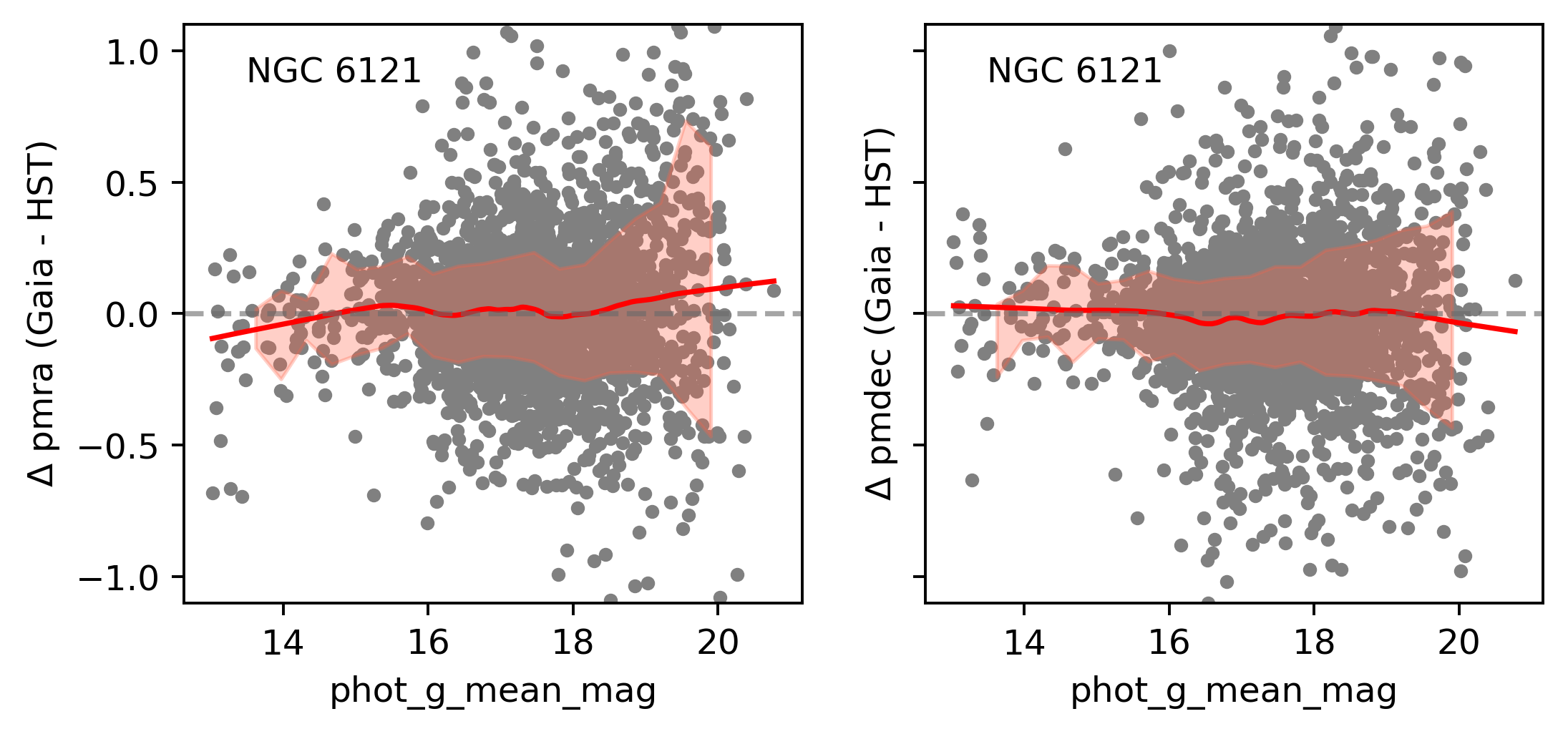}\\
\end{center}
\caption{Residuals of the proper motions, \gaia\ minus HST, for RA (left) and
DEC (right) as a function of $G$. The red line is the 
\new{LOWESS} of the distributions. 
The pink area holds 68\% of the points.}
\label{fig:gaia_source_NGC6121_Delta_pm_vs_Gmag}
\end{figure}

The variation of the proper motion residuals as a function of the magnitude is studied in
\figref{fig:gaia_source_NGC6121_Delta_pm_vs_Gmag}, where we see that the
dispersion is roughly constant and it increases for $G > 18$.

\subsection{Comparison with Hipparcos}\label{sec:agisVext}
We propagated the \gaia DR4 data to the Hipparcos epoch and analysed the Hipparcos -- Gaia differences. As for \gdr{3} \citep{EDR3-DPACP-126,2021A&A...652A..45L}, rotations are seen both in the position reference frame and in the proper motions. We provide here the rotation vectors as the Hipparcos -- Gaia difference following the convention of \cite{2021A&A...652A..45L}\footnote{
$\Delta_{H-G} = \textbf{M} \varepsilon$,
with  $\textbf{M} = \begin{bmatrix}
-\sin\delta\cos\alpha & -\sin\delta\sin\alpha & \cos\delta \\
\sin\alpha & -\cos\alpha & 0
\end{bmatrix}$
}, with $\varepsilon=(-0.401,-1.138,+0.335)\pm0.004$~mas for the position reference frame rotation
and $\omega=(-0.072,0.215,0.077)\pm0.004$ \masyr for the proper motions.
Both rotations present negligible magnitude and colour dependencies.
Those are slightly different from the values derived for EDR3 by \cite{2021A&A...652A..45L} but still within the estimated uncertainties of the Hipparcos reference frame \citep{1997A&A...323..620K}.
The Hipparcos parallax bias, after the \gaia \fieldName{tentative_parallax_bias} correction, is estimated to be $0.063\pm0.003$~mas, consistent with the expected Hipparcos parallax zero point uncertainty \citep{1995A&A...304...52A} and the EDR3 derived value \citep{EDR3-DPACP-126}.

\subsection{Epoch astrometry\label{sec:epoch_ast}}

\begin{figure}
  \begin{center}
  \includegraphics[width=0.8\hsize]{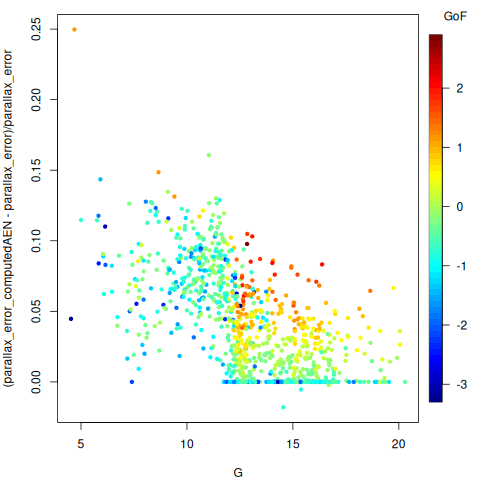}
 \end{center}
 \caption{Relative difference between the error on the parallax derived using the AGIS derived \fieldName{agis_source_excess_noise} $\epsilon$ and $\epsilon$ computed after filtering the outliers and without weights applied, as a function of $G$ magnitude. The colour code corresponds to the AGIS re-scaled \fieldName{astrometric_gof_al}. }
 \label{fig:wp944_agis_plxErr}
 \end{figure}

From the epoch astrometry, using the \gdr{4} version of BINARYS \citep{2023A&A...672A..82L}, and discarding outliers with
\fieldName{used_by_agis_al}=\texttt{false}, we find the same astrometric parameters within the numerical uncertainties, but higher values of the \new{unscaled value of the excess noise,} \fieldName{\new{epoch_astrometry.}agis_source_excess_noise} \new{(which we will call $\epsilon_0$ here)}, especially for bright stars. This is due to the AGIS processing
estimating at the same time $\epsilon_0$ and the weights. The outlier
removal is done at the final stage, but $\epsilon_0$ is not recomputed. This leads
to a global under-estimation of $\epsilon_0$ and therefore an under-estimation of the AGIS astrometric parameter errors for the sources for which $\epsilon_0$ is important relative to the \fieldName{centroid_pos_error_al}. This explains the AGIS error under-estimation increasing with decreasing magnitude and increasing RUWE. The fact that NSS does not use weights but outlier rejection therefore explains Fig.~\ref{fig:nssminusagisplx}. Figure~\ref{fig:wp944_agis_plxErr} illustrates that this under-estimation of the AGIS errors can reach 10\% for well behaved stars (here selected to have the re-scaled \new{$\epsilon$} \fieldName{\new{all_source_astrometry.}astrometric_excess_noise=0}\new{, see Appendix C.2 of \cite{DR4-DPACP-208}}).

Pairs of bright sources ($G<13$\,mag) will be observed in overlapping 2D
windows. Identical star images in the overlapping part of the windows will be
sent to ground twice, and each window labelled with a different
\fieldName{transit_id}. These cases are identified in IDU and one of the images
(`peaks') is flagged as `yielding'. It may, however, happen that both peaks have
\texttt{used\_by\_agis\_al}=\texttt{true} in the \fieldName{epoch_astrometry}
table, but of course only one should be used.  

\begin{figure}
  \begin{center}
  \includegraphics[width=\hsize]{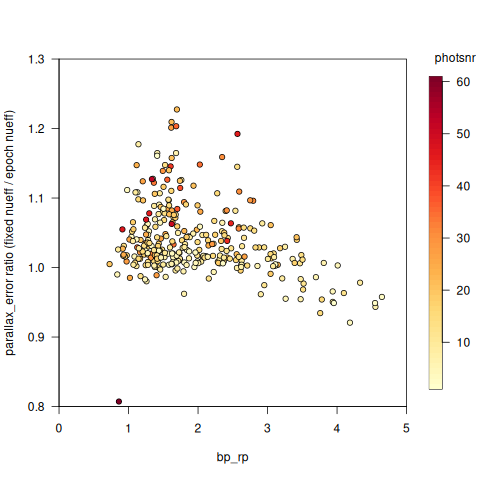}
 \end{center}
 \caption{Cepheids parallax error improvement using the epoch \new{$\nu_{\rm eff}$} instead of a single value as a function of mean colour. The colour code indicates the signal to noise of the colour fit (MAD of \texttt{bp\_rp} divided by MAD of the fit residuals). }
 \label{fig:wp944_agis_cepheids}
 \end{figure}

We tested that the parallax uncertainties of Cepheids improve when using an epoch $\nu_{\rm eff}$ prior rather than a single value.
For 312 Cepheid calibrators from \cite{DR4-DPACP-277} we used a phase / $\gbp-\grp$ model and a $\gbp-\grp$ / $\nu_{\rm eff}$ relation to compute $\nu_{\rm eff}$ for each astrometric epoch. The  MAD of the residuals of the phase / $\gbp-\grp$ model compared to the observed epoch photometry is used as the $\sigma_{\nu_{\rm eff}}$ for the prior. Only the observations flagged \fieldName{used_by_agis} are used, the source excess noise $\epsilon$ is estimated at the same time as the parameters and a marginalisation on the epoch $\nu_{\rm eff}$  is done.
Figure~\ref{fig:wp944_agis_cepheids} shows that the parallax uncertainty is globally smaller, especially for stars with a large colour variation (red colour scale in the figure), except for very red stars and for the bright outlier 
which suffers from differently gated observations. 

\subsection{Checking with simulations\label{sec:agissimu}}

\begin{figure*}
\begin{center}
\includegraphics[width=18cm]{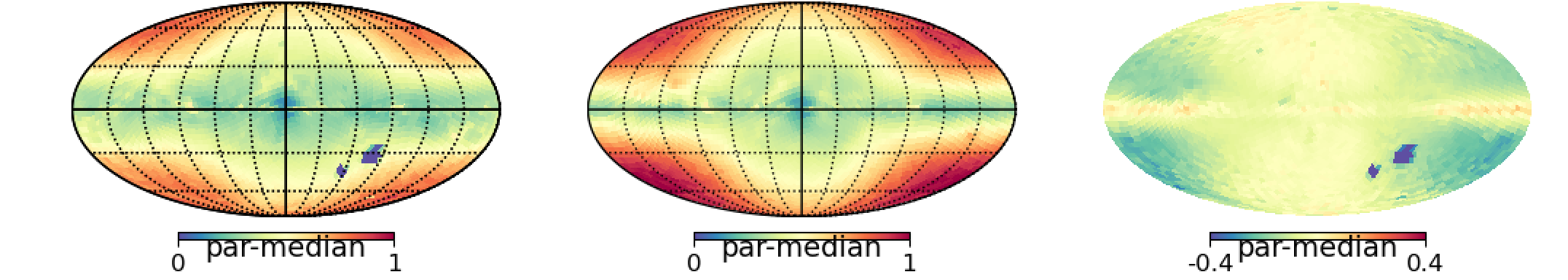}
\caption{Median of parallaxes in DR4 (left panel), in GOG  (middle panel), and their  differences\new{, DR4-GOG, }(right panel) are shown in unit mas, in magnitude ranges $17<G<18$ }\label{fig:par-sky}
\end{center}
\end{figure*}

Sky distribution of parallaxes and proper motions were compared with simulations. Tests have been performed on 
the \texttt{gaia\_source} table and on GOG simulations. 
The distributions of different parameters (e.g.\ star density, median parallax, median proper motions, etc.) are plotted on sky maps 
to facilitate visual inspection. To ensure good statistics in each pixel of the sky maps, the comparisons are performed at HEALPix level 4, corresponding to 3072 pixels on the full sky (\figref{fig:par-sky}).

The distribution of parallaxes has improved, specially near the Galactic plane, in comparison with \gdr{3}. 
There are, however, a few places where the difference between data and model is significant: close to the Galactic plane, and in the outer regions at intermediate latitudes, although this might be due to artefacts in the simulation. 
The Magellanic Cloud regions show a 
 \new{0.04} mas systematic difference in the median parallax between data and simulations, as expected due to the distance of these dwarf galaxies.

There is a systematic difference in median parallax between data and models at bright magnitudes (more than 1\,mas at $G<7$\,mag) but it suffers from Poisson noise. At $G>10$\,mag the difference goes below 0.1\,mas and the general trend is very similar in data (\gdr{3} or \gdr{4}) and model. 

The median of the proper motions as a function of sky position in different magnitude ranges was visually inspected in the data and the simulations. 
Overall, data and model exhibit similar distributions in $\mu_l$ and $\mu_b$, across different magnitude ranges. 
There is no indication of issues in the \gdr{4} proper motions themselves. The observed differences are more plausibly due to limitations in the GOG model.

\begin{figure*}
\begin{center}
\includegraphics[trim=70 0 30 19,clip,width=20cm]{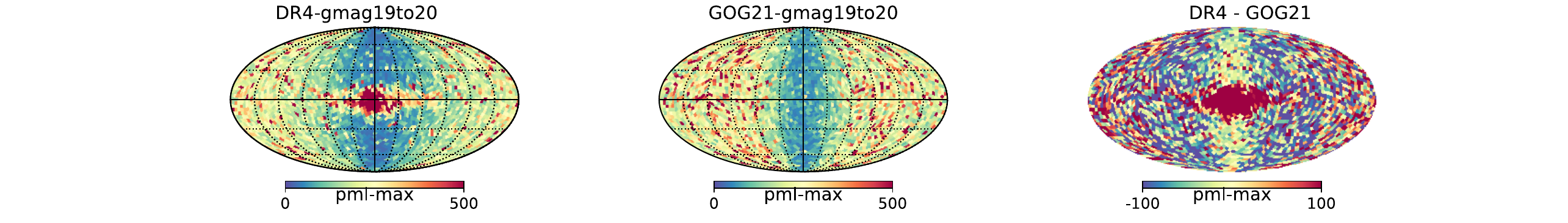}
\includegraphics[trim=70 0 30 19,clip,width=20cm]{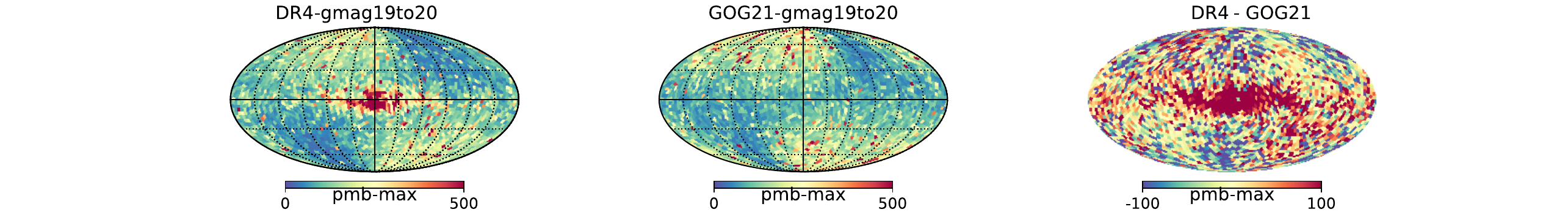}
\caption{Maximum of proper motions $\mu_l$ (top panels) and $\mu_b$ (bottom panels) in each HEALPix bin, expressed in \masyr. \gdr{4} (left panels), in GOG (middle panels), and their  difference,\new{ DR4-GOG,} (right panels) are shown in the magnitude range $19<G<20$.}\label{fig:pm-max-sky}
\end{center}
\end{figure*}

\figureref{fig:pm-max-sky} shows the maximum proper motion value for the magnitude range $19<G<20$, where $\mu_l$ is shown on the top panel and $\mu_b$ on the bottom panel. We notice that high values are reached in the central regions, higher than expected from the GOG simulation. This happens as soon as $G>17$\,mag, and is also seen with minimum (negative) values. It could be explained by crowding effects in the astrometry, 
leading to many sources with unreliable astrometry, cf.\ \secref{ssec:astr}, 
as well as by an underestimation of the errors in the simulations. We also notice that at medium and high latitudes, the simulations exhibit random distribution of high maximum proper motions, while the data show some aligned regions of high proper motions (specially $\mu_l$), that could be due to problems of high errors in specific regions \new{since the new quality flag
\fieldName{unreliable_astrometry} has not been applied on this comparison}. This peculiarity is absent in maximum $\mu_b$ distribution with $G<19$\,mag.

\section{Photometry\label{sec:phot}}

\begin{figure*}[ht!]
   \centering
   \includegraphics[width=0.32\hsize]{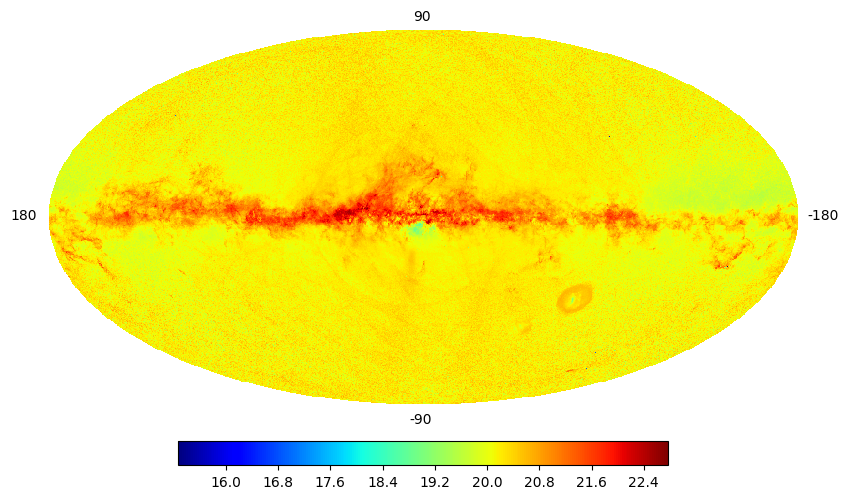}
   \includegraphics[width=0.32\hsize]{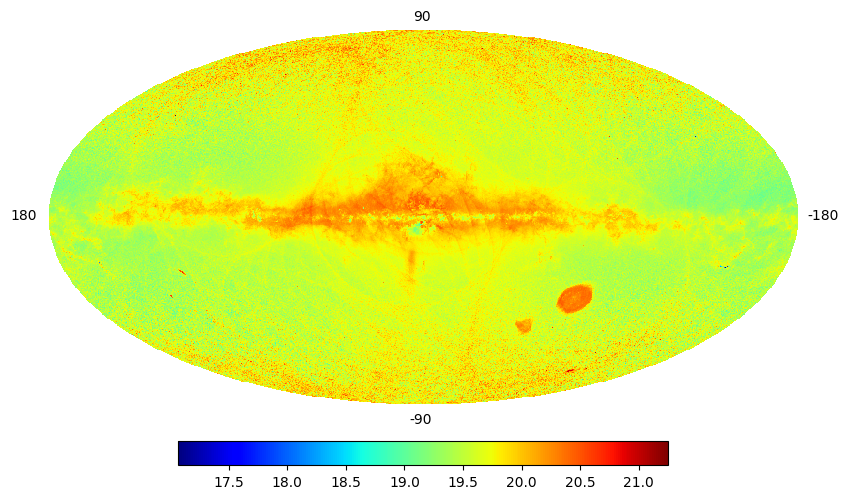}
   \includegraphics[width=0.32\hsize]{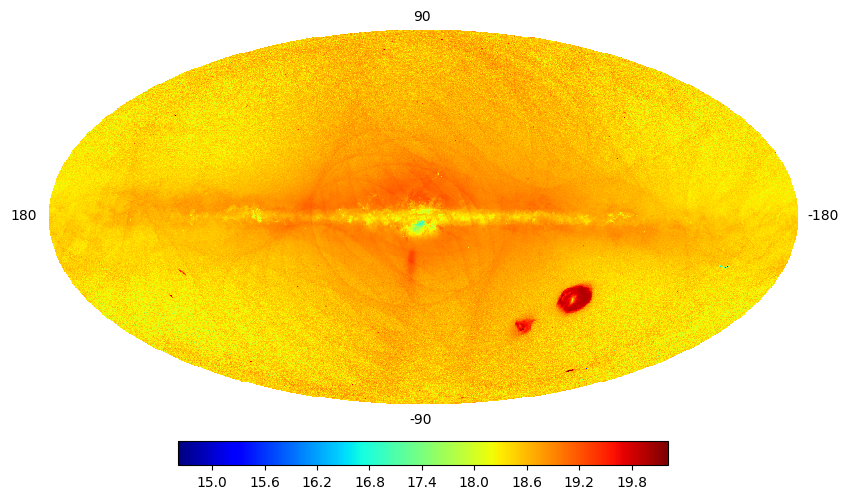}
      \caption{Median magnitudes in \fieldName{gaia_source} in different sky regions for $G_{\rm BP}$ (left), $G$ (centre), and $G_{\rm RP}$ (right).}
   \label{fig:median_mag_sky}
\end{figure*}

\begin{figure*}[ht!]
   \centering
   \includegraphics[width=0.32\hsize]{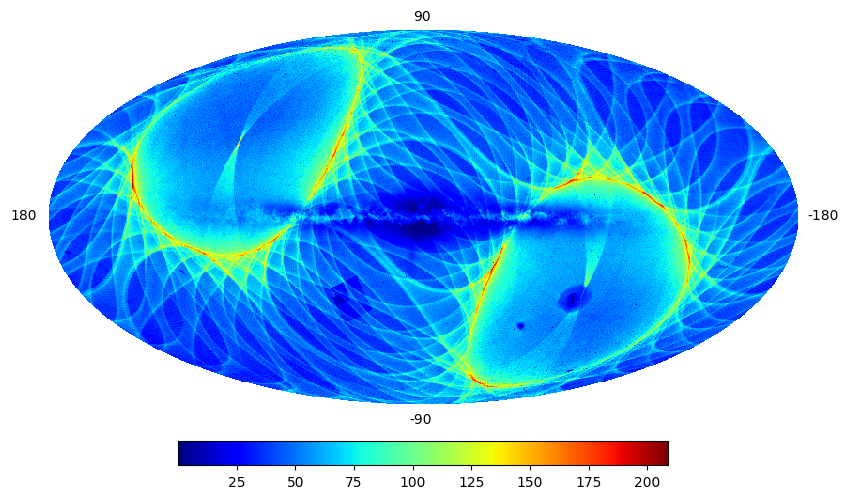}
   \includegraphics[width=0.32\hsize]{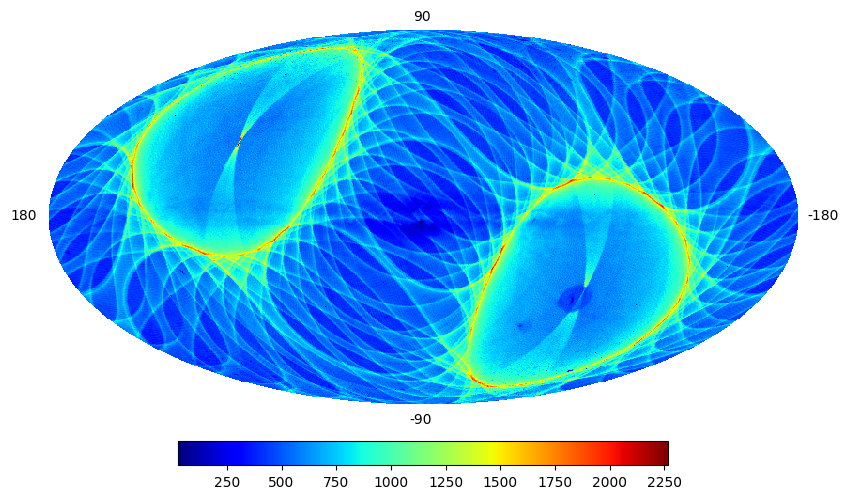}
   \includegraphics[width=0.32\hsize]{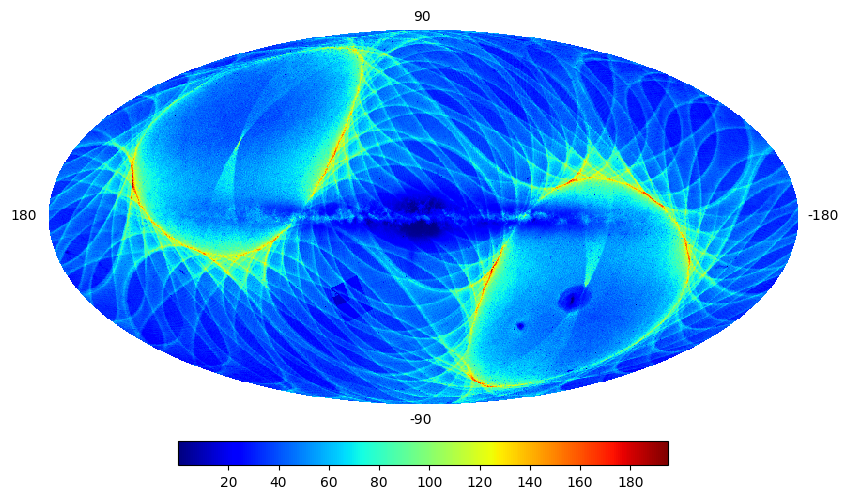}
      \caption{Median number of observations used to derive photometric magnitudes in \fieldName{gaia_source} at different sky regions for $G_{\rm BP}$ (left), $G$ (centre), and $G_{\rm RP}$ (right).}
   \label{fig:median_nobs_sky}
\end{figure*}

The core photometric solution in \gdr{4} is produced by PhotPipe and the results are provided in the \fieldName{all_source_photometry} table and the tables of
epoch photometry, see \citealt{DR4-DPACP-281}. The calibration of $G$ photometry from the more specialised pipelines, SEAPipe, SIF CF, and SSO, is also delivered by PhotPipe, but we will here focus on the mean photometry from the ordinary
pipeline. 

In  \fieldName{all_source_photometry}, with a total of 2\,750\,168\,309 sources
having $G$ photometric magnitudes, 75\% and 79\% of them have also BP and RP
photometry, respectively. The mean number of observations from which the mean
photometry was built is 359 for $G$, 29 for $G_{\rm BP}$, and 27 for $G_{\rm
RP}$.  However, this table contains a large number of spurious sources and
sources with a very poor observational history, cf.\ \secref{sec:cpipe}.  When
looking at the more well-behaved selection in \fieldName{gaia_source} of
2\,000\,033\,276 sources, the percentage of sources having XP mean magnitudes
increases to 86\% in BP and 90\% in RP.  For this selection, 
the mean number of observations increases to 498 in $G$, 41 in BP, and 37 in RP. 

\begin{figure}[ht!]
   \centering
   \includegraphics[width=\hsize]{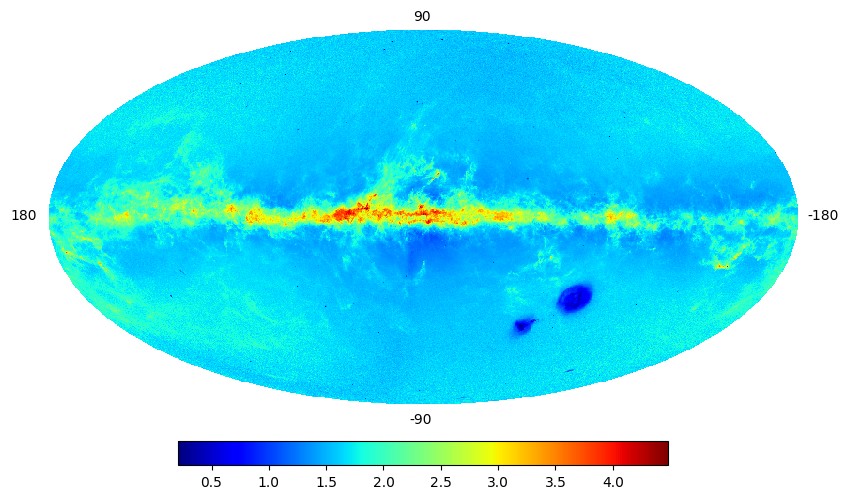}
      \caption{Mean $G_{\rm BP}-G_{\rm RP}$ colour in \fieldName{gaia_source} at different sky regions.}
   \label{fig:meanbprp}
\end{figure}

Figure~\ref{fig:median_mag_sky} shows the median magnitudes as a function of
sky position. We notice here faint imprints of the scanning-law and rather
bright median magnitudes in very dense areas, e.g.\ near the Galactic centre,
\new{where faint sources are missing due to crowding and instrument limits on the number of
simultaneous observations}.
Similarly, \figref{fig:median_nobs_sky} shows the distribution in the sky of
the median number of observations, where we notice a HEALPix-delimited area
near Galactic position ($40\degr, -35\degr$) with a reduced number of
observations for both BP and RP. This artefact is, however, not seen in
Fig.~\ref{fig:meanbprp}, showing the mean $G_{\rm BP}-G_{\rm RP}$ colour for
sources having both magnitudes available.

\subsection{Issues in \texttt{all\_source\_photometry}}

As mentioned, \fieldName{all_source_photometry} includes several hundred
million poorly observed or downright spurious sources. It is therefore
little wonder, that some fields can occasionally present un-physical, or
even un-mathematical, values. The first group includes strongly negative
fluxes and an excessive number of fluxes very close to zero. The second
group includes amplitudes based on one datapoint and weighted means far
outside the range of values the mean is calculated for. Some caution is
therefore recommended when using this table for sources that were not
admitted to \fieldName{gaia_source}.

\subsection{The raw G magnitude from IDU\label{ssec:rawg}}

\begin{figure}[ht!]
   \centering
   \includegraphics[width=\hsize]{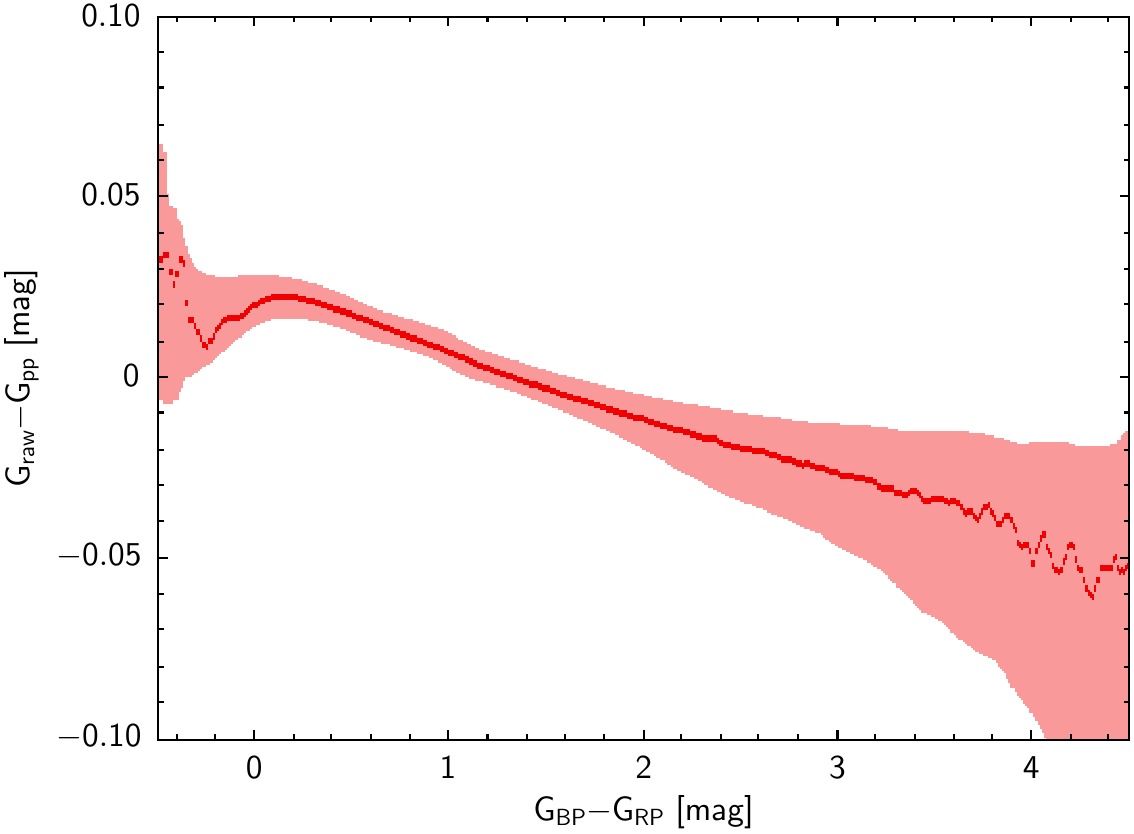}
      \caption{Comparison of the raw, $G$ photometry derived by IDU with the
   calibrated $G$ magnitude, $G_{\rm pp}$, showing the median difference. 
   The shaded area corresponds to the range of the 16th and 84th percentiles.
}
   \label{fig:diff_g_idu_pp}
\end{figure}

During the IDU process of locating image peaks and subsequently doing the cross
match, it also provides a crude estimation of the $G$ magnitudes of each
source. It is based on the flux in the actual images and a coarse calibration
taking large-scale differences between CCDs into account, but little more than
that. It is known as the \texttt{raw\_g\_mean\_mag} and can be found in the
\texttt{all\_source\_astrometry} table. Even if crude, it is useful when
identifying cases of identity theft between sources as discussed in
\secref{sec:inconsist}. Because it is based on a simple calibration, it
deviates systematically from the final $G$ magnitude from PhotPipe as
illustrated in \figref{fig:diff_g_idu_pp}. The two magnitude estimations, based
on the same observational data, agree within a few hundredth of a magnitude and
with a clear colour dependence due to the colour-dependent calibration in
PhotPipe. To emphasise the limited accuracy and scope of the raw magnitude, it
has been artificially truncated to two decimals in the published tables.

\subsection{BP and RP photometric system}\label{sec:bprp_phot}

\begin{figure}
   \centering
   \includegraphics[width=0.48\hsize]{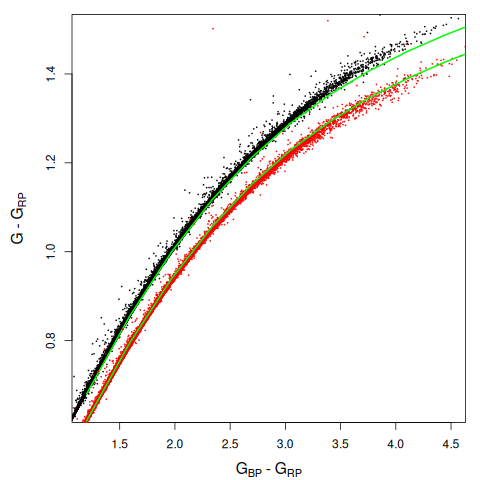}
   \includegraphics[width=0.48\hsize]{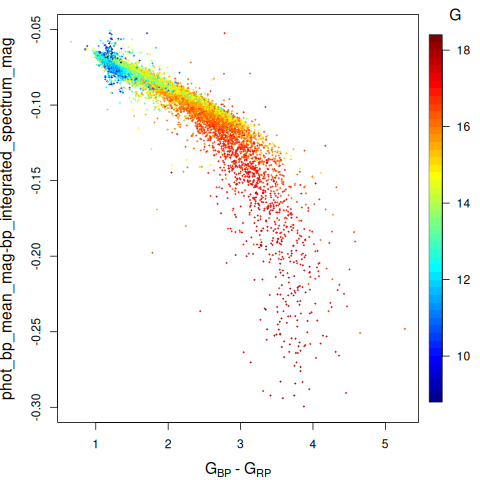}
      \caption{{\em Left:} 
      \new{\gaia colours of APOGEE Red Clump stars: dark points use the \gbp and \grp magnitudes while the red points use the magnitudes obtained through the integrated XP spectra (\fieldName{xp_integrated_spectrum}) with an arbitrary zero point. In green the expected track from the extinction law.
      {\em Right:} Difference between \gbp and \fieldName{bp_integrated_spectrum} colour-coded with the $G$ magnitude.}}
   \label{fig:redclumpcolours}
\end{figure}

The integrated \gbp and \grp magnitudes as provided in the \fieldName{all_source_photometry} and \fieldName{gaia_source} tables have followed different calibration paths and are therefore on a different photometric system than the integrated magnitudes that can be derived directly from the XP spectra and which are provided also in \fieldName{all_source_photometry} (fields \fieldName{xp_integrated_spectrum}).
Figure~\ref{fig:redclumpcolours} (left) compares the APOGEE DR17 Red Clump sample \citep{2014ApJ...790..127B} colour track with the track expected from the \cite{2019ApJ...886..108F} extinction law \new{using the DR4 passbands\footnote{https://www.cosmos.esa.int/web/gaia/dr4-passbands}}: the intrinsic Red Clump colours being centred at $\gbp-\grp=1.2$ and $G-\grp=0.68$~mag, the colour increase is driven by the extinction\new{. The curvature of the track is due to the dependency of the extinction coefficient on the extinction\footnote{\url{www.cosmos.esa.int/web/gaia/dr4-extinction-law}}.}
We see a discrepancy for red colours (corresponding to large extinctions) which was not present in \gdr{3} and is not present neither if one uses \fieldName{xp_integrated_spectrum} instead of \fieldName{phot_xp_mean_mag}.
While the difference between \grp and the integrated RP spectra\new{, for sources brighter than $G = 16$\,mag,} is globally less than 0.005~mag, the difference is large and with a strong colour term for \gbp (Fig.~\ref{fig:redclumpcolours} right). While this colour effect is linear for $G<16$, it leads to a large tail for the reddest faintest colours.
\new{Further investigations will be needed to fully understand the underlying issue, but the photometric and spectroscopic pipelines are different, so the 
passbands for the spectra are slightly different from the published ones, which are determined for the photometry. It should be kept in mind, that passbands apply to an average instrument and are different in each \gaia data release. Colour relations from a previous release therefore cannot be applied to \gdr{4}. Our advice is to use the \texttt{phot\_xp\_mean\_mag} photometry and keep in mind that the spectra and photometry are not fully in agreement.}

\subsection{Blending in XP photometry\label{ssec:xpblend}}

\begin{figure}
  \begin{center}
  \includegraphics[width=.55\hsize]{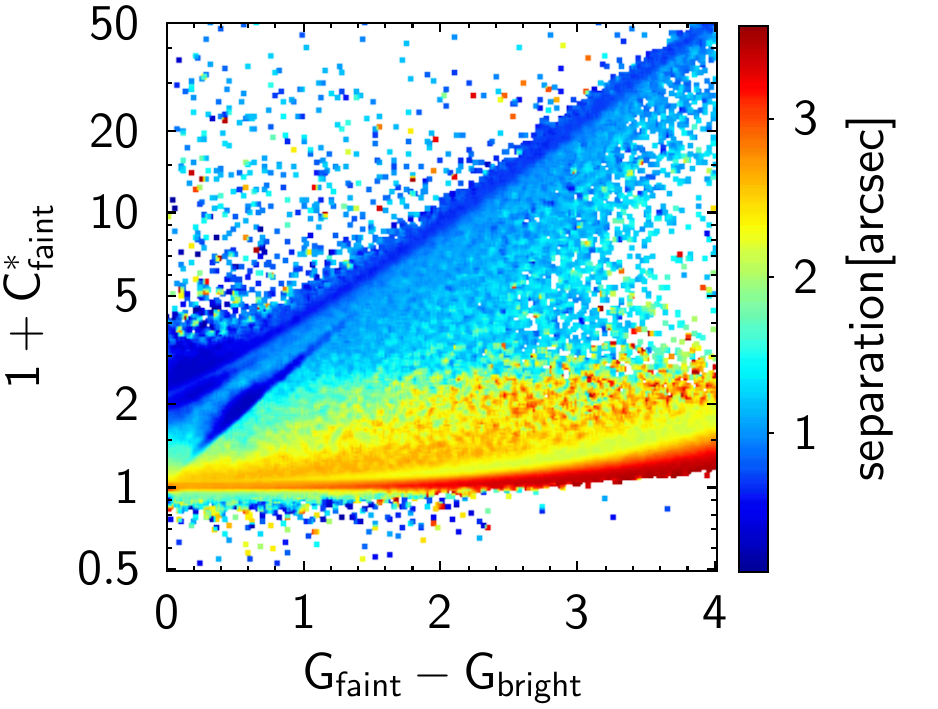}
  \includegraphics[width=.425\hsize]{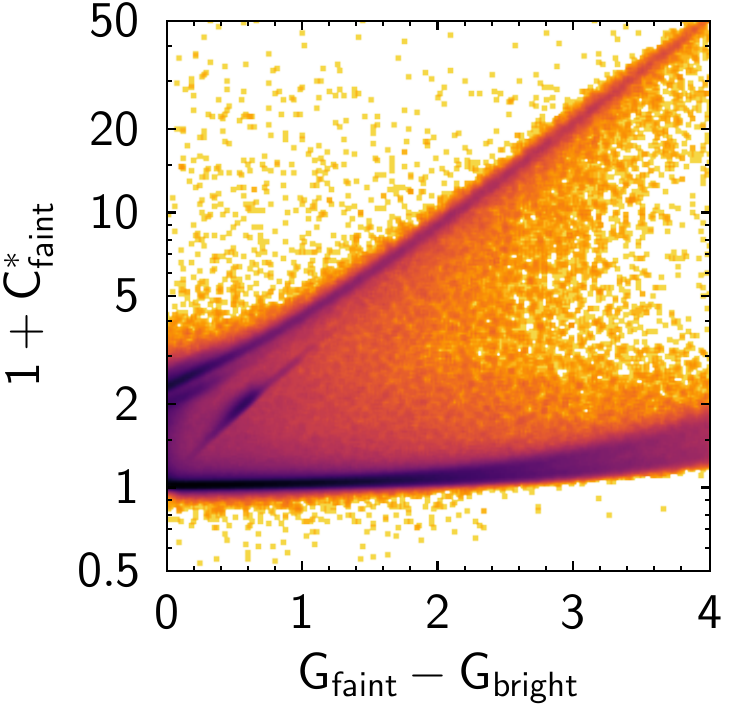}\\
  \includegraphics[width=.55\hsize]{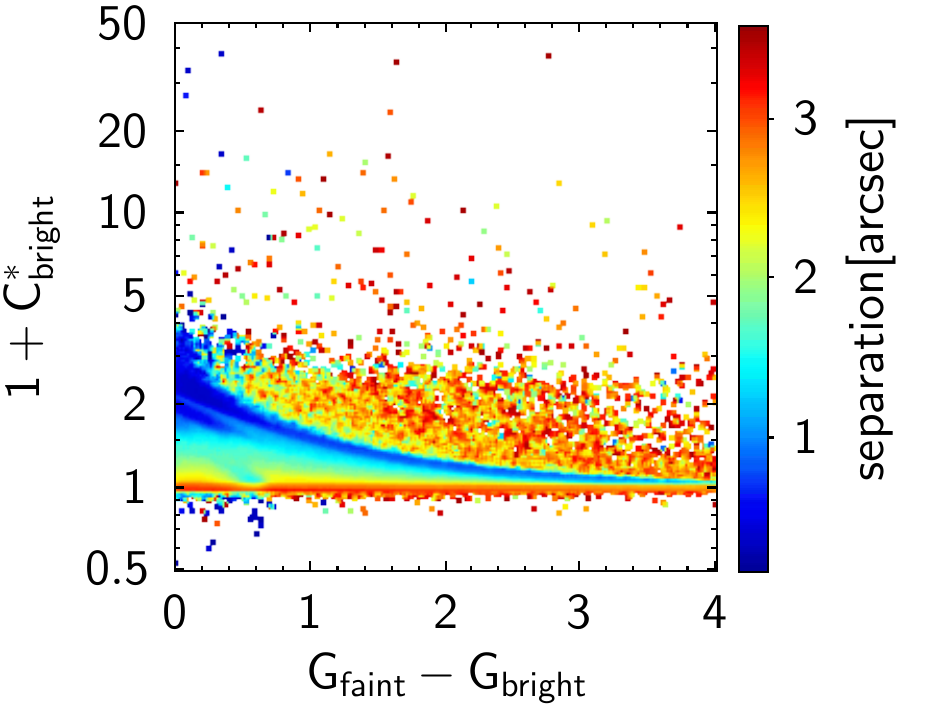}
  \includegraphics[width=.425\hsize]{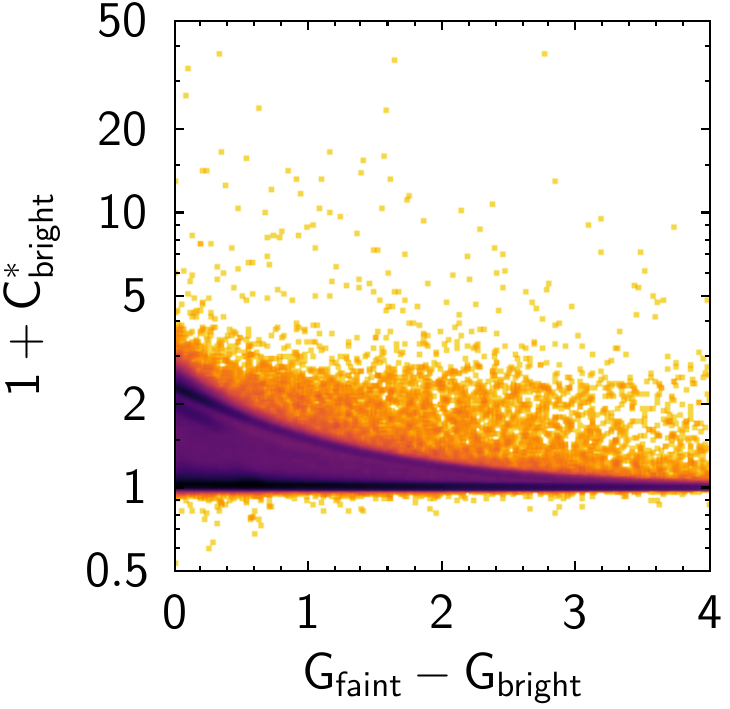}
  \caption{Distributions of $C^*$ vs.\ the difference of $G$ magnitude for pairs of sources in \texttt{gaia\_source} closer than 3\farcs 6  which also have valid radial velocity. The plots are coloured by separation (left) and density (right), for both the faint (top) and bright (bottom) component of the pair.}
  \label{fig:xp_flux_excess}
  \end{center}
\end{figure}

\begin{figure*}
  \begin{center}
  \includegraphics[width=.32\hsize]{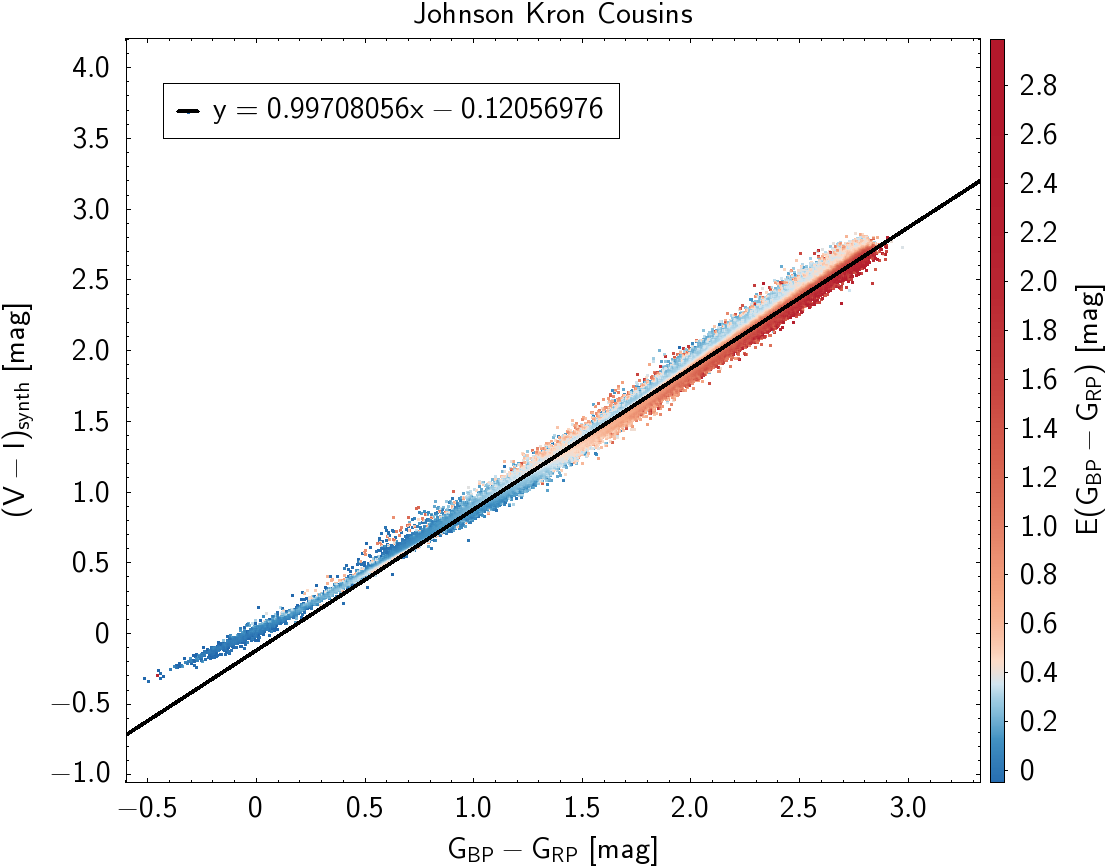}
  \includegraphics[width=.32\hsize]{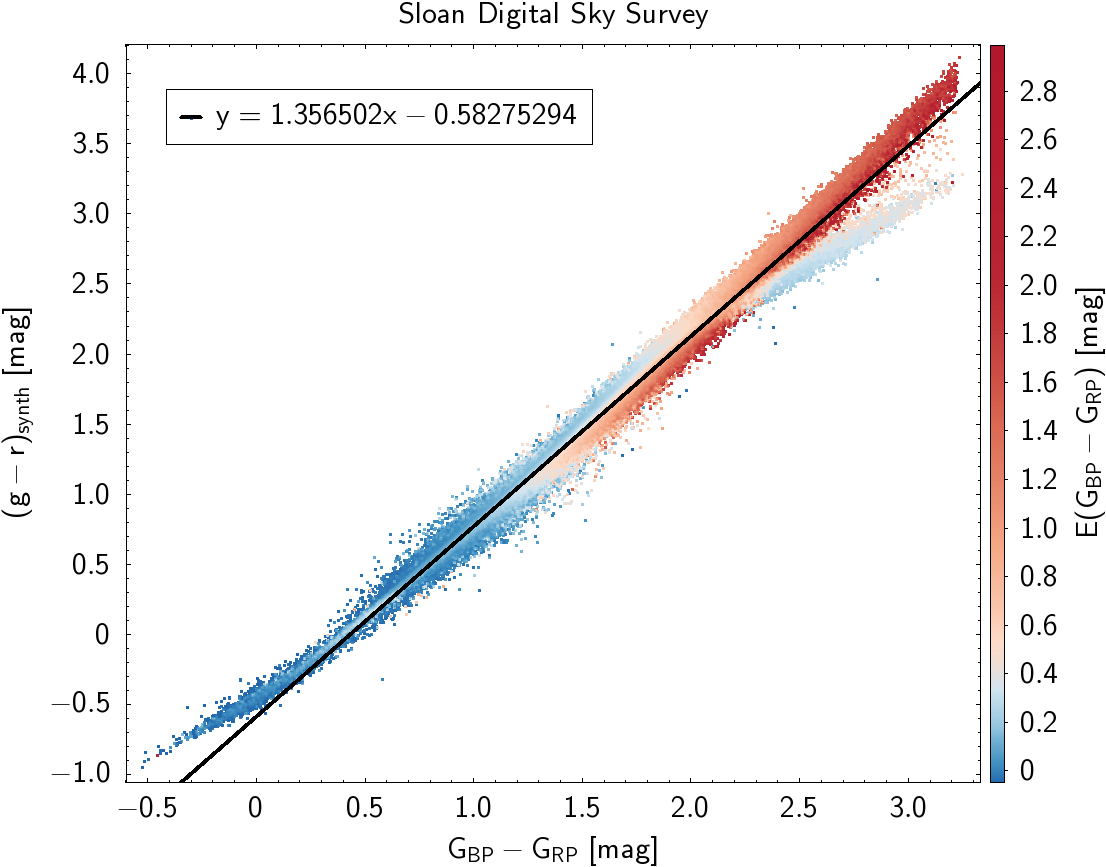}
  \includegraphics[width=.32\hsize]{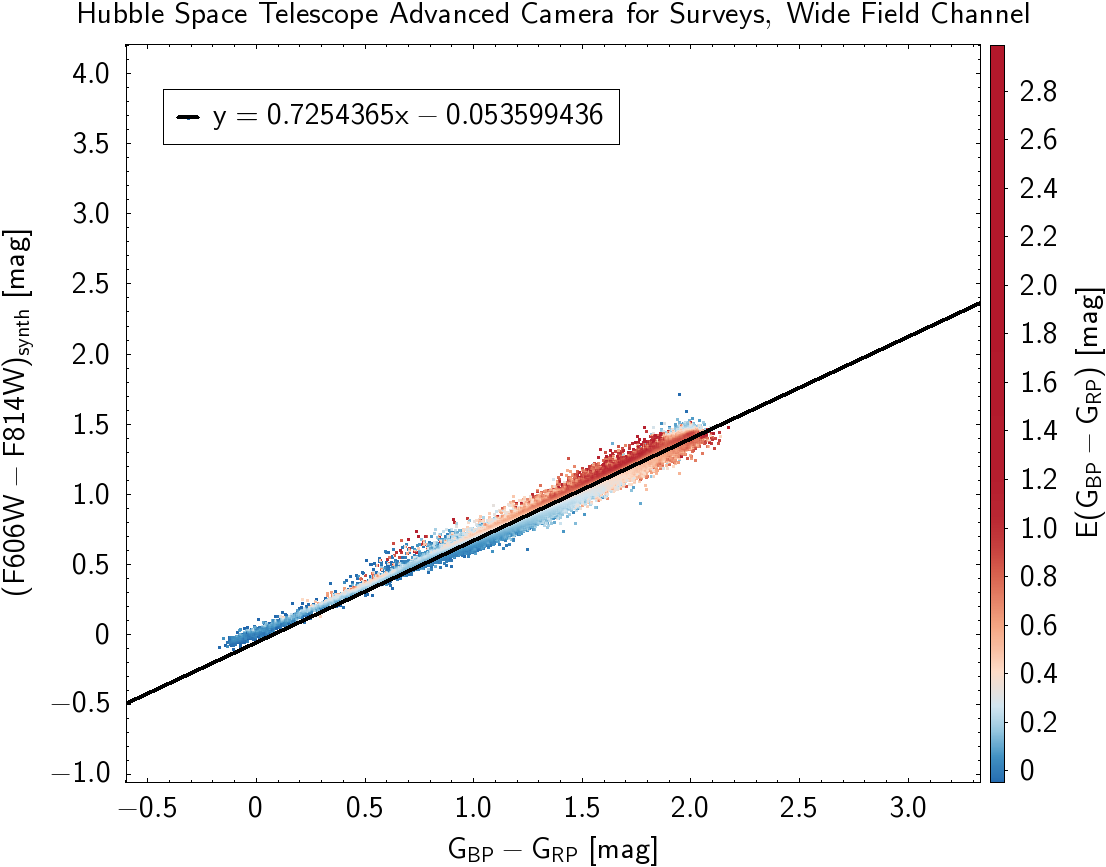}
  \caption{Synthetic colours sensitive to temperature derived from the XP spectra in three different photometric systems (see title at each panel) as a function of $\gbp-\grp$ colour. The colour index represent the colour excess in $\gbp-\grp$ included in the \texttt{gaia\_source} table. A linear fit is added to each plot as a black line.}
  \label{fig:synthphot}
  \end{center}
\end{figure*}

As is the case of astrometry and $G$ photometry, the \gbp and \grp photometry of a source may also suffer from blending and/or contamination from close companions. 
For the $G$ photometry, based of LSF fitting, sources can be distinguished at
separations as small as 100-200\mas,
while the BP and RP photometry is based on integration of
spectra and therefore susceptible to neighbour sources up to 1\farcs5-2\arcsec away.
The photometric processing pipeline attempts to remove the flux coming from the non-target source, and information about this process is provided at transit level in the \texttt{xp\_epoch\_crowding} table. There are several counters available at source level in \texttt{all\_source\_photometry} regarding the number of blended, deblended, contaminated and total transits, so the fraction of blended transits may serve as a first, rough indicator, but there is no specific field telling if blended transits contributed to the mean photometry.

Some metrics that could be useful for the detection and filtering of these cases are the flux excess $C$, introduced in \gdr{2}, and the corrected flux excess factor $C^*$, introduced in Sect.~6 of \cite{riello2021}. $C$ is defined as the ratio of the sum of BP and RP fluxes over the $G$ flux, and a correction can be subtracted from it to remove the dependency on colour, obtaining $C^*$. Sources with the expected flux distributions will have a $C^*$ close to 0, and higher values indicate that the $G$ photometry and BP and RP photometry are not consistent. This factor, however, must be used with care, as it only indicates that there is an inconsistency between the different bands but, as pointed out in Sect.~9.4 of \cite{riello2021}, it does not indicate where the inconsistencies come from. As an example of how the corrected excess factor could be used, \figref{fig:xp_flux_excess} shows the distribution of $C^*$ vs.\ the difference of $G$ magnitude for pairs of sources closer than 3\farcs6, a separation that allows the two components of the pair to be inside the same window. Not surprisingly, the plot shows that the faint component will report a higher $C^*$ with increasing magnitude difference and decreasing separation, while the brighter source will notice a much smaller effect. It is clear from the plots, that a large fraction of these sources are affected by blending.

In \gdr{3}, $C$ was provided, but in \gdr{4} neither $C^*$ nor $C$ are given. However, the ESA Archive provides the user defined function \texttt{gaia\_phot\_bp\_rp\_excess\_factor\_corr}\footnote{see \url{https://www.cosmos.esa.int/web/gaia-users/archive/writing-queries\#adql_syntax__S2.4} }, which computes the corrected flux excess for \gdr{3} and \gdr{4}. Users that access the data by other means will have to compute the factors themselves, using the polynomial $f$ provided in \cite{DR4-DPACP-281} for $C^*$.

\subsection{Synthetic photometry from the XP spectra}

A selection of 566\,546\,415 sources are included in the \fieldName{synthetic_photometry_gspc} table, with their synthetic photometry in different photometric systems (Johnson-Kron-Cousins, SDSS, and Hubble ACS/WFC) derived from their XP mean spectra. The number of sources having a given synthetic magnitude depends on the availability and quality of the XP spectra in the wavelength range of the passband (see \citealt{DR4-DPACP-286} for details). For instance, the most ultraviolet passbands ($U$ and $u$) are only provided for 6\% of the sources.

Figure~\ref{fig:synthphot} compares the $\gbp-\grp$ colour with some temperature index in the photometric systems provided in the synthetic photometry table. It can be noticed how in general lines the represented colours vary linearly. The exception is at the blue and red edges, when the synthetic photometry is expected to be deviating due to loss of efficiency.

\section{Inconsistencies between pipelines\label{sec:inconsist}}

When more than one pipeline provide results for what presumably is the same
source, results may differ in various ways. We may see slight, statistical
deviations, we may see more systematic deviations, and we can see wildly
disagreeing values, where it is no longer clear if we are actually dealing
with the same source.
In a practical sense,
a source is defined through the cluster of transit peaks that the IDU cross
match assigned a certain \texttt{source\_id}. Depending on which transits
are excluded, two astrometric pipelines may find significantly different
positions, or an astrometric and photometric pipeline may find results that
in reality do not correspond to the same astrophysical object. An additional
level of complexity is reached in the consolidation process leading to
\texttt{gaia\_source}, where source identity between pipelines is accepted
based on rather generous criteria.

\subsection{Comparison of astrometric pipelines\label{sec:apipe}}

\tabref{tab:ast_origin} lists the seven different astrometric pipelines
contributing to \texttt{gaia\_source}. They all use the same calibrations
and attitude, and the four NSS pipelines use the same image parameters as
AGIS but applying more refined source models. There is therefore little
reason to suspect systematic differences between these five pipelines.
SEAPipe, on the other hand, combines all available images and do not use
the IDU image parameters explicitly, and SIF CF uses an independent set of
observations from the sky mappers, and thereby an independent set of cross
match and image parameters.

\begin{figure}[ht!]
   \centering
   \includegraphics[width=\hsize]{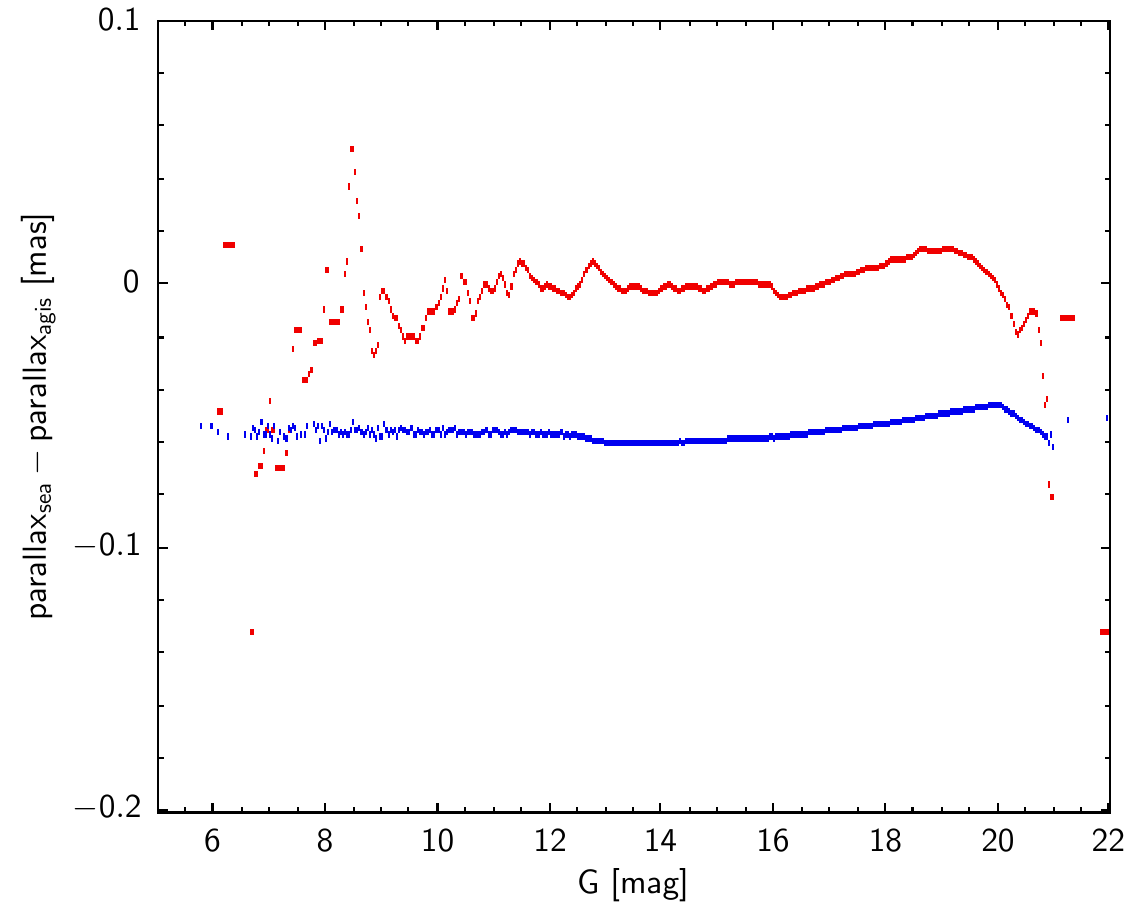}
      \caption{Parallax comparison between SEAPipe and AGIS solutions 
differing less than 5\,mas in position and avoiding those declared `unreliable', showing median value -- in red -- versus the $G$ magnitude.
\new{This falls much closer to zero than the AGIS bias, shown in blue, and calculated as}
the median \texttt{tentative\_parallax\_bias}.
}
   \label{fig:diff_gse_plx}
\end{figure}

\figureref{fig:diff_gse_plx} shows median differences for the parallax,
comparing AGIS and SEAPipe solutions for a representative subset of
well-behaved solutions with a clear cross-match. The median differences are
generally within a few dozen \muas, and systematic deviations are only
indicated for the very brightest and faintest sources.  The figure also shows
the -- much larger -- {\tt tentative\_}{\tt parallax\_bias} for the AGIS solutions, with
values close to $-60$ \muas. It seems clear from the figure, that SEAPipe
parallaxes have a bias very similar to the one for AGIS.
\new{We therefore recommend to use the same bias correction for SEAPipe
solutions as the one provided for AGIS. The recipe is described in
\cite{DR4-DPACP-207} and a python code is available.}

\begin{figure}[ht!]
\centering
\includegraphics[width=\hsize]{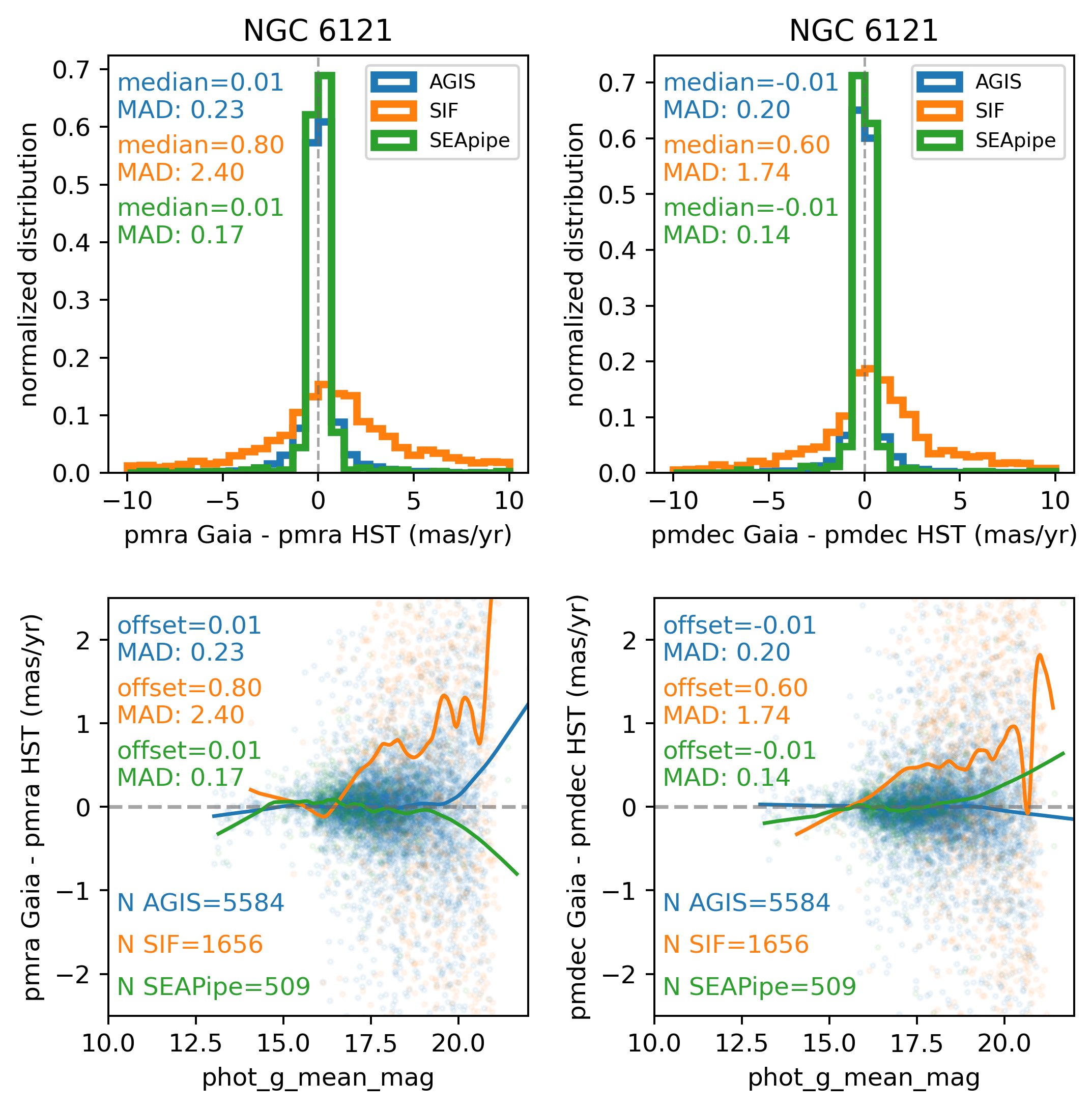}
\caption{\new{{\em Top}:} distributions of the proper motion residuals (\gaia\ minus HST) for
the globular cluster NGC~6121 of three astrometric pipelines. 
The statistics are expressed in \masyr. \new{{\em Bottom}: proper motion residuals
as a function of the magnitude \texttt{phot\_g\_mean\_mag}.
Statistics and LOWESS curves are reported for AGIS (blue), SIF (orange), and
SEAPipe (green).}}
\label{fig:gaia_source_Deltapm_Gmag_comp_pipelines}
\end{figure}

Regarding the proper motions, similarly to what we did in
Sect.~\ref{sect_pm_HST}, we analysed the residuals between the \gaia\ proper
motions (table \texttt{gaia\_source}) and the HST proper motions \citep[from ][]{2022ApJ...934..150L} of
the globular cluster NGC~6121 for the pipelines AGIS, SIF, and SEAPipe.
In this case the selection was done by neglecting the flag
\texttt{unreliable\_astrometry} since this is not assigned to most of the SIF and SEAPipe measures.
Their distributions in \new{the top panels of} Fig.~\ref{fig:gaia_source_Deltapm_Gmag_comp_pipelines}
and the reported statistics show that AGIS and SEAPipe are in good agreement, while
the SIF measures show a shift in zero point and a larger dispersion.  \new{The bottom panels of Fig.~\ref{fig:gaia_source_Deltapm_Gmag_comp_pipelines}
show the systematic offset of the SIF pipeline, in particular at faint
magnitudes. It should be recalled that SIF images are acquired in samples binned 2$\times$2 pixels and thus they are of a lower quality in the along-scan direction compared to the nominal \gaia data. }

\begin{figure}[ht!]
   \centering
   \includegraphics[width=\hsize]{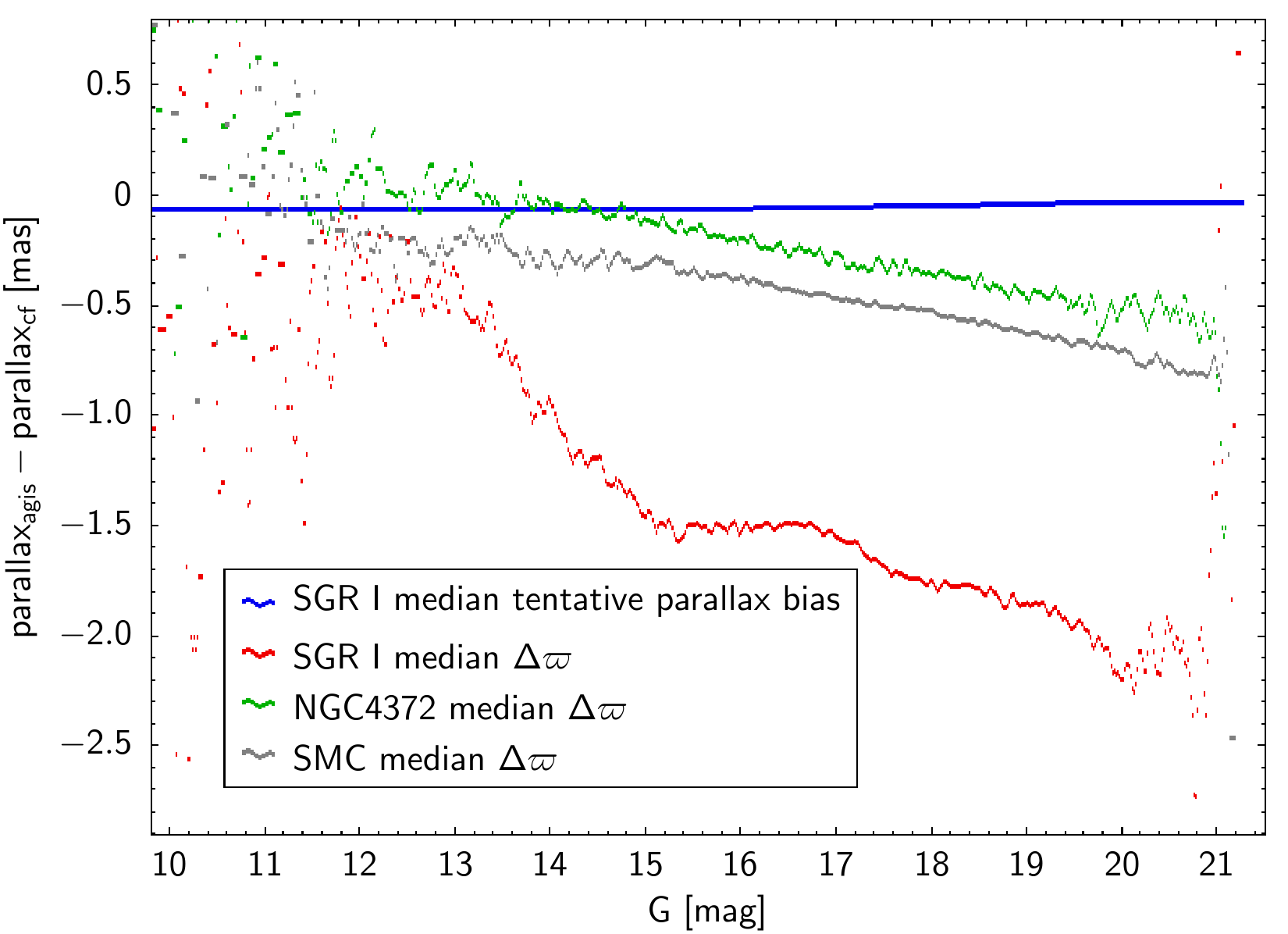}
      \caption{Parallax comparison between SIF CF and AGIS solutions for three crowded fields (SGR I, NGC4372, and the SMC), showing the median difference in parallax (in red, green, and grey, respectively) versus the $G$ magnitude.
The median \texttt{tentative\_parallax\_bias} of SGR I is shown in blue as a representative case for all crowded fields.
}
   \label{fig:diff_cf_plx}
\end{figure}

Systematic differences are observed between the astrometric parameters derived
from the SIF CF and the AGIS solution. \figureref{fig:diff_cf_plx}  illustrates
the parallax differences between the SIF CF and AGIS solutions for three
representative crowded fields (SGR I, NGC 4372, and the SMC), showing the
median parallax difference as a function of $G$ magnitude. These differences
are substantially larger than those between SEAPipe and AGIS. Similar
systematic patterns are present in the remaining crowded fields and can also be
found in the proper motions. Further discussion of these effects is provided in
\cite{DR4-DPACP-204}, \new{together with recipes
for how to correct them. However,} 
there is no bias estimation provided in
\texttt{gaia\_source}.
\new{For some applications the SIF CF proper motions and parallaxes are not
useful, even with these corrections, and they can be skipped checking the \texttt{astrometry\_origin} field.}

\subsection{Source identity\label{ssec:id}}

\begin{figure}[ht!]
   \centering
   \includegraphics[width=\hsize]{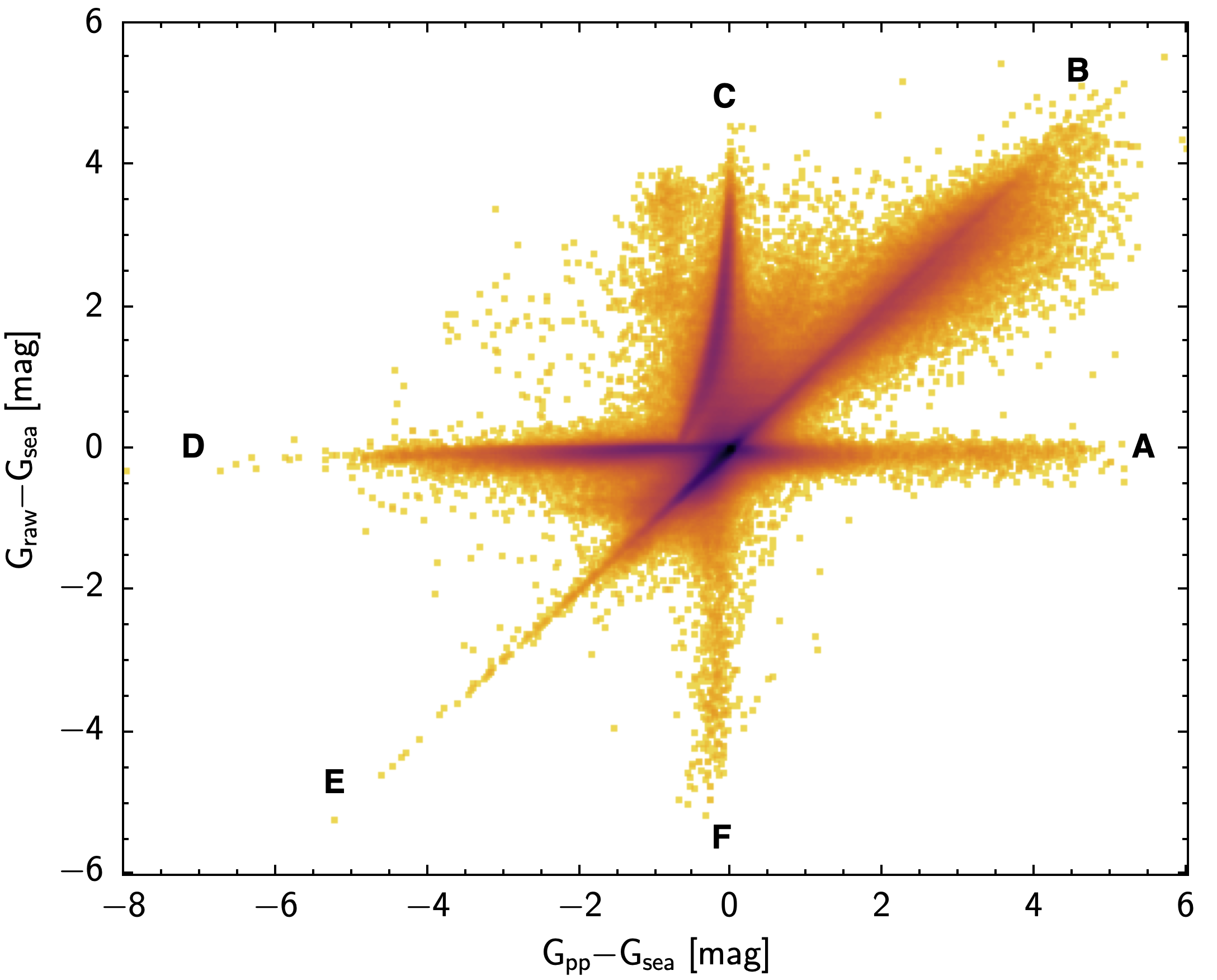}
      \caption{Comparison of $G$ magnitudes for presumably the same sources
as determined by three pipelines: PhotPipe ($G_{\rm pp}$), SEAPipe ($G_{\rm sea}$)
and in IDU ($G_{\rm raw}$). The plot is based on a random selection of 28 million
sources.
\new{The branches labelled A to F are discussed in the text.}
}
   \label{fig:diff_triple_g}
\end{figure}

\new{An entry in \texttt{gaia\_source} typically takes its astrometry from AGIS
and its photometry from PhotPipe. For a close source pair, both astrometry
and photometry may refer to either a resolved component or a blend. There is
then a risk, that astrometry refers to a blend but photometry to a single
component or vice versa. These situations may render source identifiers
misleading. Comparing $G$ magnitudes from IDU, PhotPipe, and SEAPipe can help
identifying these inconsistencies.}

In \figref{fig:diff_triple_g} we show comparisons of $G$ magnitudes from IDU
($G_{\rm raw}$), PhotPipe ($G_{\rm pp}$) and SEAPipe ($G_{\rm sea}$) for a
random set of sources. By construction, these are sources having a close neighbour. Here, a quarter of
the sources disagree by more than 0.2\,mag between pipelines.  The figure is
dominated by six branches\new{, A to F,} with a length of several magnitudes.  Five of the
branches are rectilinear and the last one is curved. The identity of sources is
the one established in the \texttt{all\_source\_match} table using a 120\,mas
criterion in separation.

The complexity of the figure does not allow a full account of all cases, but we
will mention some typical cases. For the curved \new{C-}branch, PhotPipe
and SEAPipe almost agree, but PhotPipe being somewhat brighter, while IDU gives much
fainter magnitudes. Here, PhotPipe gives a blended magnitude, IDU the magnitude
for the faint component, and SEAPipe the (resolved) magnitude for the brighter
component. IDU cross match is targeting the faint component and correctly
includes also blended transits taking care to flag the blended ones as
`blended'. PhotPipe does not take this information into account, assuming that SEAPipe will deal
with complex cases, and provides a blended magnitude. AGIS sees too few
resolved observations, so the separation is typically modest, and concentrates
also on the blended transits. Because AGIS processes the two components
independently, it will find practically the same photo-centre-like solution for
both. We then have duplicated solutions of which the `best' will enter
\texttt{gaia\_source}. In this case, the best happens to be the one with the
\texttt{source\_id} of the fainter IDU component, and we therefore see the
fainter of the raw magnitudes. The curved \new{C-}branch therefore represents
the case, where both AGIS and PhotPipe give solutions for the photo-centre.  
Because AGIS uses blended observations, it has effectively moved the fainter
component near the position of the brighter, leaving a gap, which ideally
would have been filled by the fainter SEAPipe component.

In the upper diagonal, \new{B-branch}, IDU again indicates the fainter component,
and PhotPipe agrees. However, AGIS may again prefer a blended solution,
shifting the astrometry towards the brighter SEAPipe component. 
The fainter PhotPipe magnitude is then associated with the photo-centre, which
is bad.

In the lower diagonal \new{(E-branch)} the situation is opposite, IDU and PhotPipe indicate
the brighter magnitude, but SEAPipe the fainter. This suggests an issue with
the SEAPipe solution, while both AGIS and PhotPipe give resolved solutions.

On the horizontal line, \new{D--A}, SEAPipe agrees with the IDU intentions, so AGIS is
consistent with SEAPipe, but PhotPipe has landed either on the opposite component or on a blend, so AGIS and PhotPipe are again in disagreement.

\new{Finally, the sparsely populated F-branch represents faint components,
where IDU, however, gives a magnitude closer to the bright component, so the
two components have been difficult to distinguish in the cross match. These are
also cases where the astrometric SEAPipe solution lies 
 $0\farcs7$ to $1\farcs3$
from the parent source, i.e.\ at the limits of the SEAPipe range.  In
\texttt{gaia\_source}, the $G$ magnitude corresponds to the fainter component as
expected.}

Here, we have just given examples of what can happen, but not covered all
possible situations.  Fortunately, for the vast majority of sources in
\texttt{gaia\_source} there are no conflicts, but they are frequent enough that
we should be on our guards. For 99\% of the sources in \texttt{gaia\_source},
AGIS does not use blended images \new{(${\tt blended}=0$)}, and PhotPipe $G$ photometry can then be
trusted if it agrees with \new{the raw IDU magnitude, cf.\ \secref{ssec:rawg},
within a limit that depends on the use case. When} the astrometry comes from SEAPipe,
PhotPipe photometry can be trusted if it is confirmed by SEAPipe, \new{i.e.\
by \texttt{phot\_g\_mean\_mag} in the \texttt{gaia\_source\_environment} table}. 
If AGIS is based partly or fully on blended images (${\tt blended} >0$), the
astrometry may be compromised, IDU may refer to either component, and
PhotPipe may be providing a blended $G$ magnitude. Obviously, this is a
situation where caution is needed.

\section{Low resolution spectra\label{sec:xp}}

\begin{figure*}
  \begin{center}
  \includegraphics[width=4.5cm]{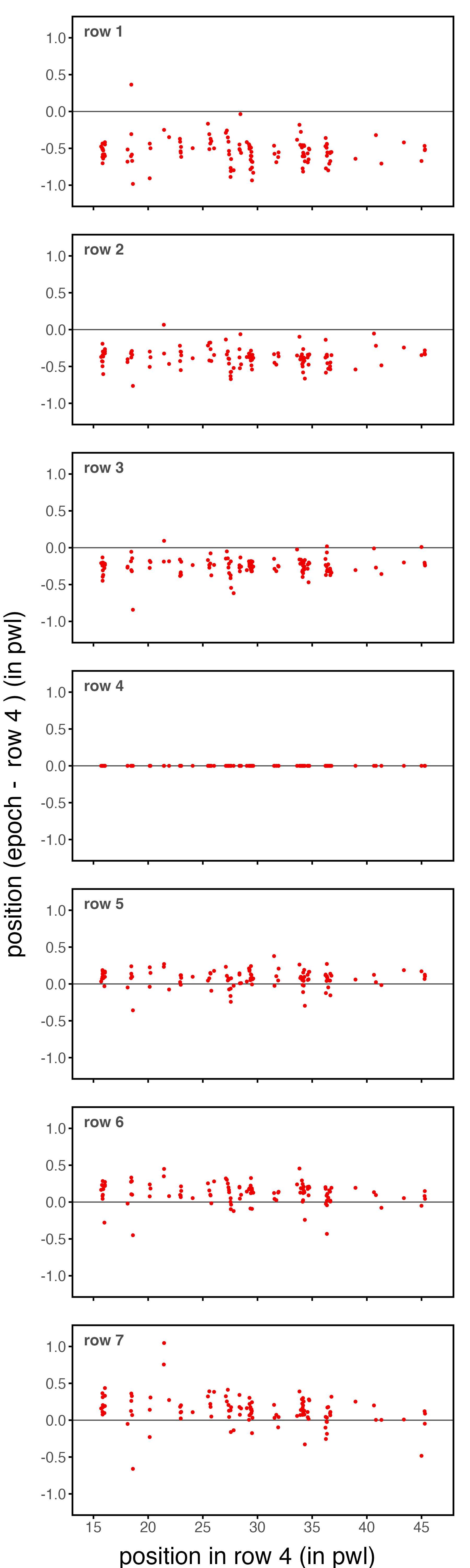}
  \includegraphics[width=4.5cm]{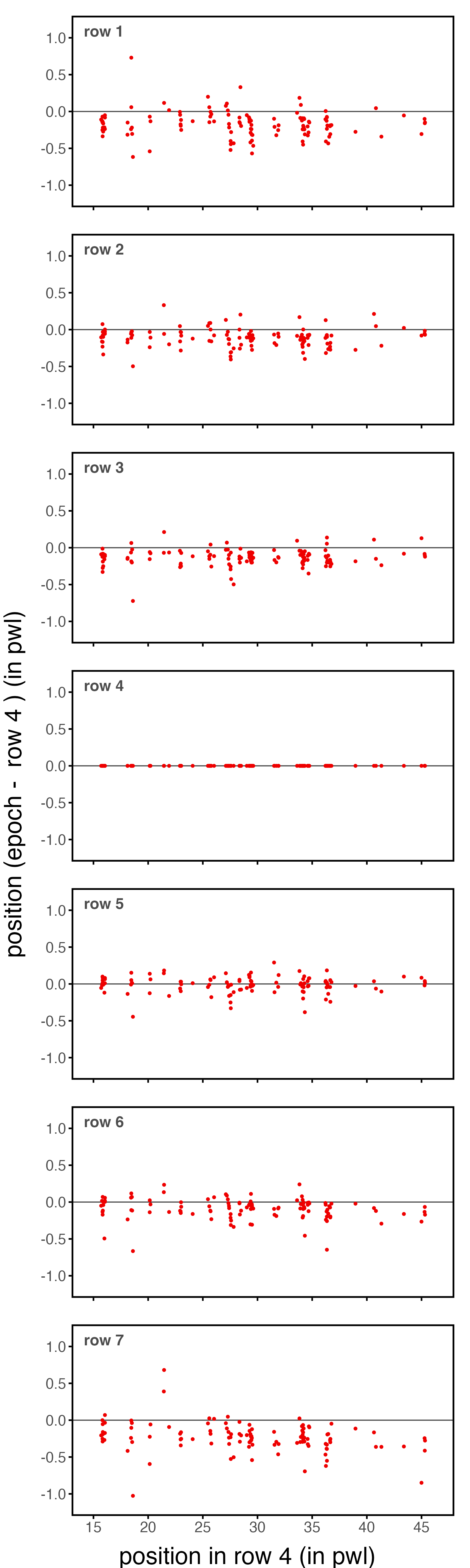}
  \includegraphics[width=4.5cm]{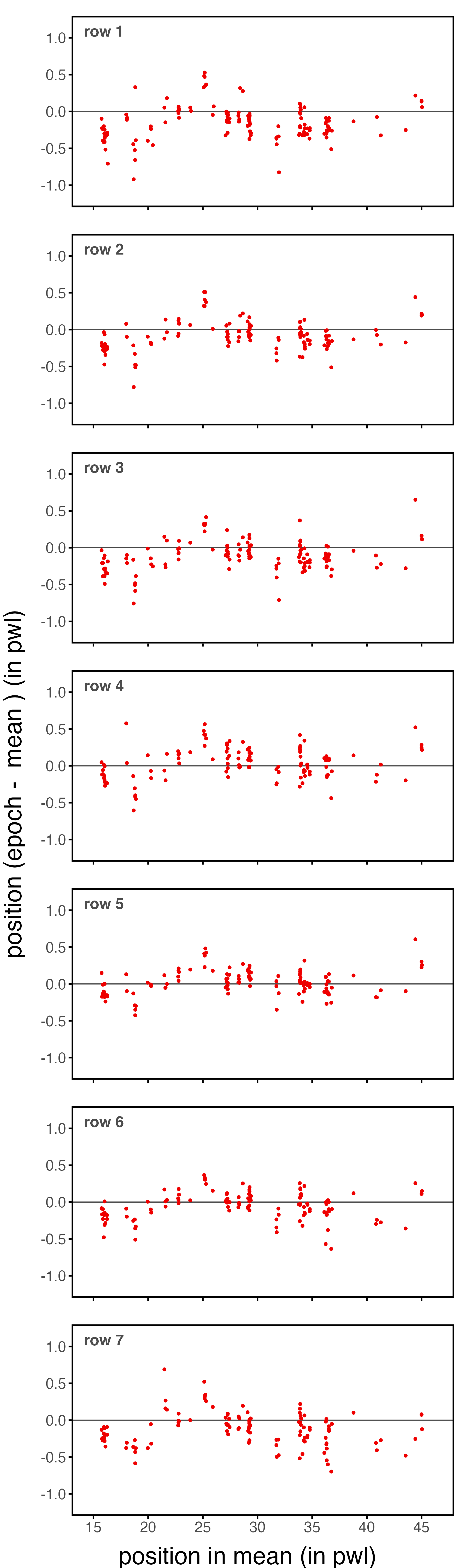}
  \caption{{\em Left column:} Difference between the position of spectral features in different CCD rows and the corresponding position in row 4. {\em Middle column:} The same as for the left column, after applying the correction. {\em Right column:} Difference in position after correction, with respect to the mean spectra. All data is for RP, and gate 11.}
  \label{fig:epoch_alignment}
  \end{center}
\end{figure*}

\begin{figure}
  \begin{center}
  \includegraphics[width=0.45\textwidth]{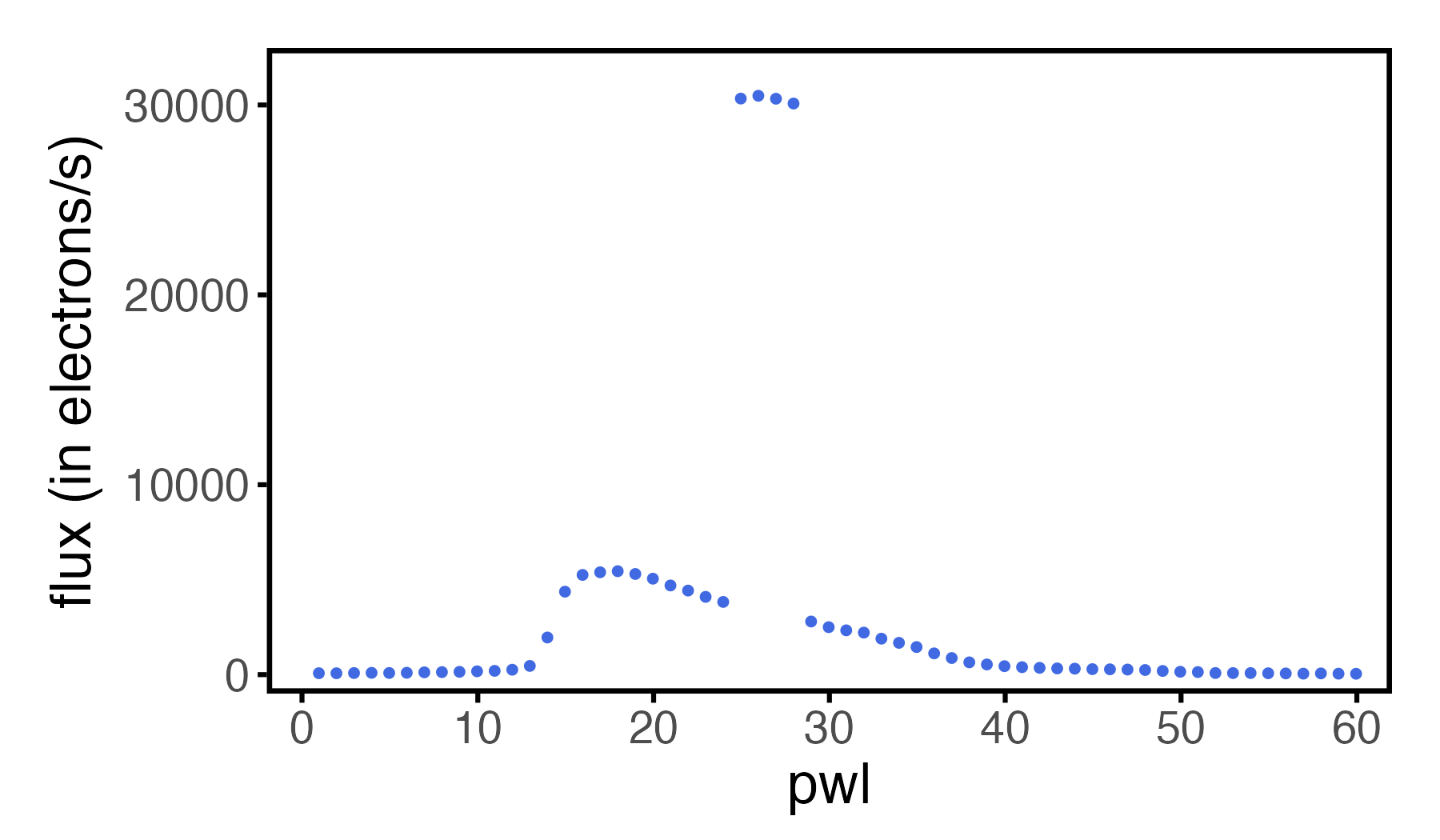}
  \caption{BP epoch spectrum for \fieldName{transit\_id} \texttt{62635774238934708}, showing four samples affected by a charge injection near the centre of the spectrum.}
  \label{fig:charge_injection}
  \end{center}
\end{figure}

The low resolution spectra in \gdr{4} are subject to a number of changes as compared to \gdr{3}. Mean spectra are provided for all \gaia sources, and are no longer subject to a magnitude cut. Furthermore, the basis functions in which the internally calibrated mean spectra in the Blue Photometer (BP) and Red Photometer (RP) are represented have changed from Hermite functions to B-splines. In addition to the mean spectra, also epoch spectra are provided as well as a table with detailed information on crowding.

\subsection{XP epoch spectra}

The epoch spectra are not represented by basis functions, but consist of flux samples on a grid of pseudo-wavelengths, `pwl'. In contrast to the mean spectra, the epoch spectra are not calibrated to a common flux scale. \cite{DR4-DPACP-288,DR4-DPACP-282}, and \cite{DR4-DPACP-287} provide a detailed description of the \gdr{4} low resolution spectra, their calibration, and their usage.
While the epoch spectra are not calibrated in flux, some pre-calibration steps have been applied to them \citep{DR4-DPACP-288}. These pre-calibration steps include a relative alignment of the pseudo-wavelength axes of the individual epoch spectra. A systematic comparison of the pwl position of spectral features in epoch spectra of the same source observed in different CCD rows within the focal plane, and different activated gates for an effective reduction of exposure time \citep{2016A&A...595A...1G}, has however revealed remaining deficits in the pwl alignment. \cite{DR4-DPACP-282} provide estimates for these shifts, for BP and RP, depending on CCD row, activated gate, and field of view. These shifts can be subtracted from the pwl-axis in order to improve the relative alignment of epoch spectra taken in different CCDs within the focal plane, and different gate activations and field of views. The effect of these correction is shown in Fig.~\ref{fig:epoch_alignment}, for the case of gate~11 (which is identified as \fieldName{bp/rp\_gate} = 3 in the epoch spectrum table) in RP. Spectral features, i.e.\ emission or absorption features, have been fitted in 25 emission line stars and M-type stars using a simple model, in order to determine their position in epoch spectra in different CCD rows and with different gate activations. All transits in one gate, CCD row, and of both fields of view were combined. The left column of Fig.~\ref{fig:epoch_alignment} shows the difference in position of these features with respect to their position in CCD row 4, as a function of position in CCD row 4, for the CCD rows 1 to 7. The central column shows the same data after subtracting the shifts provided by \cite{DR4-DPACP-282} as a correction. The positions of the spectral features align better after subtracting the correcting shift, though small systematic effects still remain.\par
While the correction to the pwl-axes of the epoch spectra aligns them with respect to each other, some systematic differences between the pwl-axes of the epoch spectra and of the corresponding mean spectrum of a source might remain. These differences depend also on the spectral shape of the source. The right column of \figref{fig:epoch_alignment} illustrates this effect. It shows the differences between the position of the spectral features after correction and the position in the mean spectrum of each source. Strong differences in position are visible, depending on the pwl position within the spectra. Although the effect appears to be systematic, it in fact also depends on the spectral shape of the sources, and no general correction is possible. It is therefore advisable to not directly compare the pwl-axes of epoch spectra and the corresponding mean spectrum.\par
The pre-processing of the epoch spectra also includes the identification of outliers and non-reliable flux values. Identified unreliable flux values are flagged as masked in the epoch spectra table (i.e.\ their indices within an epoch spectrum is listed in \fieldName{bp/rp\_masked_samples}). One reason for flux samples being non-reliable results from charge injections. Charge injections are groups of four consecutive flux samples in which the flux has been artificially increased as part of the mitigation strategy for charge transfer inefficiency \citep{2016A&A...595A...1G}. Charge injections can occur anywhere within an epoch spectrum obtained without gate activation (i.e.\ \fieldName{bp/rp\_gate} = 4), and the four affected samples have a similar artificial flux level corresponding to some $10^4$ electrons per second. The flux samples affected by charge injections are thus unreliable, however, they have never been masked, and they might affect the analysis of epoch spectra. An example epoch spectrum is shown in Fig.~\ref{fig:charge_injection}. Four consecutive samples with increased flux values are clearly visible in the centre of the BP spectrum. None of the samples in this epoch spectrum are listed as masked.

\subsection{XP mean spectra}

XP mean spectra are represented as a linear combination of basis functions in BP and RP, respectively, and the coefficients of this linear combination are provided for each source, together with the errors and the correlation matrix \citep{DR4-DPACP-282}. The basis functions can either represent the mean spectrum as internally calibrated (i.e.\ as fluxes expressed in electrons per second as a function of pseudo-wavelength) or as externally calibrated (i.e.\ as power per unit of area and wavelength as a function of wavelength). When computing the linear combination of the basis functions for the internally calibrated spectra, and comparing it with the epoch spectra of the source, one observes that spectral lines can get smoothed out in the mean spectrum. This effect is particularly strong towards the edges of internally calibrated mean spectra, and can become so strong that local maxima present in all epoch spectra of a particular source do not correspond to a local maximum in the corresponding mean spectrum.\par
Furthermore, the condition number of the correlation matrices of the mean spectra of both BP and RP, can become very large, and so large that the reconstructed covariance matrix can in some cases become numerically singular in double precision. This effect is magnitude-dependent, and only less than one percent of the sources fainter that $G \gtrsim 11$ are affected. For the brightest sources more than 10\% are affected. As a consequence, for some sources the covariance matrix might not be invertible.

\subsection{Comparison with external spectra}

\begin{figure}
  \begin{center}
  \includegraphics[width=4.4cm]{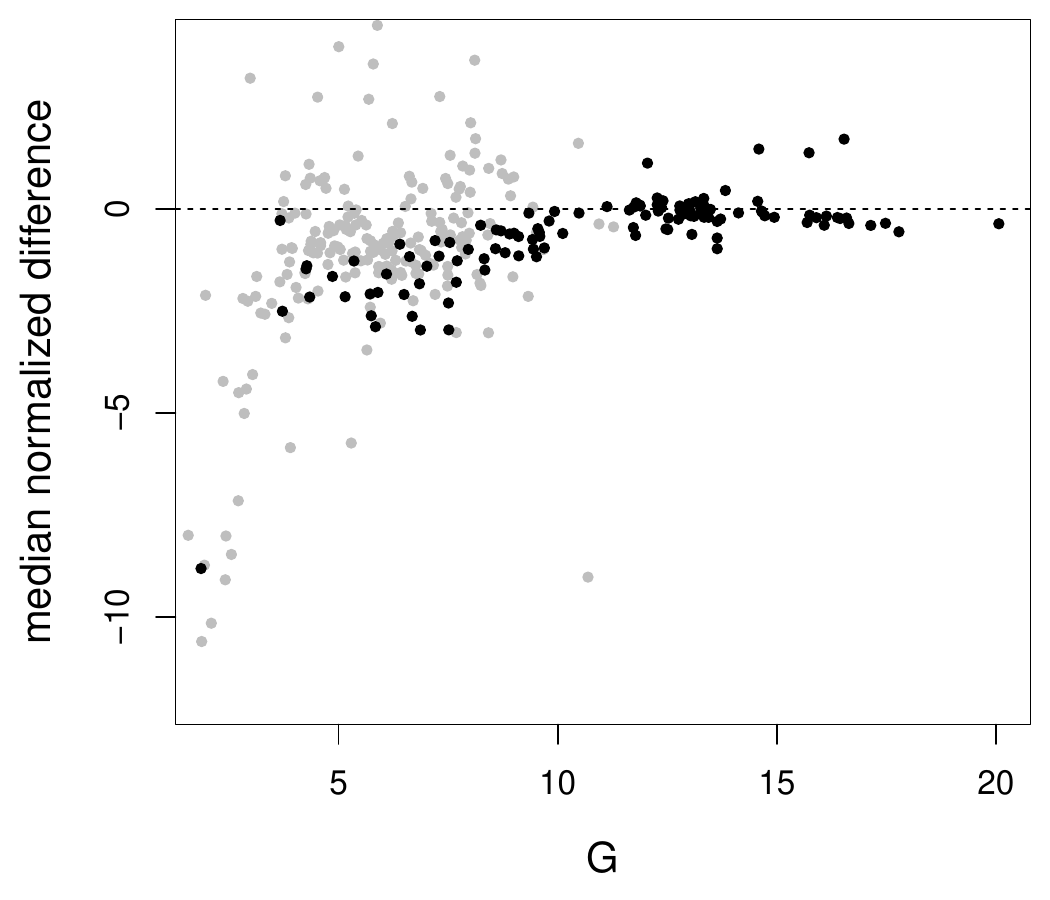}
  \includegraphics[width=4.4cm]{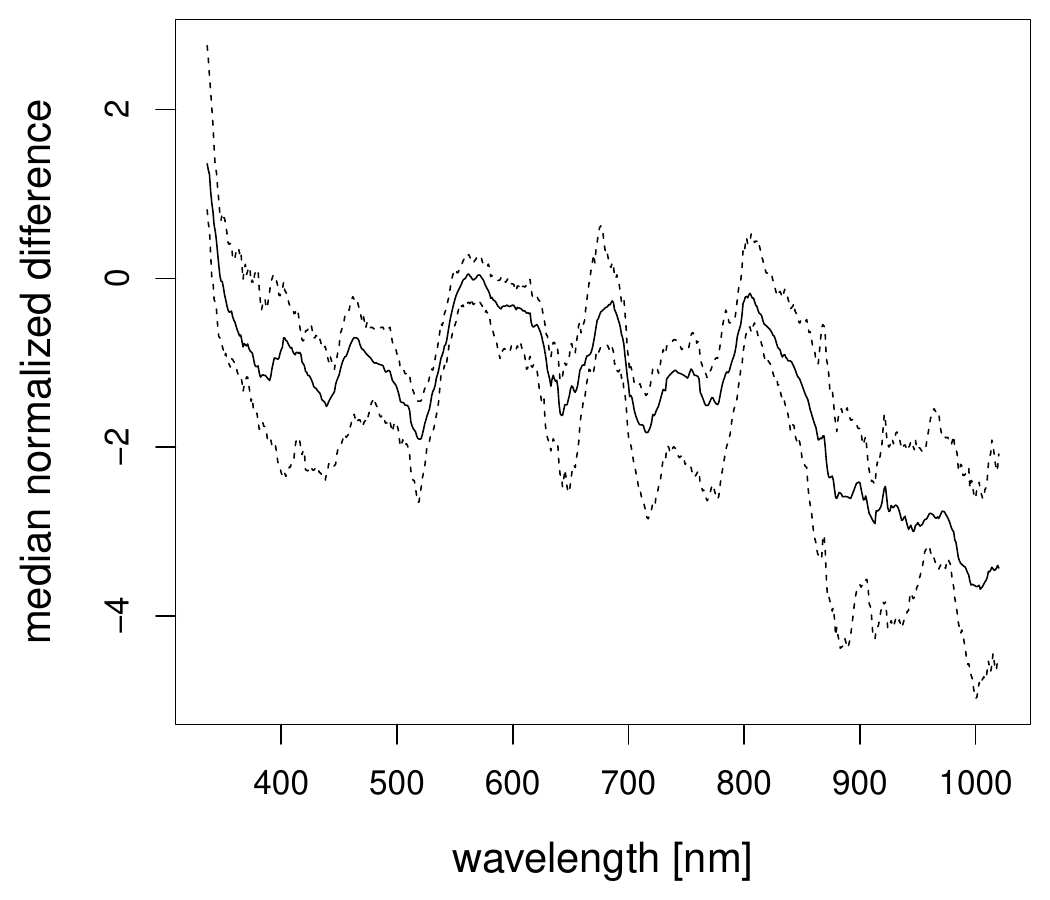}
  \caption{Median flux difference \new{(\gaia-external)} normalised by the errors.
  {\em Left:} for CALSPEC (black dots) and NGSL (grey dots) as a function of magnitude.
  {\em Right:} as a function of wavelength for bright stars with $G<11$ for CALSPEC spectra; dotted lines correspond to the 1$\sigma$ confidence interval.
 }
  \label{fig:xpcalspec}
  \end{center}
\end{figure}

Comparison of the XP spectra with CALSPEC \citep{2014PASP..126..711B} and NGSL \citep{2016ASPC..503..211H} shows that the \gdr{3} calibration issue for wavelengths bluer than 400 nm is not present anymore. However \new{for stars brighter than $G<11$,} a global magnitude effect is present in \gdr{4} \new{of less then 5\% for $G>5$} (Fig.~\ref{fig:xpcalspec} left)\new{as well as} a systematic for red wavelengths \new{reaching 10\%} (Fig.~\ref{fig:xpcalspec} right).

\section{Radial velocities\label{sec:radvel}}

The \texttt{all\_source\_rvs} table contains data for 312\,247\,580 sources. For each source, transits are discarded at several stages of the processing, and the combination \new{of transits}  may fail. As a consequence, 62\,227\,969 \new{sources} do not have a measured radial velocity. From these, 46\,017\,715 have surviving transit spectra but no combined value, while the rest retain only an entry in the \texttt{rvs\_transit\_description} table, which records the reason each transit was rejected. The processing, the rejection criteria and all the process of data derivation are described in \citet{DR4-DPACP-241}. In contrast to previous \gaia releases, \gdr{4} provides a validity flag, \texttt{radial\_velocity\_single\_is\_valid}.  From the 250\,019\,611 entries that do carry a radial velocity, 84\,672\,577 (33.9\%) 
are considered to have valid measurements, while 165\,347\,034 (66.1\%) are flagged as invalid. 

\new{
Only valid radial velocities are included in \texttt{gaia\_source}. For the rest,  a flag, \texttt{rv\_invalid\_reason}, is set 
based on several criteria, described in detail in \citet{DR4-DPACP-240}. The vast majority of invalid cases are sources with a high probability of having a spurious measurement (corresponding mostly to cases with very large radial velocities). A smaller number of sources are flagged because none of the processing modules produced a result, or because they are hot stars, which show a systematic offset relative to reference data that could not be fully corrected. The remaining cases are flagged for other, less common reasons. }

The validation presented in this section focuses on the uncertainties in the radial velocities, the effectiveness of the validity criteria, and the contamination of spectra from nearby sources. We also investigate valid radial velocities present in \texttt{all\_source\_rvs} but absent from \texttt{gaia\_source} and examine the line broadening,  
\texttt{vbroad}, measurements.

As in \gdr{3} \citep[\new{Fig.~5 of}][]{DR3-DPACP-127}, comparison with external catalogues shows a strong trend of the radial velocity differences with metallicity \new{the difference $RV_\gaia-RV_\mathrm{apogee}$ increasing by 0.15 \kms when the metallicity decreases of 1~dex}.

\subsection{Radial velocity uncertainties}
\begin{figure}
 \begin{center}
\includegraphics[width=9cm]{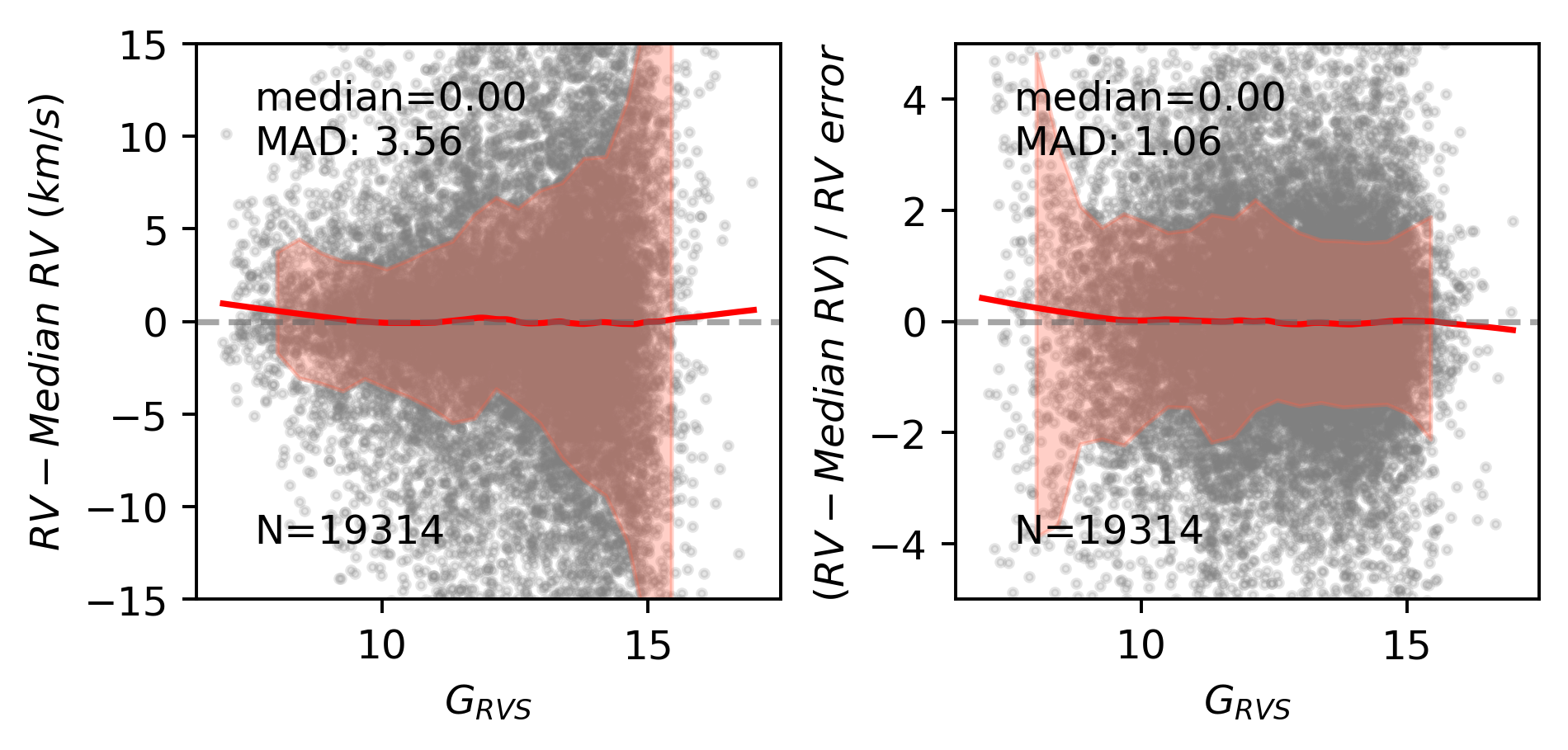}\\
\end{center}
\caption{
\new{Residual radial velocities for \gaia sources with respect to the median of the OC}
 they belong to (left), and the same values divided by the estimated
errors (right) as a function of the \grvs magnitude. The red lines
are the  \new{LOWESS} of the residual distributions. The pink area holds the 68\% of the
points.}  
\label{fig:all_rvs_OCs_median_vs_grvs}
\end{figure}

We tested the radial velocity uncertainties considering 159 open clusters
(OC) from \citet{2024A&A...686A..42H} for 19\,314 star members. We derived the
median radial velocity of each cluster and subtract it  \new{from} each star member of the
cluster. Assuming that the star members have the same radial velocity, the residuals
represent the expected error distributions. In the left panel of 
Fig.~\ref{fig:all_rvs_OCs_median_vs_grvs}
we see that the distribution has zero offset and the dispersion depends on
the G magnitude, with a median absolute
deviation of the whole distribution of $MAD=3.56$\kms. On the 
\new{right} panel
we test the reliability of the errors by dividing the residuals with the radial velocity
error estimates. \new{ We find a $MAD=1.06$.
This would indicate that uncertainties are underestimated by a factor 1.6. However, it is difficult to reach a firm conclusion, since a number of  effects can broaden the distribution, such as the gravitational redshift and convective blueshift which affect stars of different spectral types differently. In addition, unresolved binaries, non-members that are possibly still present in the distribution, and the intrinsic internal dispersion of the clusters can affect the comparison. These effects are difficult to quantify.}

\begin{figure}
 \begin{center}
\includegraphics[width=\hsize]{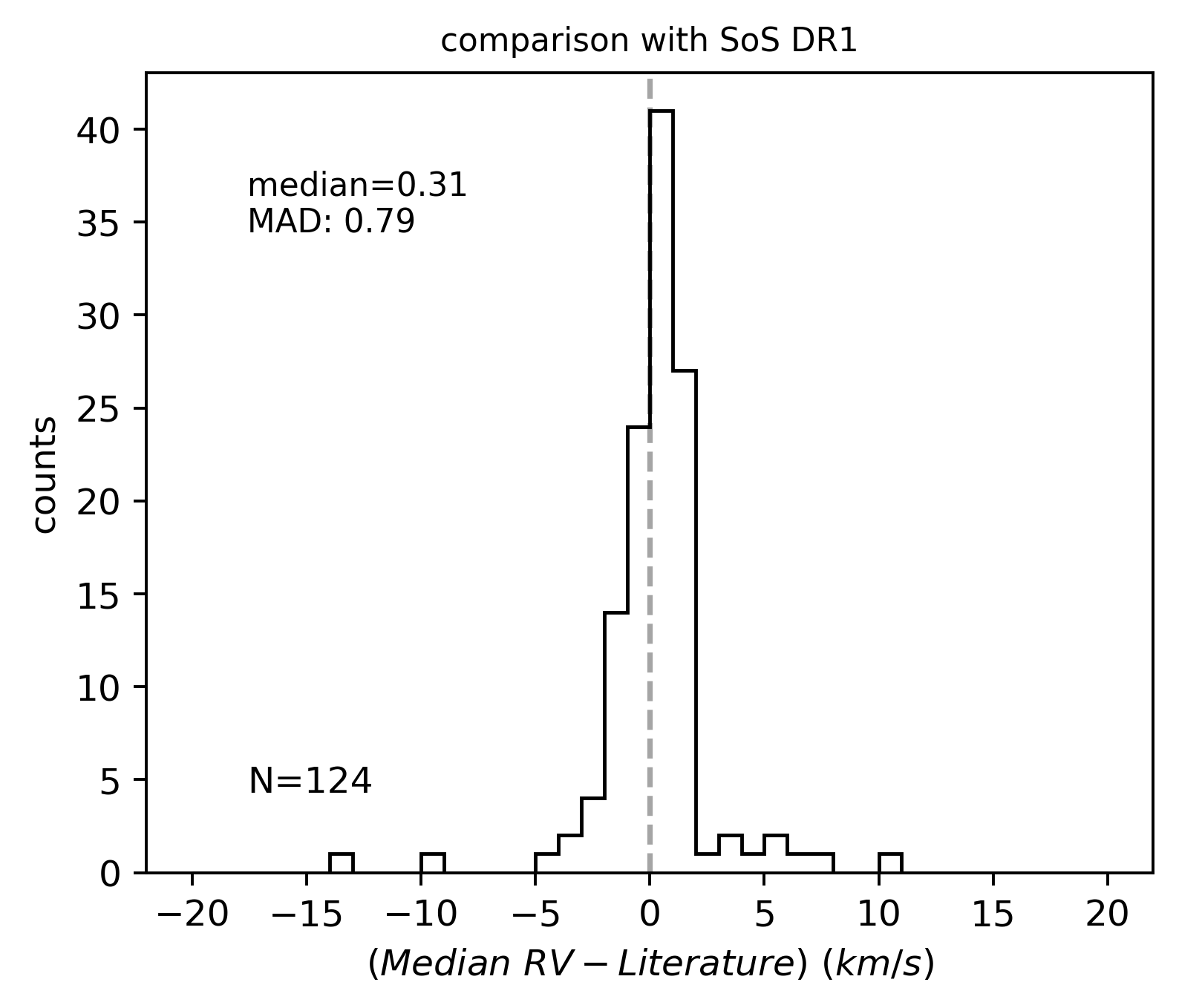}\\
\end{center}
\caption{Distributions of the residuals OCs median \gaia\ RV minus literature RV
from the SoS catalogue.}
\label{fig:all_rvs_comparison_RV_OCs_literature}
\end{figure}

In Fig.~\ref{fig:all_rvs_comparison_RV_OCs_literature} we compute the median
radial velocity of each OC and compare it with \citet{2022A&A...659A..95T} (SoS). The
resulting distributions are reported in
Fig.~\ref{fig:all_rvs_comparison_RV_OCs_literature}. The median distribution
has a small offset ($+0.31$\kms) and a  \new{$MAD=0.79$\kms,} which confirms the
consistency with the literature values.

\subsection{Valid and invalid radial velocity measurements}\label{invalid}

\begin{figure*}
    \centering
    \includegraphics[width=0.45\linewidth]{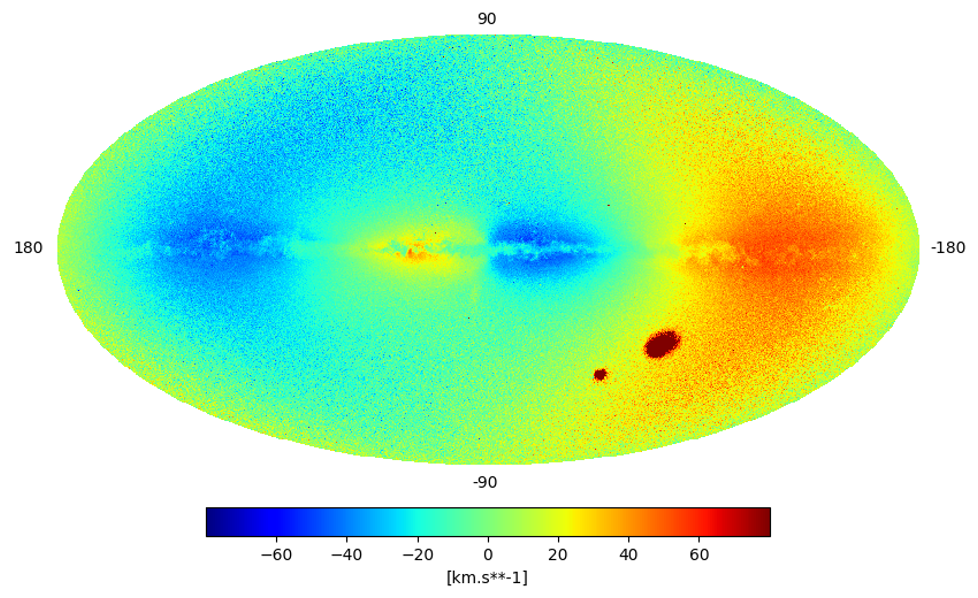}
    \includegraphics[width=0.45\linewidth]{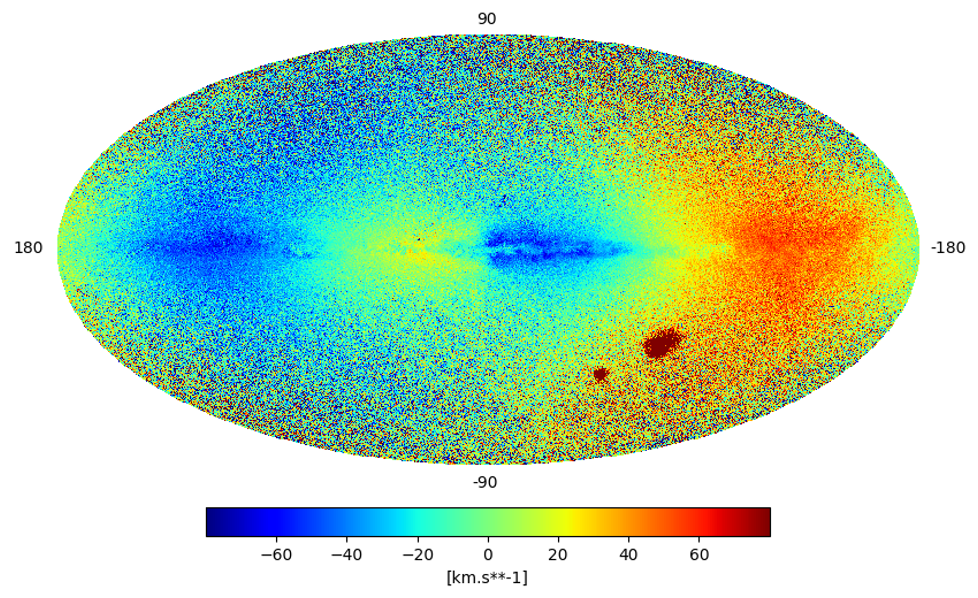}
    
        \includegraphics[width=0.45\linewidth]{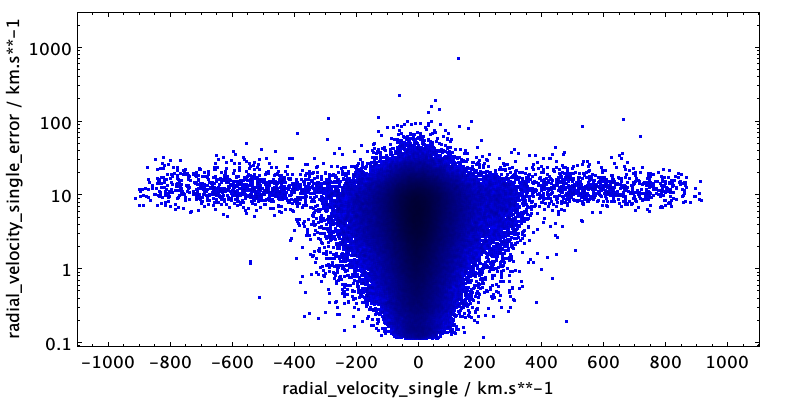}
          \includegraphics[width=0.45\linewidth]{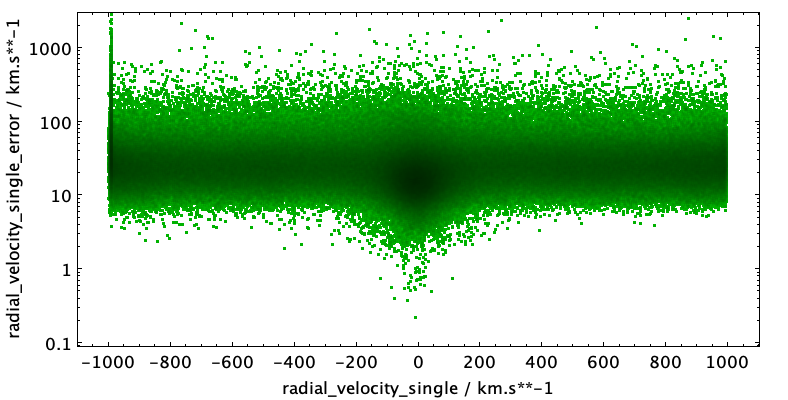}
\caption{Measurements for valid (left) and invalid (right) \texttt{radial\_velocity\_single}. {\em Top:} Median radial velocity for sources in \texttt{all\_source\_rvs}. {\em Bottom:} Radial-velocity uncertainty as a function of radial velocity. }
 \label{fig:valid_invalid}
 \end{figure*}

Figure~\ref{fig:valid_invalid} (top) compares the sky distribution of the median radial velocity in each HEALPix for sources with valid and invalid radial velocities in \texttt{all\_source\_rvs}. The large-scale structures are remarkably similar in the two maps. In particular, the regions exhibiting positive radial velocities in the region of the LMC are visible in both samples. This indicates that some fraction of measurements flagged as invalid could in fact be valid. The invalid-radial-velocity map is noticeably noisier consistent with the lower quality of the invalid measurements. By manual selection of sources in the LMC field, we estimate that a fraction of around 10\% 
could correspond to possible valid measurements within the sources flagged as invalid. Other considerations \citep{DR4-DPACP-249} estimated that globally this fraction can be up to  28\%. This is significant but the flagging mitigates the rate of spurious inclusions.

The bottom panels of Fig.~\ref{fig:valid_invalid} show the relation between \texttt{radial\_velocity\_single} and its associated uncertainty for sources with valid and invalid radial velocities. The valid sample is dominated by measurements with uncertainties below $\sim$10~km\,s$^{-1}$ and shows a concentration toward moderate radial velocities.  
In contrast, the invalid sample exhibits substantially larger uncertainties over the entire radial-velocity range and contains the majority of sources with extreme velocities. However, a central concentration is still present within the invalid cases (again indicating a possible fraction of valid measurements). We  also see a horizontal  band of larger absolute radial velocities within the valid cases but, while 17.3\% of all sources in \texttt{all\_source\_rvs} have $|$\,\texttt{radial\_velocity\_single}\,$|$ above 600\kms, the fraction drops to only 0.25\% among sources with valid radial velocities. This demonstrates that the validity criteria efficiently reject the population of measurements associated with extreme radial velocities and large uncertainties, improving over previous releases.

\begin{figure}
    \centering
    \includegraphics[width=0.8\linewidth]{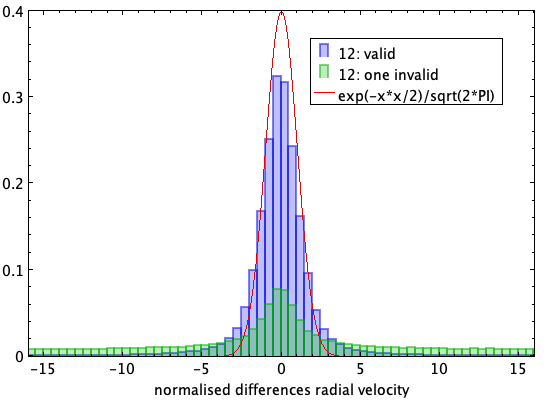}
\caption{Distribution of normalised radial velocity differences for binary pairs from the catalogue of \citet{2021MNRAS.506.2269E}. The blue histogram corresponds to pairs for which both components have valid radial velocities, while the green histogram corresponds to pairs containing at least one invalid radial velocity measurement. The red curve shows the expected standard normal distribution. } 
 \label{fig:normdif}
 \end{figure}

As an external consistency test, we cross-matched \texttt{all\_source\_rvs} with the wide-binary catalogue of \citet{2021MNRAS.506.2269E}, selecting from this catalogue only those with large probability of being a real binary (${\tt R\_chance\_align}<0.1$). There are about 700\,000 pairs with measurements of radial velocity for both members of the pair. For each binary pair, we computed the normalised radial-velocity difference as $
\frac{RV_1 - RV_2}
{\sqrt{\sigma_{RV,1}^2+\sigma_{RV,2}^2}}$, 
where $RV_i$ and $\sigma_{RV,i}$ are the radial velocity and its uncertainty for the two components of the pair. If the quoted uncertainties correctly describe the measurement errors and the orbital
motion is small compared with those uncertainties, the distribution of normalised differences is expected to follow a standard normal distribution. Figure~\ref{fig:normdif} compares the distributions obtained for
pairs in which both components have valid radial velocities ($33\%$) and for pairs in which at least one component has an invalid radial velocity ($67\%$). 
The valid sample broadly follows the expected unit Gaussian distribution. A moderate excess of outliers is present in the tails. In contrast, pairs containing invalid radial velocities exhibit a much broader
distribution and a large population of extreme outliers, confirming that the validity flag is meaningful.

\begin{figure}
    \centering
    \includegraphics[width=1.\linewidth]{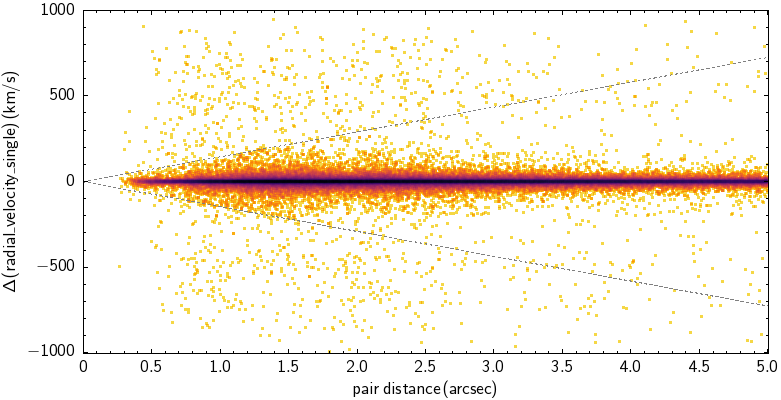}
\caption{Radial velocity difference between the components of binary pairs from the catalogue of \citet{2021MNRAS.506.2269E} as a function of their angular separation. Only pairs for which both components have valid radial velocities are shown. The dashed lines indicate the expected location of the contamination signature discussed during the \gdr{3} validation.} 
 \label{fig:arrow2}
 \end{figure}

\figureref{fig:arrow2} shows the radial velocity difference between the two components of the binary pairs as a function of their angular separation, considering only pairs for which both sources have valid radial velocities. The distribution is concentrated around differences of 0 as expected for wide binaries. A small population of outliers with large radial-velocity differences is also present. We also see an arrow shape whose envelope approximately follows the spectral contamination relation identified during the \gdr{3} validation \citep{DR3-DPACP-127}, although the corresponding fronts are much less prominent. This suggests that the contamination from nearby sources has been reduced, while a few potentially affected measurements may still remain.
 
\subsection{Absent valid radial velocities in \texttt{gaia\_source}}\label{absent}

The automatic validation tests identified 355\,485 sources with \texttt{radial\_velocity\_single\_is\_valid = true} in \texttt{all\_source\_rvs} that are not present in \texttt{gaia\_source}. These are mostly flagged as duplicated sources\footnote{\new{Flag \texttt{duplicated\_source} in the \texttt{all\_source\_astrometry} table.}} in the astrometric processing (only 180 of these are not, indicating that they were excluded from \texttt{gaia\_source} for other reasons). Of these, 45\,545 can be associated with a corresponding winner source, \new{cf.\ \secref{sssec:compi},} that also has a radial velocity, whereas approximately 300\,000 valid radial velocities have no counterpart propagated through the winner-source identifier and are therefore not represented in \texttt{gaia\_source}.

\subsection{Vbroad}
We tested the \gaia\ \texttt{vbroad} parameter as a proxy of the stellar rotational
velocity $V_{\sin i}$ by comparing the former to the latter taken from the
Gaia-ESO survey \citep{2024A&A...684A.148W}. The two values show a
good agreement from zero up to $\sim100$\kms, following a
one-to-one relation  with residuals dispersion of $\sim12$\kms. For higher $V_{\sin i}$
the \texttt{vbroad} parameter underestimates the $V_{\sin i}$.

\section{High resolution spectra\label{sec:rvs}}

\begin{figure}
   \centering
   \includegraphics[width=\columnwidth]{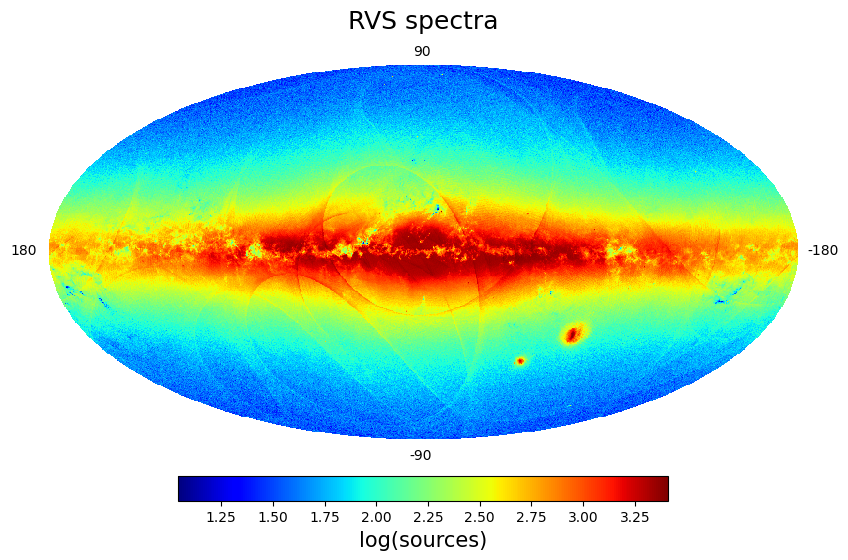}
   \includegraphics[width=\columnwidth]{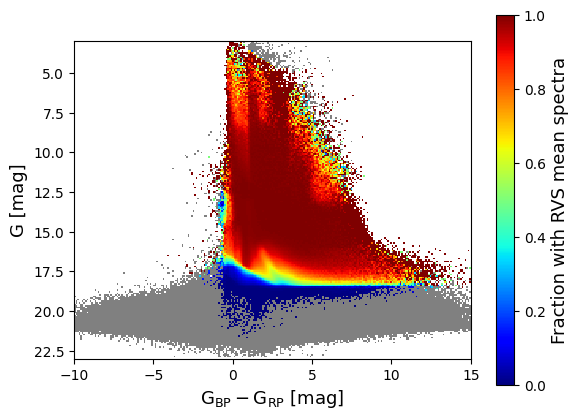}

      \caption{{\em Top:} On-sky Galactic map showing the number of sources with RVS spectra at HEALPix level 8. {\em Bottom:} Colour-magnitude diagram from \texttt{GaiaSource} colour-coded by the fraction of sources with RVS mean spectra.}
   \label{fig:rvs_spectra_0}
\end{figure}

\gdr{4} provides 250\,022\,127 RVS mean spectra and, for the first time, 6\,910\,785\,949 epoch spectra. Details of the sample of mean spectra and their processing are given in \cite{DR4-DPACP-241}, and for the epoch spectra in \cite{DR4-DPACP-240}. \figureref{fig:rvs_spectra_0} shows the on-sky distribution of all RVS mean spectra and a colour-magnitude diagram colour-coded by the fraction of sources with RVS mean spectra available. A comparison between the on-sky map at the top of Fig.~\ref{fig:rvs_spectra_0} and Fig.~12 from \cite{DR3-DPACP-127} shows that \gdr{4} presents a much more complete on-sky coverage of sources with RVS spectra. Scanning law footprints are visible in the top panel of Fig.~\ref{fig:rvs_spectra_0}. The bottom panel of Fig.~\ref{fig:rvs_spectra_0} shows that nearly all sources with apparent magnitudes down to $G\sim17$ have RVS spectra, with a significant fraction still available for sources as faint as $G\sim18$.

\begin{figure}
   \centering
   \includegraphics[width=\columnwidth]{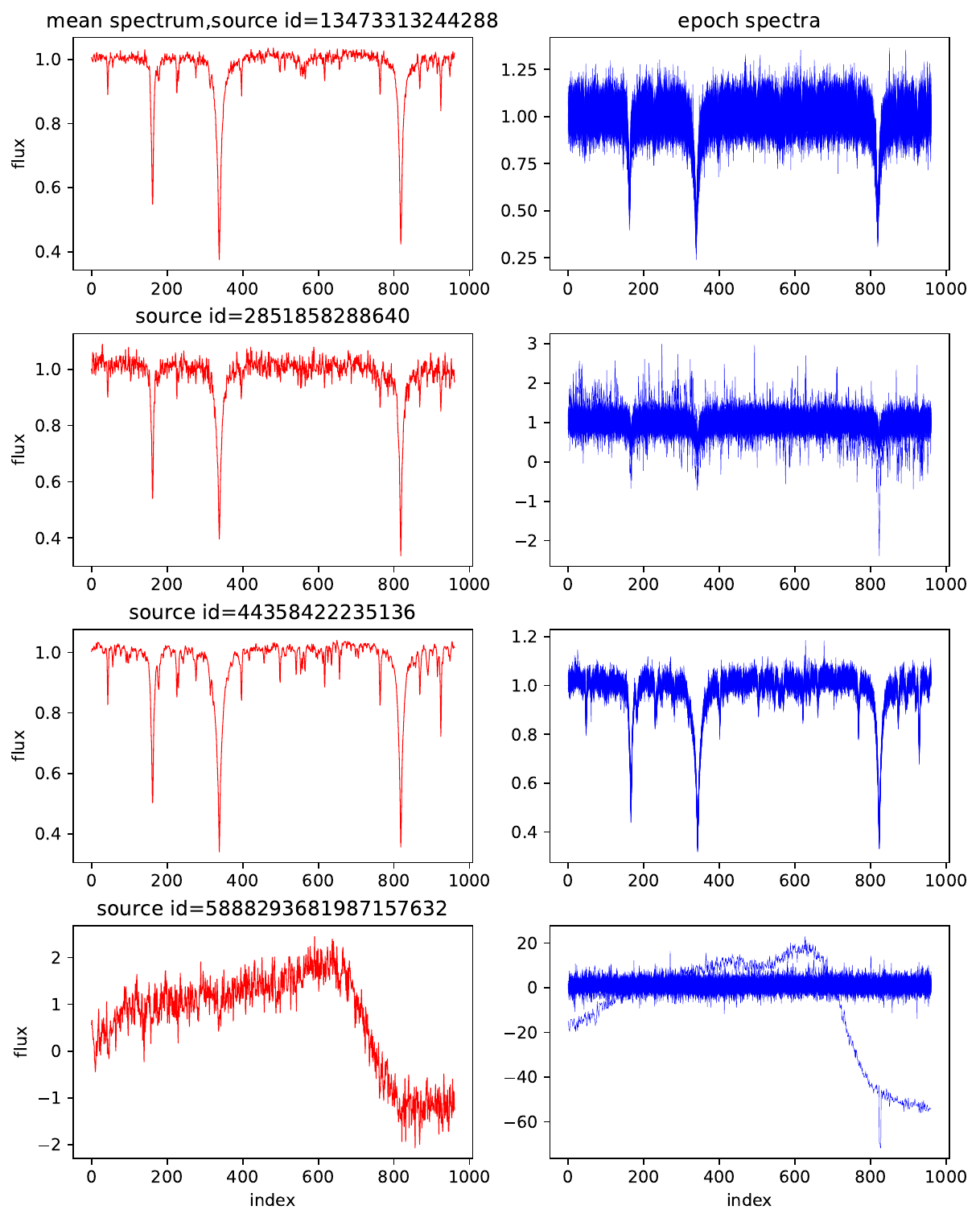}
      \caption{{\em Left:} Four examples of combined RVS mean spectra. {\em Right:} Four examples of all individual epoch spectra used to construct the corresponding mean spectra shown in the left column.}
   \label{fig:rvs_spectra_1}
\end{figure}

Mean and epoch spectra are provided in different frames: mean spectra are in the rest frame, while epoch spectra are in the solar barycentric frame. Epoch spectra are never invalidated during data processing, so there may be some spurious values with very high or low numerical values resulting from the normalisation procedures, which are described in \cite{DR4-DPACP-240}. \figureref{fig:rvs_spectra_1} shows four examples of combined mean spectra (left column) and individual epoch spectra (right) used for the combination. The top three rows of Fig.~\ref{fig:rvs_spectra_1} show well-behaved sources that represent the majority of the sample, while the bottom row shows a rare outlier, where one heavily spurious epoch spectrum can alter the combined mean spectrum, leaving its signature significantly imprinted. These cases are rare, however, but we inform the reader that this can occur. The details of how epoch spectra are combined to create mean spectra can be found in section 3.3 of \cite{DR4-DPACP-241}. 

We used solar metallicity APOGEE Red Clump stars to construct a high S/N reference spectrum and compare the lower S/N spectra to this reference. We see a small trend with S/N of the median difference and a change of slope of the continuum with S/N which is likely due to the different methods of normalisation used for different S/Ns \citep{DR4-DPACP-241}.

\section{Non-single stars\label{sec:nss}}

\gdr{4} includes 11 tables that contain information on non-single stars plus five supplementary tables.
The production of these tables is described in several publications, namely \cite{DR4-DPACP-216} and \cite{DR4-DPACP-223} for the astrometric solutions, \cite{DR4-DPACP-270} for the spectroscopic ones, \cite{DR4-DPACP-300} for the eclipsing binaries, \cite{DR4-DPACP-299} for the resolved pairs, and the online documentation for the masses \citep{2026gdr4.reptE..11A}. 
The five supplementary tables (names ending with \fieldName{_supp}) contain additional or improved solutions linked to an issue found in the input epoch data filtering affecting in particular bright stars. These supplementary tables are not consolidated in \fieldName{gaia_source}. The references above provide detailed descriptions of the contents of the non-single stars tables. Here we only mention minor issues that were identified during the validation procedure.

A few thousand sources have correlation coefficients widely outside the expected range of $[-1, 1]$. Those are \texttt{OrbitalAlternative} in \fieldName{nss_two_body_orbit} and \texttt{OrbitalAlternative[Acceleration,Jerk,Multiple]} in \fieldName{nss_multiple_orbits}. Those are sources with large default values for the errors on some unconstrained parameters, in particular on the eccentricity of circular solutions.

A total of 39 systems have both an astrometric and an eclipsing solution,
allowing a check of the inclinations. Note that for the eclipsing binaries the
inclination stays between $[30^\circ,90^\circ]$ and the
\fieldName{arg_periastron} range is $[-180^\circ,180^\circ]$ while for the
other solutions the range of \fieldName{arg_periastron} is $[0^\circ,
360^\circ]$ and the inclination ranges $[0^\circ,180^\circ]$.

When comparing a combined eclipsing - spectro solution with the radial velocities, note that the primary and secondary may have been swapped.

Opposite to \gdr{3}, the Campbell elements are provided for the orbital solutions, solving the difficulties linked to the Thiele-Innes discussed in \cite{DR3-DPACP-127}. The uncertainties of all solutions have been re-scaled according to the goodness of fit. However the \fieldName{goodness_of_fit}, provided by 
the
\texttt{AstroSpectroSB1}/2 and \texttt{EclipsingSpectroSB1}/2 
combined solutions, are under-estimated due to a bug that led to re-scaled radial velocity uncertainties being used in its computation.

The impact of the astrometric motion on the spectroscopic data was described for \gdr{3} in Section 6.3 of \cite{DR3-DPACP-127} and Section 3.3.1 of \cite{DR3-DPACP-164}. In \gdr{4} a preliminary fit of the astrometric motion of the binary may have been used to correct the radial velocity; this is indicated in \fieldName{all_source_rvs.astrometric_motion_corrected}. However spurious spectroscopic solutions due to this effect are still to be expected in the \gdr{4} catalogue.

As in \gdr{3}, the comparison with external catalogues \citep{DR3-DPACP-127} shows that the orbital parameters agree well with literature values when the periods are consistent. The strongest disagreements being for known SB2 treated as SB1 and low \fieldName{g_luminosity_ratio} eclipsing binaries.

We tested with the wide binaries of \cite{2021MNRAS.506.2269E} that the \fieldName{tentative_parallax_bias} correction also improves the NSS parallaxes and that replacing the AGIS parallaxes with the NSS ones improves the wide binaries parallaxes consistency. As for \gdr{3}, the HR diagram derived using the NSS parallaxes is sharper than the diagram derived using the AGIS ones. Despite this improvement, one reason why the NSS astrometry of wide binaries is not consolidated in \texttt{gaia\_source} is due to the colour dependency of the parallax zero point, so that the `average' parallax estimated on a system made of components having different colours would have an unknown zero point estimation.

\section{Solar system objects\label{sec:sso}}

\begin{figure}[h]
  \begin{center}
    \includegraphics[width=8.5cm]{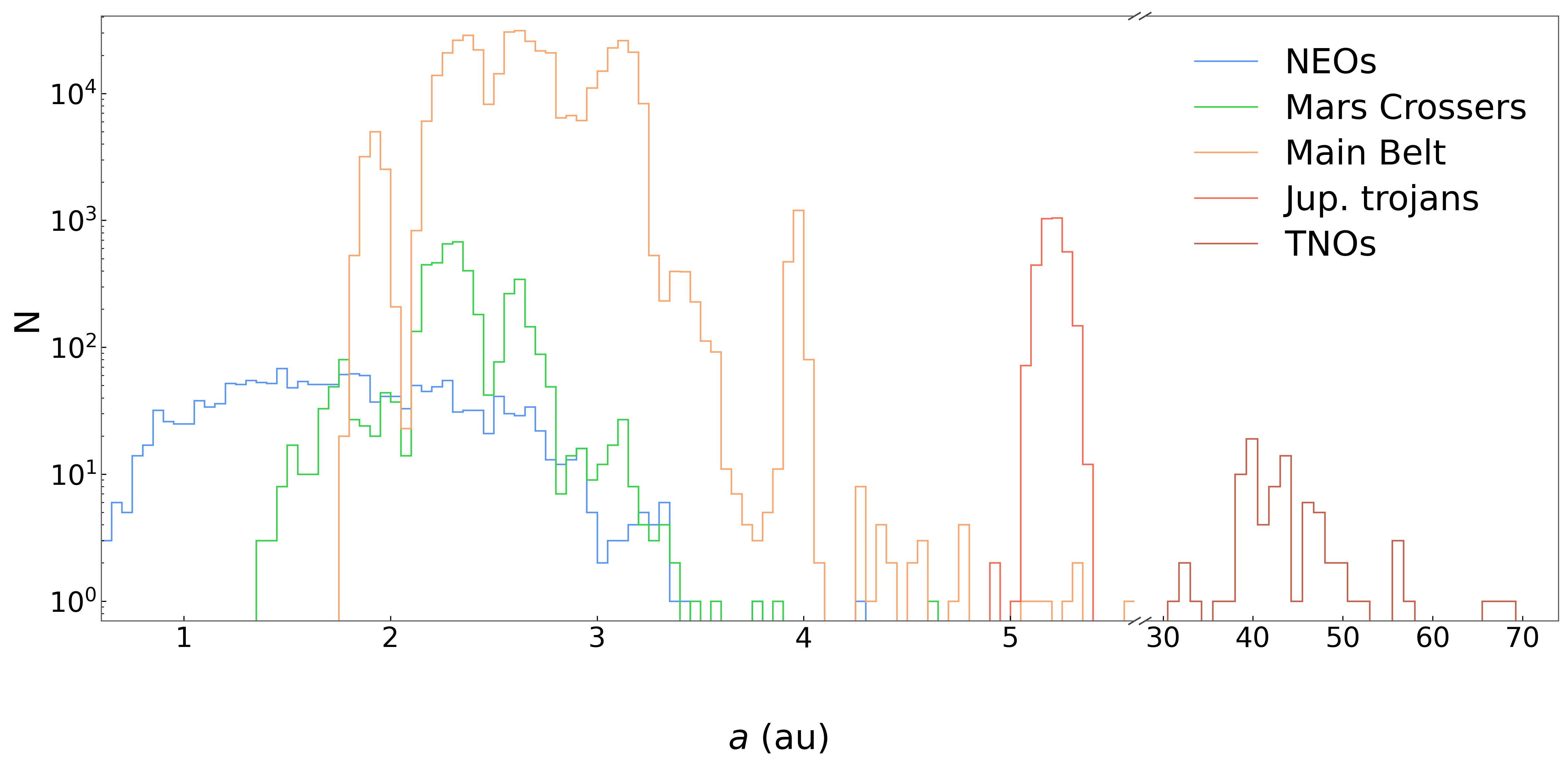}
    \caption{Distribution of asteroid classes in \gaia DR4 from
      \citep{DR4-DPACP-262}.}
    \label{fig:SSO_distribution_DR4}
  \end{center}
\end{figure}

\gaia Data Release 4 represents the most comprehensive release of
Solar System observations produced by the \gaia mission, covering $66$
months of observations and including astrometry for more than
$430\,000$ Solar System objects (asteroids, comets, and natural
satellites of major planets). Figure~\ref{fig:SSO_distribution_DR4}
shows the distribution of solar system objects in \gaia DR4.  Compared
with \gaia DR3 and the Focused Product Release, the \gdr{4}
processing introduces substantial improvements specifically designed
for moving objects, including a dedicated centroiding algorithm that
accounts for the apparent motion of Solar System bodies across the
focal plane, an independent determination of astrometric
uncertainties, an improved dynamical model for orbit determination,
and, for the first time, the inclusion of comet observations.

Solar System objects in \gaia DR4 are identified according to the
official Minor Planet
Center\footnote{\url{https://minorplanetcenter.net/about}} nomenclature
available at the time of the data processing. Numbered designations
are used whenever available, while otherwise the corresponding
provisional designation is adopted. Because the MPC catalogue evolves
continuously, some objects have subsequently received permanent
numbers, while others have been identified with previously known
objects and therefore have different designations today. Users should
therefore be aware that the identifiers reported in the \gaia archive
may not always correspond to the current MPC nomenclature, although
the underlying \gaia observations remain unchanged.

The scientific exploitation and validation of the \gaia DR4 Solar
System products are described in detail in four companion papers: one
devoted to the astrometric and dynamical performance of the \gaia
observations\citep{DR4-DPACP-262}, one focused on asteroid families
through the combination of \gaia astrometry, newly computed proper
elements, and \gaia reflectance spectra~\citep{DR4-DPACP-263}, and two
processing papers focused on the photometry~\citep{DR4-DPACP-272} and
spectroscopy~\citep{DR4-DPACP-271} of minor planets, respectively. The
purpose of this section is not to reproduce those analyses, but rather
to summarise their main results and to highlight the scientific
capabilities validated for \gaia DR4.

\begin{figure}[h]
  \begin{center}
    \includegraphics[width=8.5cm]{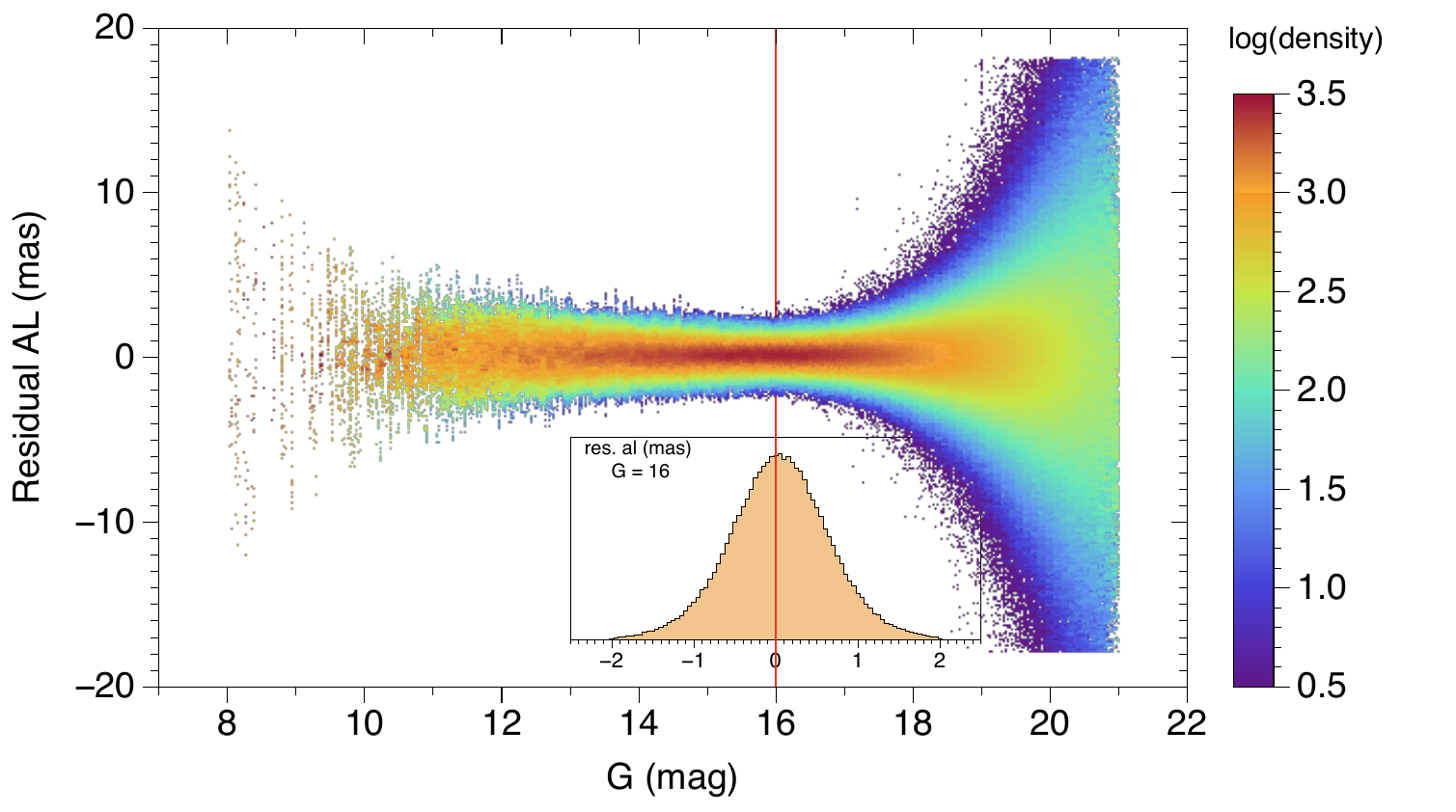}
    \caption{Post-fit along-scan residuals vs. G magnitude of the
      accepted observations for a selection of orbits among the first
      $75\,000$ numbered minor planets. The map consists of $50\,000$
      equal-area bins and the density is proportional to the number of
      residuals per bin.}
    \label{fig:SSO_residuals}
  \end{center}
\end{figure}

The quality of the observations and of the orbits produced by \gaia
was independently validated via orbit fitting, and the validation
confirms the excellent quality of the \gaia astrometry. The post-fit
residuals are fully consistent with the reported uncertainties over
most of the magnitude range, as shown in
Fig.~\ref{fig:SSO_residuals}. \gaia-only observations produce reliable
orbital solutions for more than $340\,000$ objects, with relative
uncertainties in the semi-major axis reaching a $10^{-10}$ for the
best observed asteroids. Comparisons with the latest JPL orbital
solutions, which already use observations from \gaia Focused Product
Release, show excellent agreement without measurable systematic
offsets, demonstrating both the internal consistency of the \gaia
processing and the overall accuracy of the \gaia DR4
astrometry~\citep{DR4-DPACP-262}.  Although the \gaia DR4 astrometry
is already of exceptionally high quality, the validation also
highlights subtle physical effects that become detectable at the
sub-milliarcsecond level. For the largest asteroids, the measured
position corresponds to the photo-centre rather than the centre of
mass~\citep{2024AJ....167..290F}. Because the photo-centre depends on
the object's shape, rotation, and scattering properties, it can
introduce small but measurable systematic offsets. The application of
photo-centre corrections based on realistic shape models produces a
clear reduction of the orbital residuals, confirming that these
effects are now within the \gaia measurement
capabilities~\citep{DR4-DPACP-262}.

Observations of $314$ Comets are included in a \gaia data release for
the first time. Due to the generally short period of observation, only
a small fraction of comets have a large number of observations, but
their validation demonstrates that \gaia observations alone provide
reliable orbital solutions for a substantial fraction of the observed
sample and that the combination of \gaia and ground-based astrometry
significantly improves the orbital solutions for most
objects. Although cometary activity naturally produces larger
residuals than for asteroids, the observed performance is fully
consistent with expectations and confirms the scientific quality of
the released comet astrometry.

\begin{figure}[h]
  \begin{center}
    \includegraphics[width=8.5cm]{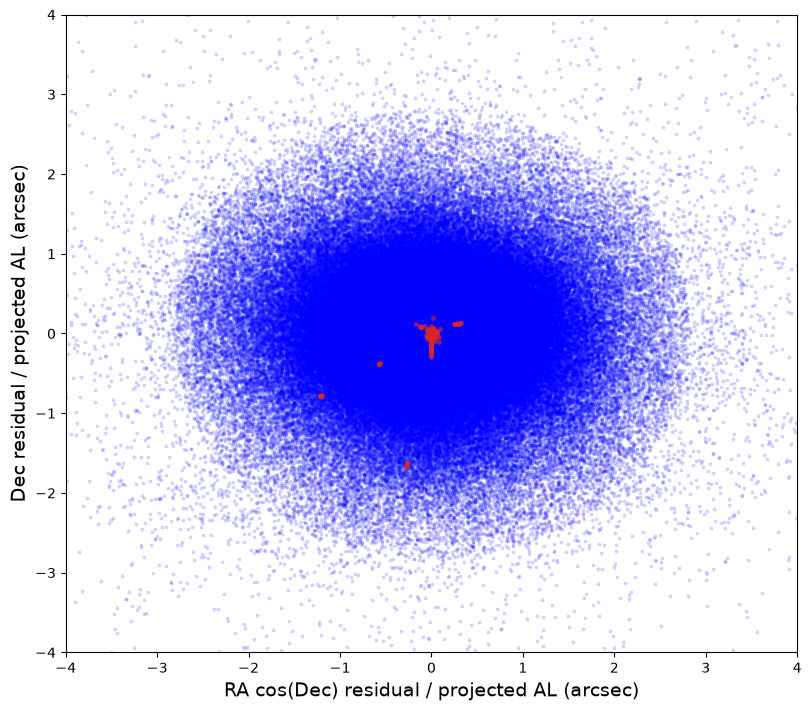}
    \caption{Comparison of the post-fit residuals in right ascension
      and declination for all ground- and space-based comet
      observations included in the fit (blue points) and the \gaia
      along-scan residuals projected onto the sky plane (red points).}
    \label{fig:comets_AL_projected_residuals}
  \end{center}
\end{figure}

To better understand the comparison between \gaia post-fit residuals
and those obtained from standard ground- and space-based astrometry,
we project the \gaia along-scan residuals onto the right-ascension and
declination plane (as shown in
Fig.~\ref{fig:comets_AL_projected_residuals}). The projected \gaia
residuals are substantially more concentrated around zero and show a
much narrower distribution than the residuals of the other
observations, highlighting for the first time the high quality of \gaia
observations even for cometary targets.

The validation of the \gaia DR4 astrometry has also been extended to
the natural satellites of the giant planets. Their observations
demonstrate that the dedicated moving-object processing performs
equally well for these targets, yielding astrometric measurements that
significantly improve their orbital determination. This confirms that
the \gaia Solar System pipeline is robust across a broad range of
object classes and that the released astrometry provides a valuable
reference data set for future dynamical investigations of planetary
satellite systems.

An important aspect of the \gaia DR4 Solar System data products is the
adopted publication philosophy~\citep{DR4-DPACP-262}. The released
catalogue includes essentially all successfully processed observations
together with their associated uncertainties, orbits, and quality
indicators, rather than only a subset selected according to a fixed
rejection criterion. Consequently, users should not expect the
published astrometry to be pre-filtered or entirely free of
observations with relatively large residuals. Such observations may
arise from instrumental effects, object properties (e.g.\ extended
sources, binaries, cometary activity), or limitations of the adopted
uncertainty model. The results reported in~\citet{DR4-DPACP-262}
demonstrates that the reported uncertainties and quality flags provide
the necessary information for users to apply filtering strategies
tailored to their own scientific analyses.

The \gaia DR4 reflectance spectra constitute another major improvement
over previous releases. More than $100\,000$ mean asteroid spectra are
provided together with a homogeneous taxonomic classification obtained
using an unsupervised clustering approach. \citet{DR4-DPACP-271}
confirm a substantial reduction of the systematic effects identified
in \gdr{3}, including the reddening previously observed in the RP
wavelength range and the near-ultraviolet slope bias introduced by the
adopted solar analogues. Studies of the dependence on signal-to-noise
ratio demonstrate that high-quality classifications are obtained for
high-S/N spectra and that lower-S/N spectra remain scientifically
useful over a reduced wavelength range. The use of the flag that
assesses the quality of the wavelength bands appears to be also
relevant, even if some bad cases are still not correctly
identified. The taxonomic classification of the full survey identifies
$33$ distinct classes, with membership probabilities provided for each
object. These probabilities are particularly valuable in resolving
ambiguities between multiple candidate classes.

\gaia DR4 also includes epoch photometry for Solar System objects
observed during the nominal mission. The release contains G-band
photometry for more than 7.1 million transits of numbered asteroids,
together with BP and RP integrated photometry, reflectance spectra,
and a new \gaia-based taxonomic classification. The photometric
processing accounts for the apparent motion of Solar System objects
across the \gaia focal plane by combining CCD-level photometry with
astrometric quality information, ensuring that only flux measurements
associated with reliable astrometric positions are
retained. Validation was performed using reduced magnitudes and
photometric inversion techniques based on a triaxial ellipsoid model
and a genetic algorithm, applied to asteroids with at least 25
high-quality observations. Reliable inversion solutions were obtained
for $55\,510$ asteroids. Comparison with the DAMIT
database\footnote{\url{https://damit.cuni.cz/}}, comprising $9\,733$ objects
in common, shows agreement in the derived rotation period for $91\%$
of the sample and agreement in the spin-axis orientation within
$20^\circ$ for $57\%$ of the objects, demonstrating the high
reliability of the \gaia photometric products. These results also
provide new spin-state solutions for approximately $46\,000$ asteroids
not previously modelled. Together with the published BP/RP spectra and
taxonomy, the \gaia photometric dataset provides a unique resource for
studies of asteroid physical properties, including future
determinations of geometric albedos based solely on \gaia observations.

The results summarised here represent only a small subset of the
extensive validation performed for the \gaia DR4 Solar System data
products. The companion papers provide comprehensive descriptions of
the processing and validation procedures, together with detailed
analyses, complete figures and tables, and a broader discussion of the
scientific results enabled by \gaia DR4. Readers interested in any
particular data product or scientific application are therefore
encouraged to consult the corresponding
publications~\citep{DR4-DPACP-262, DR4-DPACP-263, DR4-DPACP-271,
  DR4-DPACP-272}, which constitute the primary references for the \gaia
DR4 Solar System release.

\section{Extra-galactic sources\label{sec:eo}}

\begin{figure*}
\begin{center}
\begin{tabular}{ll}
BP$-$RP $17<G<18$ & \raisebox{-0.5\height}{ \includegraphics[trim=6cm 0cm 5cm 0.7cm,clip,width=15cm]{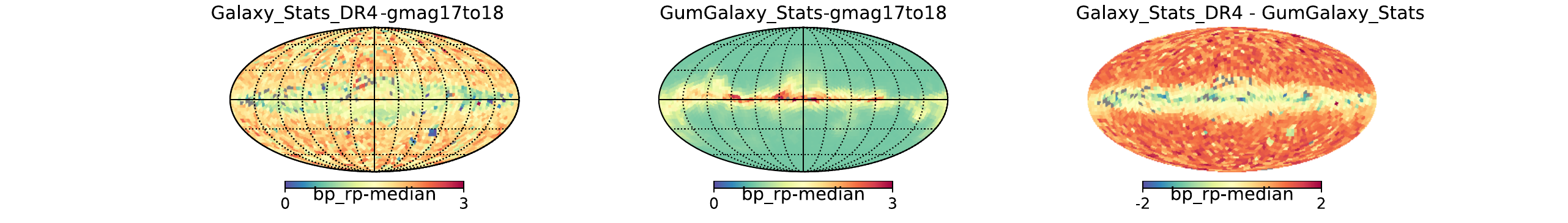}} \\

BP$-$RP $18<G<19$ & \raisebox{-0.5\height}{\includegraphics[trim=6cm 0cm 5cm 0.7cm,clip,width=15cm]{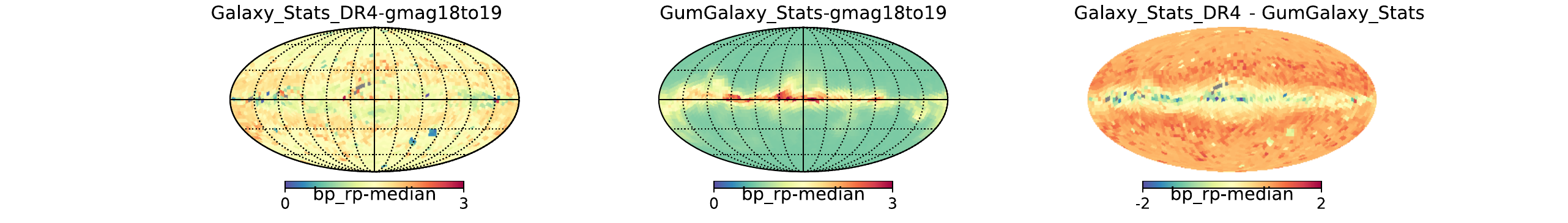}}  \\

 Redshift $17<G<18$ & \raisebox{-0.5\height}{\includegraphics[trim=6cm 0cm 5cm 0.7cm,clip,width=15cm]{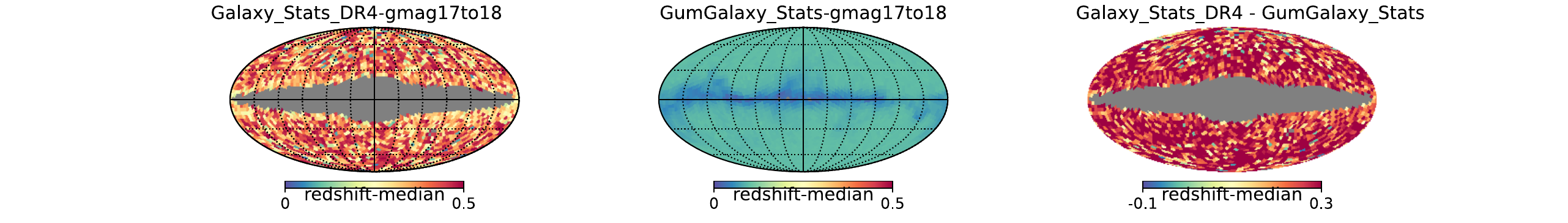}} \\
 
Redshift $18<G<19$ & \raisebox{-0.5\height}{\includegraphics[trim=6cm 0cm 5cm 0.7cm,clip,width=15cm]{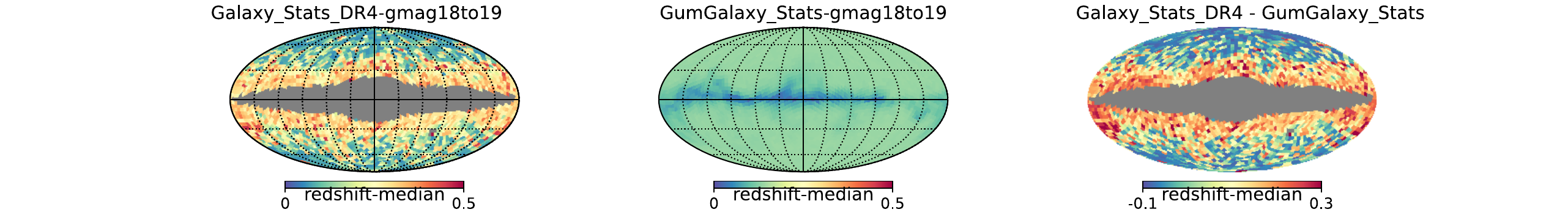}} \\
\end{tabular}
\caption{Median $\gbp-\grp$ colour of galaxies in \gdr{4} (left panel), and simulations (middle panel) and their  difference \new{(DR4-GOG)} (right panel), in the magnitude range $17<G<18$ (Top row) and $18<G<19$ (second row). 
Median of redshift of galaxies in \gdr{4} (left panel), in simulations (middle panel) and their  difference \new{(DR4-GOG)} (right panel), in the magnitude range $17<G<18$ (third row), and $18<G<19$ (bottom row).
}
\label{fig:galaxies}
\end{center}
\end{figure*}

\begin{figure*}
\begin{center}
\includegraphics[trim=2cm 0cm 2cm 0.7cm,clip,width=20cm]{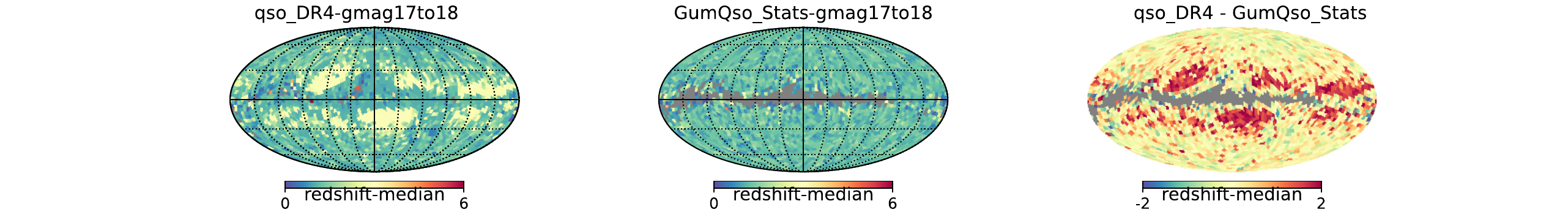} 
\includegraphics[trim=2cm 0cm 2cm 0.7cm,clip,width=20cm]{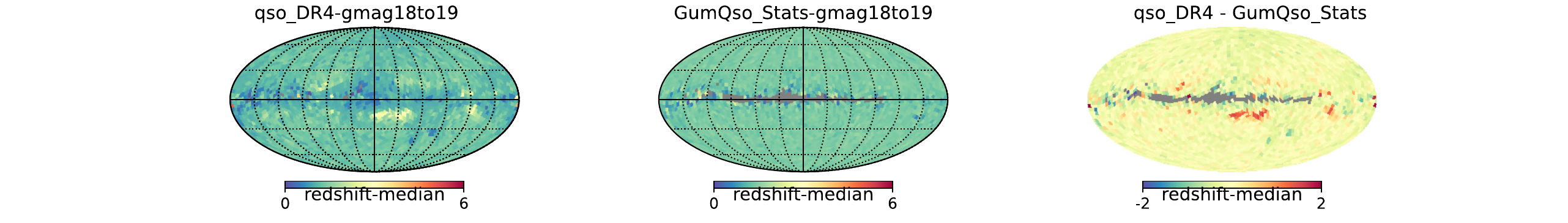} 
\caption{
Median redshift of QSOs in \gdr{4} (left panel), in simulations (middle panel) and their  difference \new{(DR4-GOG)} (right panel), in the magnitude range $17<G<18$ (top row), and $18<G<19$ (bottom row).}
\label{fig:QSO}
\end{center}
\end{figure*}

\gdr{4}, like its direct predecessor, includes also specialised tables for extra-galactic candidate sources. 
We have again the tables \texttt{qso\_candidates} and \texttt{galaxy\_candidates} for QSOs and Galaxies, respectively. Their contents are, for the most part, quite similar to the previous release but the classification criteria have been updated, providing more information to facilitate the crafting of custom filters with the desired level of completeness \new{and} purity \citep{DR3-DPACP-101}. On top of that, the quasar table provides now the second most likely redshift along with the best value, and the Galaxies table has one extra luminosity profile function to complement the Sersic and de Vaucouleurs, which instead decomposes the galaxy into a disc and bulge components. The validation of these two tables has been analogous to the one performed in \gdr{3} \citep{DR3-DPACP-127} but in Sect.~\ref{sec:qsogal} we cover some details that were not discussed before.

As a new addition, we now also have a series of tables related to candidate gravitational lenses whose properties and validation are discussed in Sect.~\ref{sec:gravlens}.

\subsection{Quasars and galaxies}\label{sec:qsogal}
The goal of both these tables is to provide a highly complete list of QSO and galaxy candidates, a set of flags and probabilities to filter them and, for the best ones, morphological descriptions. Like before, and despite of an effort to increase purity at the expense of some completeness, many sources of stellar origin still creep in. This is evidenced by the presence of sources with large proper motions or parallaxes, or by the high densities observed toward the bulge or the Magellanic clouds. To counter it, in the case of the galaxy table, a new candidate selection method has been introduced and relies on a mask with two ellipsoids to remove the disc component, which gives the sky count maps its peculiar look. The table now contains significantly more sources than in \gdr{3} -- 8\,120\,093 in \gdr{4} vs.\ 4\,842\,342 in \gdr{3} -- most of which are high reliability galaxies, but still a significant over-density of stellar contaminants can be seen towards the Galactic centre. In contrast, the QSO table now contains fewer sources -- 5\,370\,820 in \gdr{4} vs 6\,649\,162 in \gdr{3} -- but halo objects like globular clusters or the Sagittarius dwarf galaxy are still clearly visible in the count maps.

Interestingly, there are some spurious sources ($<$2000) with extremely negative parallaxes. 
These sources all have the flag \fieldName{unreliable\_astrometry} either set to true or empty, as expected, and their large values of flux excess (C$^*$, see Sect.~\ref{ssec:xpblend} for a definition) reveal that they are most likely objects of non stellar origin or sources highly contaminated by a nearby bright star or even the result of a wrong cross-match of the transits.

Regarding the redshifts, the improvements on the pipeline have resulted in better determined values, but it is still important to rely only on the values for which the flags indicate a successful solution and for sources that are genuine extra-galactic objects.

In what follows, we show a comparison of the distribution of the median colours and redshifts in the catalogues of galaxies and QSOs detected in \gdr{4}, and compare them with simulated catalogues, $\texttt{gum\_galaxy}$ and $\texttt{gum\_qso}$. 

\subsubsection{Comparing galaxy distribution with simulations}

\figureref{fig:galaxies} shows the median colour and redshift for the galaxies in magnitude ranges $17<G<18$ and $18<G<19$. Both colours and redshifts appear different in the data and the simulations, indicating a potential bias. In particular the median redshifts of the galaxies are surprisingly high, not expected from the simulations.

We also explored the distribution of minimum and maximum redshifts in the magnitude ranges $17<G<18$ and $18<G<19$. The minimum redshifts of galaxies are have significantly high values, while we expect them to be very close to 0. 
It should be noted that redshifts around 0 and at the maximum may not be reliable, as explained in the documentation \citep{2026gdr4.reptE..16U},
where it is recommended to disregard predicted redshifts below 0.02 and not to use estimates greater than 0.4. 

\subsubsection{Comparing QSO distribution with simulations}

Median colours and redshifts of QSOs have been analysed. Colours are in good agreement with expectations. Redshifts are presented in Fig.~\ref{fig:QSO}. Note that the G magnitude range 17-18 mag could be contaminated by stars preferentially in denser regions of the Milky Way. At fainter magnitudes the relative contamination by stars is supposed to be much smaller because the number of QSOs increases much faster with magnitude than stars. However, the distributions in the two magnitude ranges show artefacts around the bulge, stronger in the range $17<G<18$, which are difficult to explain by star contamination. This, though, is probably related to the fact that some of the classifiers tend to perform much worse in the faint end.

\subsection{Gravitational lenses}\label{sec:gravlens}

\begin{figure}[ht!]
    \centering
    \includegraphics[width=\hsize]{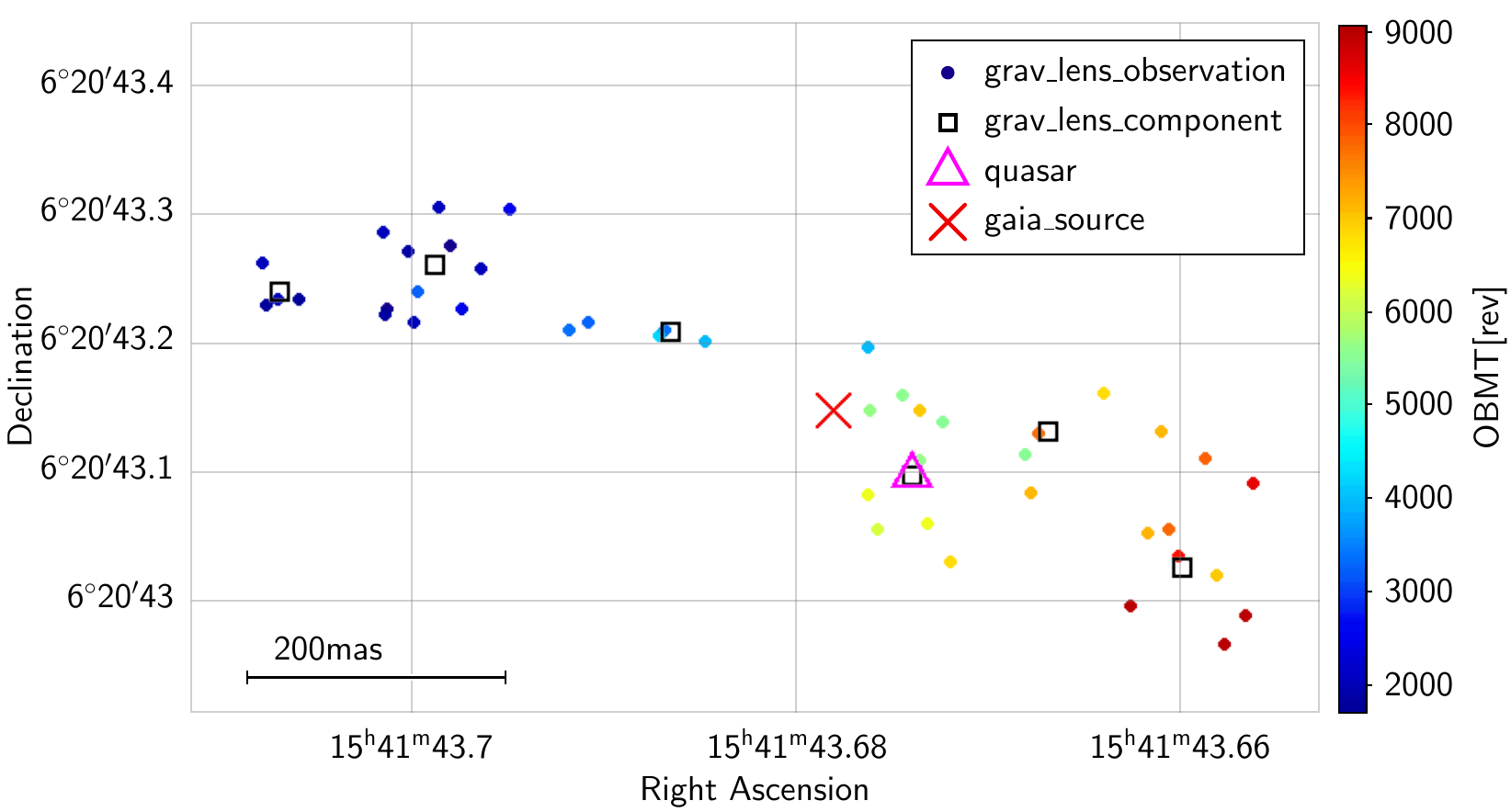}
    \caption{Example of a source (\gdr{4} 4429702138064378368) with high proper motion being confused as a gravitational lens candidate (lens id 4429702138064378368).}
    \label{fig:gl_high_pm}
\end{figure}

\begin{figure}[ht!]
    \centering
    \includegraphics[width=\hsize]{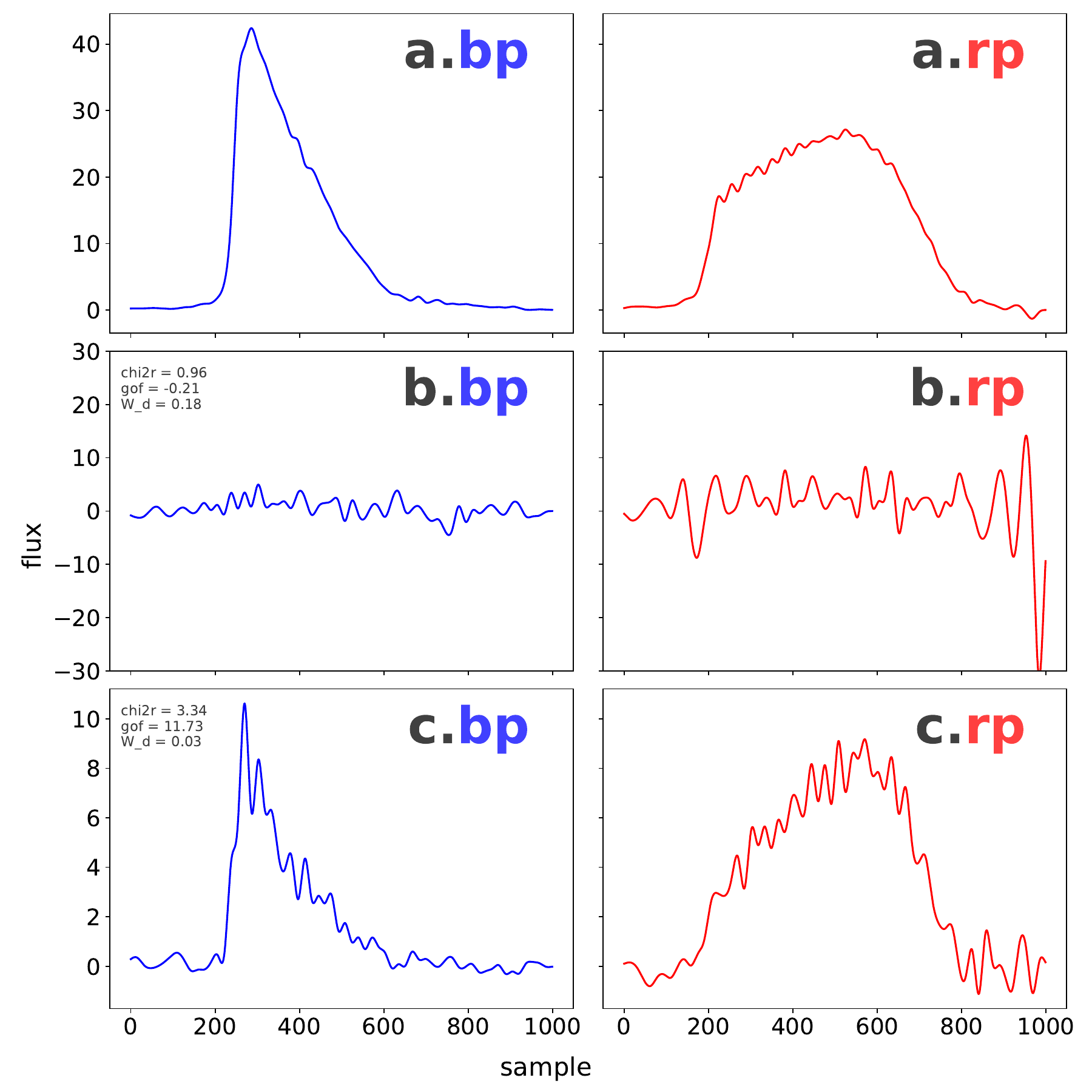}
    \caption{BP and RP spectra for components with id 1 (row a), 5 (row b) and 3 (row c) of lens with \texttt{lens\_source\_id} 6772567219916038784.}
    \label{fig:gl_spec_comparison}
\end{figure}

\begin{table}[ht!]
    \caption{Metrics given in \texttt{grav\_lens\_combination} for the comparison among the components of the spectra shown in Fig.~\ref{fig:gl_spec_comparison}}
    \label{table:gl_spec_comparison}
    \centering
    \begin{tabular}{c r r r}      
        \hline\hline 
                             & a vs. b & b vs. c & c vs. a \\
        \hline                                  
        $\chi _{\nu }^{2}$   & 0.9678  & 0.9980  & 3.3420  \\
        Goodness of fit      & -0.2133 & 0.0271  & 11.7375 \\
        Wasserstein distance & 0.1856  & 0.1646  & 0.0314  \\ 
        \hline
    \end{tabular}
\end{table}

To detect possible gravitational lenses, an independent pipeline is used to cluster via DBSCAN\footnote{\new{The algorithm: Density-based spatial clustering of applications with noise.}} the onboard detections, i.e.\ the raw point-source detections at the focal plane at all epochs, in a circle of 7" around each of the likely QSOs present in the input list into new and unique sources \citep{DR4-DPACP-206}. This input list is similar to the input list used for the QSO candidate table discussed in Sect.~\ref{sec:qsogal} but not completely \citep[see Sect.~14.2 of][]{2026gdr4.reptE..14G}. In the resulting compilation, the sources are thus  gravitational lens candidates of their nearby QSO (the seed of the lens), and they can be found in the table \fieldName{grav\_lens\_components}. Because the input list contains some non-negligible fraction of stars misclassified as QSOs, those of them with high enough proper motions will generate a trace of components as shown in Fig.~\ref{fig:gl_high_pm} as a result of the clustering algorithm used, which is aimed at completeness. While we have not quantified how many of such cases there are, we found 14\,093 gravitational lenses whose seed has a proper motion modulus above 50 \masyr, and 17\,241 with parallaxes above 1 \mas and parallax over error larger than 5. We have also confirmed a conspicuous correlation between the proper motions and the quality of the resulting gravitational lens candidate (goodness of fit between components, see below), indicating that this is probably not an isolate case. Moreover, true gravitational lenses with separations below 7", will appear as two or more QSO candidates in the input list, thus creating duplicated gravitational lenses with equal components, or very similar but numerically distinct due to small differences in the clustering and observations used.

Afterwards, another pipeline gathers the XP spectra for each component of a gravitational lens, applies its own calibration -- different from the one used in the standard photometric pipeline -- and measures the similarity between all the possible combinations of components. The result is two measures of similarity for each pairing: $\chi^2$ and Wasserstein distance \citep[see Sect.~4 of][]{DR4-DPACP-206}. In principle, the smaller these values are, the higher the likelihood for the two components to correspond to the same QSO, thus indicating a possible real lens. However, as shown in the example of Fig.~\ref{fig:gl_spec_comparison} and Table~\ref{table:gl_spec_comparison}, sometimes clearly different spectra can lead to small values of  $\chi^2$ and/or Wasserstein distances, especially when a good spectrum is compared to one containing only noise. Therefore, these indicators should be used with care and the spectra inspected to discard false positives. This example also shows that, although rare, there are cases of negative values of the goodness of fit that resulted from a wrong estimation of the degrees of freedom.

Another effect of the custom pipeline and spectrum calibration is that the redshifts derived from the analysis of the gravitational lenses could differ, but only significantly in very rare cases, from the redshifts calculated in the QSO and galaxy candidate tables, even when the source itself is exactly the same. 
Only 17 sources have differences above 1\% discrepancy of the roughly 3 millions cross-matched by \fieldName{source\_id} with the QSO candidates.

\section{Photometric variability\label{sec_vari}}

This section summarises the findings from the validation of the variability tables. While the vast majority of fields and outputs are reliable and high-quality, a comprehensive analysis has identified a small subset of specific issues that users should consider when utilising the \gdr{4} variability tables. These issues will be fully documented in the dedicated variability papers and documentation \citep[e.g.][]{2026gdr4.reptE..15A, DR4-DPACP-255,  DR4-DPACP-244, DR4-DPACP-258, DR4-DPACP-266, DR4-DPACP-250,  DR4-DPACP-254, DR4-DPACP-264, DR4-DPACP-274, DR4-DPACP-275, DR4-DPACP-267, DR4-DPACP-251, DR4-DPACP-256, DR4-DPACP-276, DR4-DPACP-291}. Here, we provide a brief outline of the most prominent ones.

\subsection{Zero and negative errors for valid parameters}
Several tables populate error columns with zeros despite the primary measurement values being valid and non-zero. For instance, in both the \texttt{vari\_cepheid} and \texttt{vari\_rrlyrae} tables, the \texttt{int\_average\_grvs\_error} parameter is uniformly 0 for all sources. Similar zero-error anomalies are present in the epoch errors (e.g.\ \texttt{epoch\_bp\_error}, \texttt{epoch\_g\_error}, \texttt{epoch\_rp\_error}) in \texttt{vari\_cepheid} and \texttt{vari\_rrlyrae}, the derived eclipse duration errors in \texttt{vari\_eclipsing\_binary}, and numerous Paczynski model error parameters in \texttt{vari\_microlensing}. Most critically, physically impossible negative error values were identified in the \texttt{segments\_rotation\_period\_error} field for \texttt{vari\_rotation\_modulation} sources. The way in which these error anomalies should be treated in each specific case is discussed in the dedicated variability papers and documentation.

\subsection{Unexpected null values}
Certain parameters are systematically set to Null across entire catalogues. The \texttt{model\_phot\_multiband\_info} parameter is persistently Null in \texttt{vari\_long\_period\_variable}. Furthermore, \texttt{reference\_time\_bp}, \texttt{reference\_time\_rp}, \texttt{fund\_freq2}, and \texttt{fund\_freq2\_error} are consistently Null across both the Cepheid and RR Lyrae tables.

\subsection{Duplicated columns}
Redundancy was identified in the output fields for several classes, indicating potential mapping issues in the pipeline output. For both Cepheids and RR Lyrae stars, the radial velocity and $G_{\rm RVS}$ Fourier parameters are entirely identical (e.g.\ \texttt{r21\_rv} = \texttt{r21\_grvs}, \texttt{r21\_rv\_error} = \texttt{r21\_grvs\_error}, \texttt{r31\_rv} = \texttt{r31\_grvs}, \texttt{r31\_rv\_error} = \texttt{r31\_grvs\_error}, \texttt{num\_harmonics\_for\_p2\_grvs} = \texttt{num\_harmonics\_for\_p2\_rv}, and \texttt{reference\_time\_grvs} = \texttt{reference\_time\_rv}).

\subsection{Out-of-range parameters}
Several parameters exhibit values that fall outside their expected ranges. For instance, reference epochs in \texttt{vari\_cepheid} contain anomalous values (e.g.\ \texttt{epoch\_bp} = 255, \texttt{epoch\_g} = 687, \texttt{epoch\_rp} = 64, \texttt{epoch\_bp} = 255, \texttt{epoch\_grvs} = 62, \texttt{epoch\_rv} = 100). Furthermore, the Fourier amplitude ratios (\texttt{r21} and \texttt{r31}) in certain photometric bands for both Cepheids and RR~Lyrae stars fall outside their strictly defined $[0, 1]$ limits. Similar out-of-range parameters were also identified in the \texttt{vari\_eclipsing\_binary}, \texttt{vari\_flaring\_star}, \texttt{vari\_long\_period\_variable}, \texttt{vari\_rad\_vel\_statistics}, \texttt{vari\_rotation\_modulation} and \texttt{vari\_summary} tables.

\subsection{Overlaps between variability classes}
While overlaps between certain variability types can occur naturally, cross-matching validation tests flagged substantial overlaps between distinct classes of variable stars that require careful scientific handling. The \texttt{vari\_short\_timescale} catalogue exhibits massive cross-contamination with other tables. It encompasses 163\,348 RR Lyrae stars, 330\,008 rotation modulation sources, and over 1.18 million eclipsing binaries. While these particular overlaps can be scientifically justified, the overlap of 91\,774 sources with long-period variables is unexpected. At the same time, 364 sources are simultaneously classified as both RR Lyrae stars and Cepheids.

\subsection{Radial velocity discrepancies} 
A discrepancy was found between the radial velocity parameters derived in \texttt{vari\_rrlyrae} and \texttt{vari\_cepheid} tables (\texttt{average\_rv}) and the radial velocity values published in the main \texttt{gaia\_source} table (\texttt{radial\_velocity}). A random sampling of 100\,000 sources revealed that 771 RR~Lyrae stars and 69 Cepheids show radial velocity discrepancies exceeding 100~km~s$^{-1}$ between the two tables. To ascertain which measurement is more scientifically reliable, validation tests were performed using known RR~Lyrae stars belonging to the well-studied globular clusters NGC~3201 and NGC~5139. The radial velocities in the \texttt{gaia\_source} table exhibited a much tighter statistical spread and closely matched established literature values for these clusters. Conversely, the mean radial velocities provided within the specialised \texttt{vari\_rrlyrae} table were highly divergent and less accurate.

\subsection{Conclusion and recommendations for \gdr{4} usage}
The \gdr{4} variability processing has yielded a robust, high-quality dataset of different classes of variable stars that broadly aligns with external surveys. However, due to the column duplications, Null values, and out-of-range parameters, users are advised to apply independent quality filters when using derived variability datasets. Furthermore, when analysing the kinematics of pulsating variables such as RR Lyrae stars, it is recommended that users prefer the radial velocity values provided in the \texttt{gaia\_source} table over the averaged radial velocities published in the \texttt{vari\_rrlyrae} table. More details on this specific issue can be found in \citet{DR4-DPACP-274}.

\section{Astrophysical parameters and classification\label{sec:ap}}

\gdr{4} includes a set of tables containing derived 
astrophysical parameters (APs).
A series of modules specialise in stellar sources, offering APs 
such as atmospheric parameters, masses, and chemical abundances. Other modules provide line-of-sight extinction, source classification, and redshifts. 
An overview of the \gdr{4} astrophysical parameters produced by the different modules is presented in \cite{DR4-DPACP-237}.

The bulk of the APs for the stellar sources are derived from either the XP
photometry and spectra, using the general stellar parametriser from photometry
(GSP-Phot) module, or from the RVS spectra, using the general stellar parametriser
from spectroscopy (GSP-Spec) module. GSP-Phot computes atmospheric parameters
for each source using different stellar models and provides the best solution
in the \texttt{ap\_xp} table, while the results for each of the models remain
available in \texttt{ap\_xp\_supp} table. For sources with RVS spectra, GSP-Spec
provides the main atmospheric parameters in the \texttt{ap\_rvs} table, 
as well as individual chemical abundances in \texttt{ap\_chem}. The more
specialised extended stellar parametriser (ESP) modules compute additional APs
for emission-line stars (ESP-ELS), hot stars (ESP-HS), cool stars (ESP-CS) and
ultra-cool dwarfs (ESP-UCD), while the final luminosity, age and mass estimator
(FLAME) derives evolutionary parameters.

For the classification of sources, two main modules are used: the discrete
source classifier (DSC), which uses a combination of classifiers and combiners
trained with supervised learning, and the unsupervised classification analysis
(UCA), based on self-organising maps. Sources with very low confidence in DSC
and outliers identified by UCA are subsequently processed by the outlier
analysis (OA) module. The results of the three classification modules are provided in the
\texttt{ap\_class} table.

The astrophysical parameters are available in  \new{more than 20} tables, where most of them
take the name of the corresponding software module \new{or the type of object processed}. Statistics of all tables
can be found in the online documentation, see \cite{2026gdr4.reptE..22F}. 

In this section, we show the results of the internal validation of the AP tables, as well as the comparison with GOG and ground-based surveys. For a full validation of all the AP modules, see \cite{DR4-DPACP-245}.
Extinction parameters are discussed in \secref{sec:ap_extinction}, while the interstellar medium is discussed below in \secref{sec:ISM}.

\subsection{Classification analysis}

A summary of the DSC classification is presented in \cite{DR4-DPACP-273}.
The joint DSC classification identifies sources as quasars, galaxies or
\texttt{unclassified}, while stellar class probabilities are provided
separately by the DSC classifiers. Quasars and galaxies have been
analysed in \secref{sec:eo}. The star class probabilities from XP spectra (`Specmod' variant) and from photometry and astrometry (`Allosmod' variant)
are in good agreement, and the result is analogous when infrared 
photometry is available for the classification.

OA and UCA provide more detailed sub-classifications \citep{DR4-DPACP-237}. UCA
introduces finer spectral subdivisions (e.g.\ \texttt{STAR\_K\_EARLY}) and
specialised categories such as \texttt{STAR\_CARBON} and
\texttt{STAR\_ULTRACOOL}. OA is instead applied to sources selected for
outlier analysis and separates stars into six broad types (e.g.\ \texttt{STAR\_G},
\texttt{STAR\_WD}) alongside redshift-binned extra-galactic classes. A definite OA classification 
is available for approximately $1.27\times10^8$ sources, corresponding to 7.1\% of the
\texttt{ap\_class} table; the remaining sources are labelled
\texttt{UNKNOWN}. 

\begin{figure}
  \centering
  \includegraphics[width=\columnwidth]{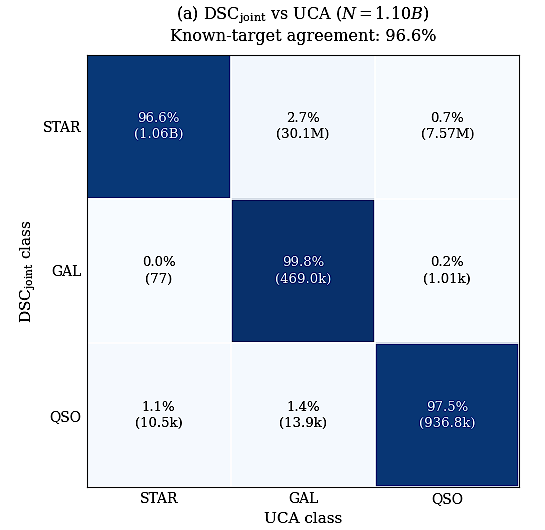}
  \caption{Row-normalised comparison of the broad DSC and UCA classifications for jointly classified sources. The overall agreement is 96.6\%.}
  \label{fig:uca_vs_dsc}
\end{figure}

To compare the broad DSC and UCA classifications, their labels were mapped
onto the common classes star, galaxy, and quasar. For DSC, sources labelled
\texttt{unclassified} by the joint classifier were assigned to the stellar
class when \texttt{classprob\_dsc\_combmod\_star} $>0.9$ and they passed the adopted
DSC quality-flag selection. Indeterminate or unassigned UCA labels
(\texttt{UNKNOWN}, \texttt{NULL}, \texttt{OUTLIER}) were excluded from the
comparison. This leaves approximately $1.10\times10^9$ sources,
corresponding to 61.6\% of the \texttt{ap\_class} table, for which both
modules provide a definite classification. As shown in
\figref{fig:uca_vs_dsc}, DSC and UCA agree for 96.6\% of these sources.

\subsection{Extinction}
\label{sec:ap_extinction}

\begin{figure*}
  \begin{center}
  \includegraphics[width=6.2cm]{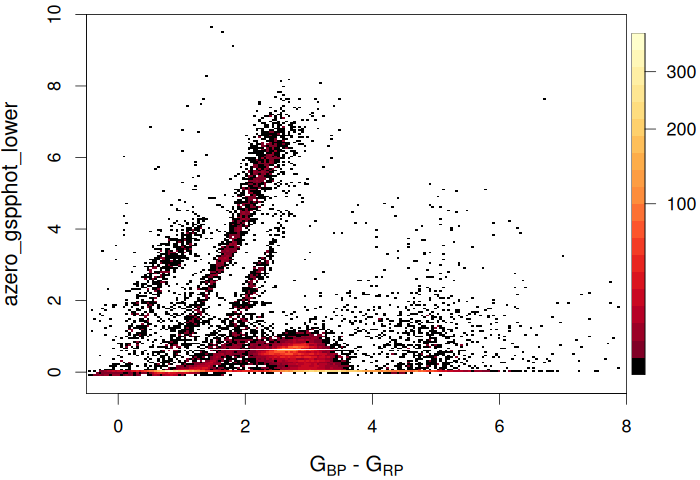}
  \includegraphics[width=6.2cm]{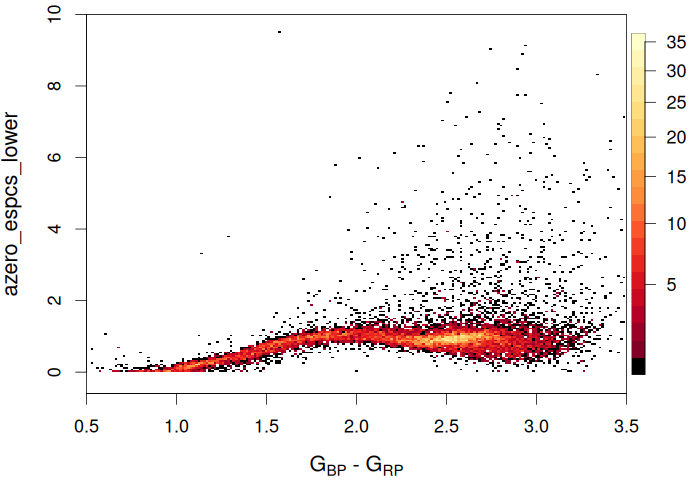}
  \includegraphics[width=5.3cm]{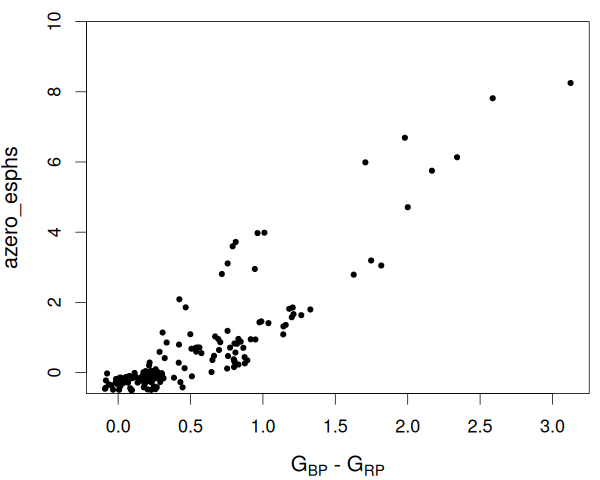}
  \caption{Distribution of the extinction $A_0$ for local bubble ($\varpi>20$~mas) stars. {\em Left:} GSP-Phot lower confidence level \new{(16th percentile) of $A_0$}; {\em middle:} ESP-CS lower confidence level; {\em right:} ESP-HS.}
  \label{fig:a0gspphot}
  \end{center}
\end{figure*}

While in \gdr{3} GSP-Phot adopted an ad hoc exponential prior on the extinction,
$P(A_0|d)\propto e^{-A_0/\mu}$ with $\mu$ depending on Galactic latitude and
distance, explicitly tuned to suppress spuriously large extinctions
\citep[Sect.~2.5, Eq.~6]{DR3-DPACP-156}, in \gdr{4} \new{this prior is not used and} very large extinctions can be found not only at high Galactic latitude but also in the local bubble, where \new{the median \texttt{azero\_gspphot\_lower} for stars within 50~pc is 0.36~mag} (left panel of \figref{fig:a0gspphot}). \new{The strongest} outlier\new{ strips} are due to very metal-poor solutions \new{(\fieldName{mh_gspphot}$<-0.8$~dex)} with \texttt{libname\_gspphot} equal to \texttt{A} or \texttt{OB}, which can be easily discarded.
The local-bubble and high-Galactic-latitude tests also reveal overestimated
extinctions from ESP-HS for intrinsically red stars (right panel), while the
results for genuinely hot stars and for ESP-CS (middle panel) are consistent
with expectations.

\subsection{\teff, \logg, and metallicity\label{ssec:teffetc}}

\begin{figure}
  \begin{center}
  \includegraphics[width=4.cm]{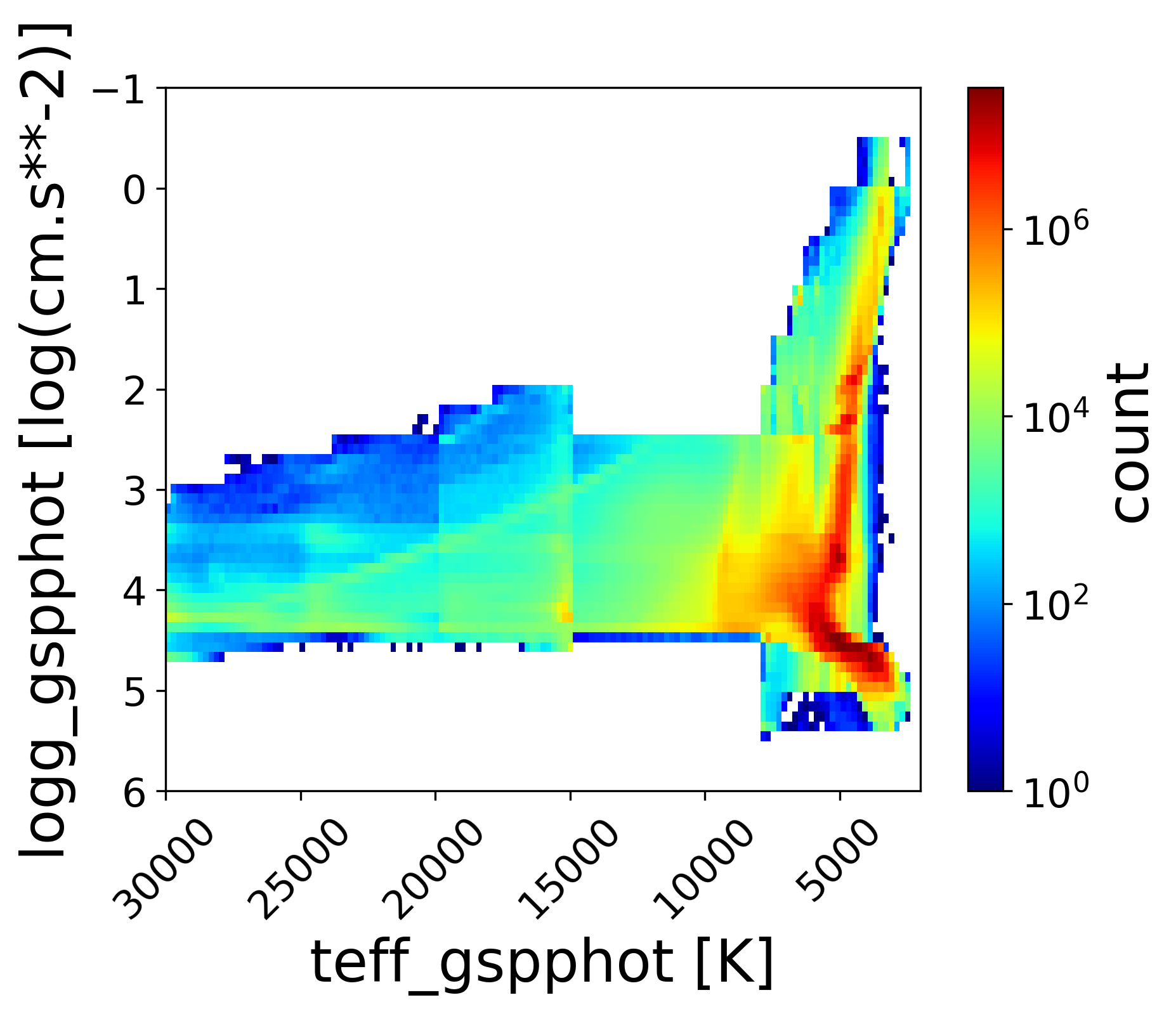}
  \includegraphics[width=4.cm]{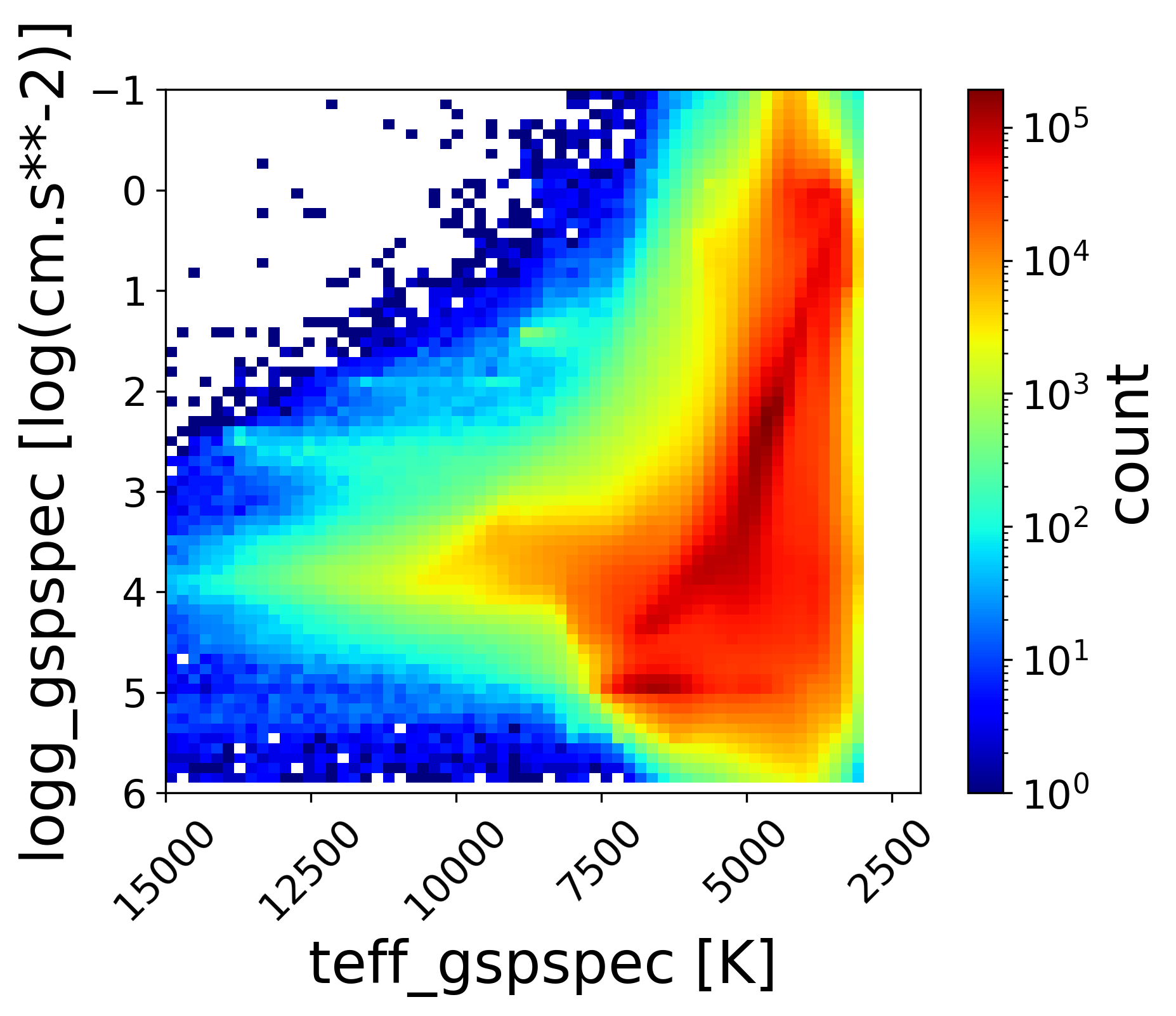}\\
  \includegraphics[width=4.cm]{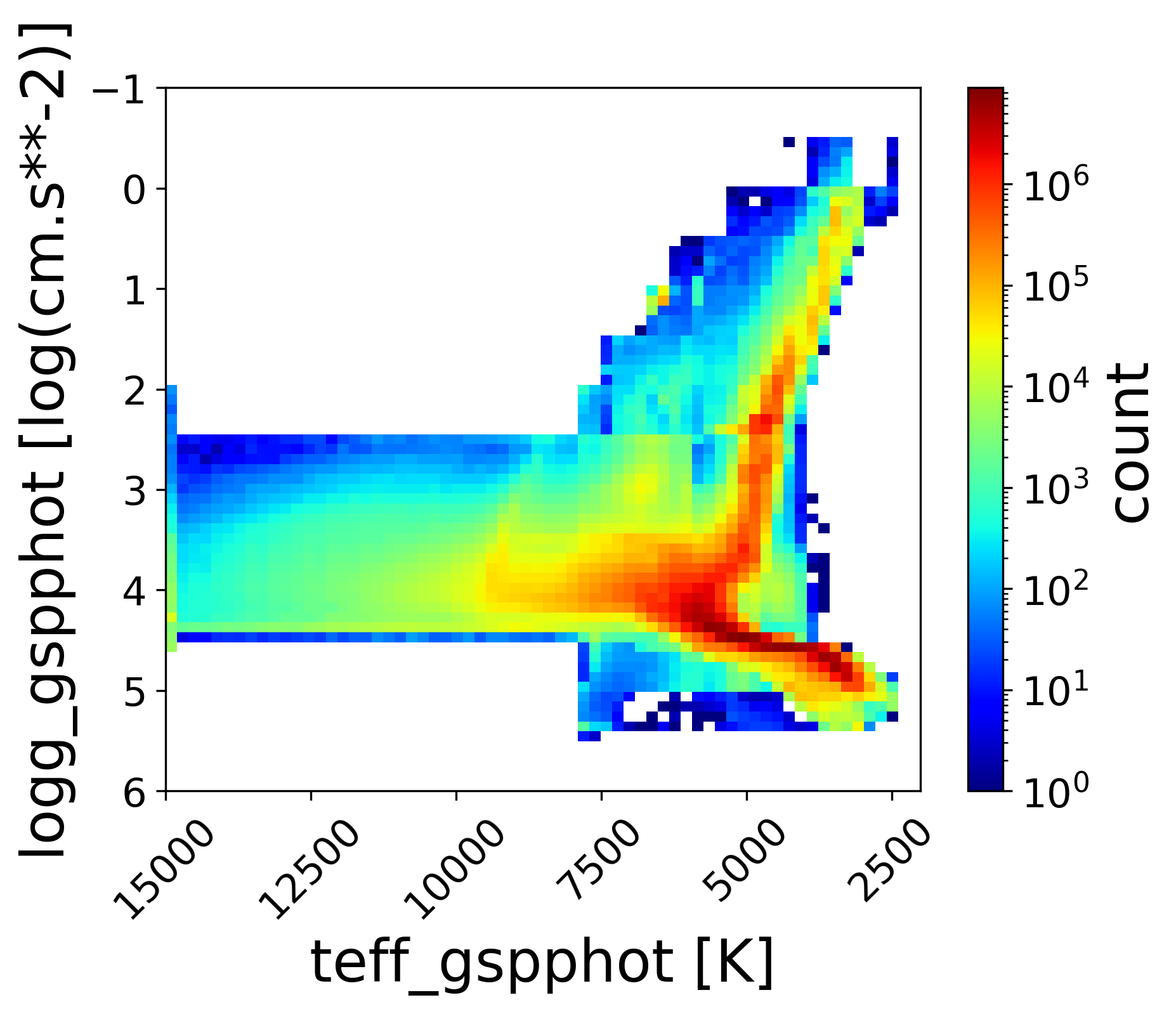}
  \includegraphics[width=4.cm]{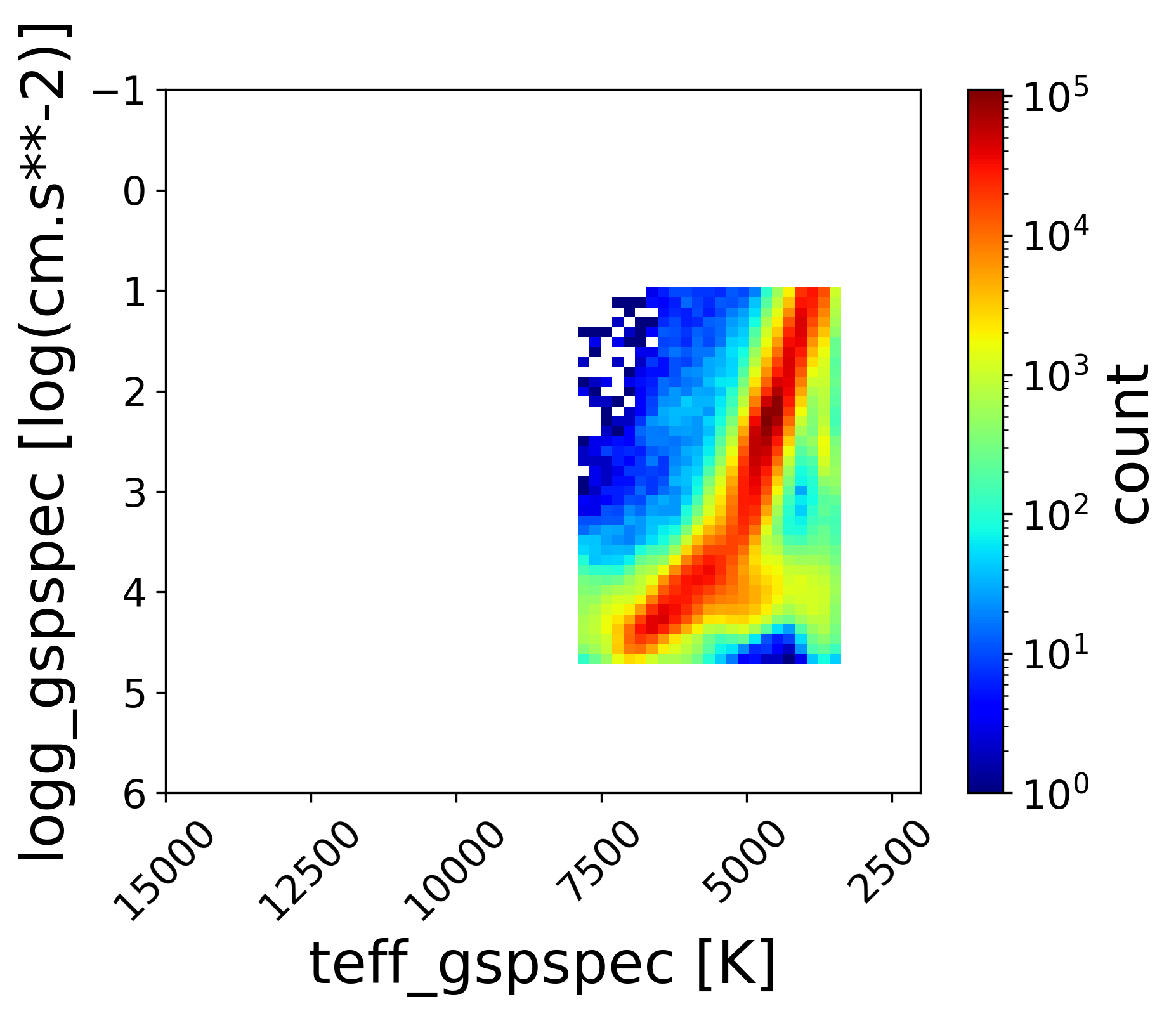}
  \caption{Kiel diagram using GSP-Phot (left) and GSP-Spec (right) parameters. In the bottom panels, the same Kiel diagrams after
GSP-Phot has been filtered with \texttt{parallax\_over\_error}$>$5 and \texttt{teff\_gspphot}$<$15\,000 and
GSP-Spec parameters have been filtered with \texttt{flags\_gspspec}[1,4,8,13]=0 for \teff and \texttt{flags\_gspspec}[2,5,8,13]=0 for \logg.}
  \label{fig:ap_Kiel}
  \end{center}
\end{figure}

In \figref{fig:ap_Kiel}, we show the Kiel diagram using GSP-Phot and GSP-Spec parameters (top left and right, respectively). 
The bottom panels show the same Kiel diagram after applying the quality filters mentioned in the figure caption.
We observe how GSP-Phot has processed all sources with \gaia XP photometry and spectra, so it covers from hot to cold sources. We can also see
the vertical and horizontal trends originated from choosing the most appropriate library, available in the supplementary table, \texttt{ap\_xp\_supp}. After
applying a cut in \texttt{parallax\_over\_error} and \texttt{teff\_gspphot}, the Kiel diagram shows a clear main sequence, the red giant branch with the 
red clump, asymptotic branch. On the right panels, we observe that GSP-Spec Kiel diagram shows the cool-star distribution, with a clear separation between the
subgiant branch and the lower main sequence in the filtered sample.

\begin{figure*}
  \begin{center}
  \includegraphics[width=5.5cm]{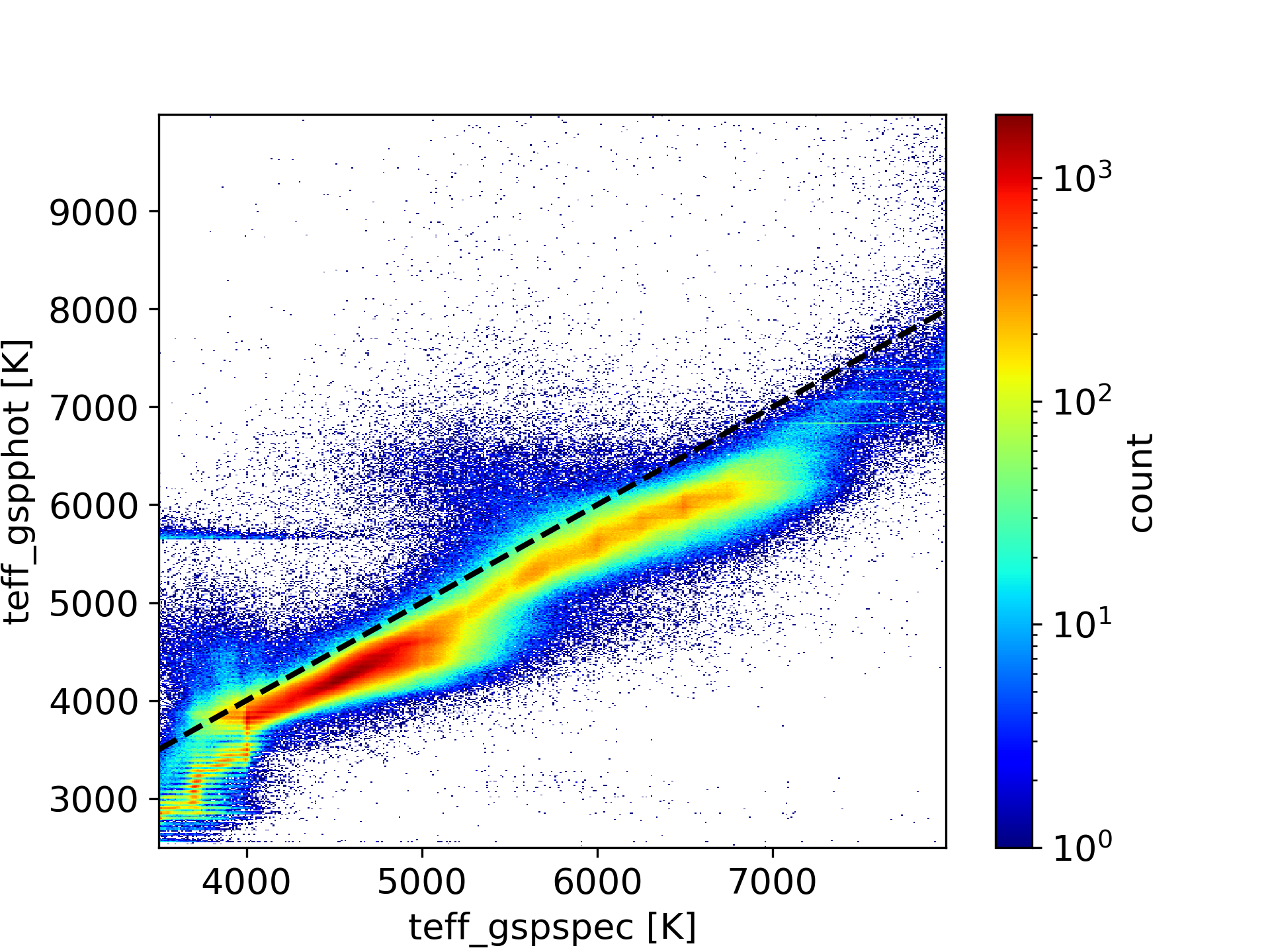}
  \includegraphics[width=5.5cm]{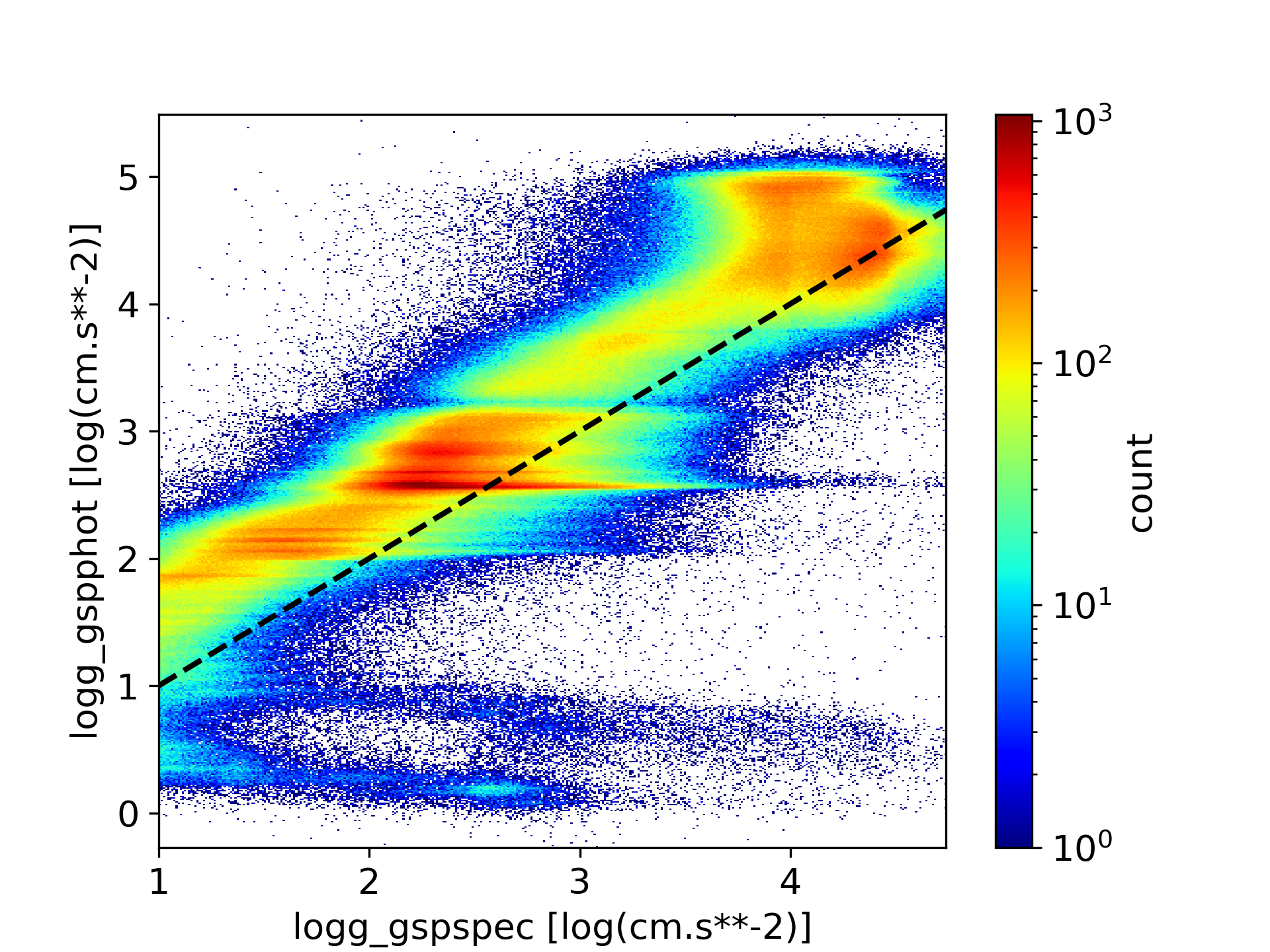}
  \includegraphics[width=5.5cm]{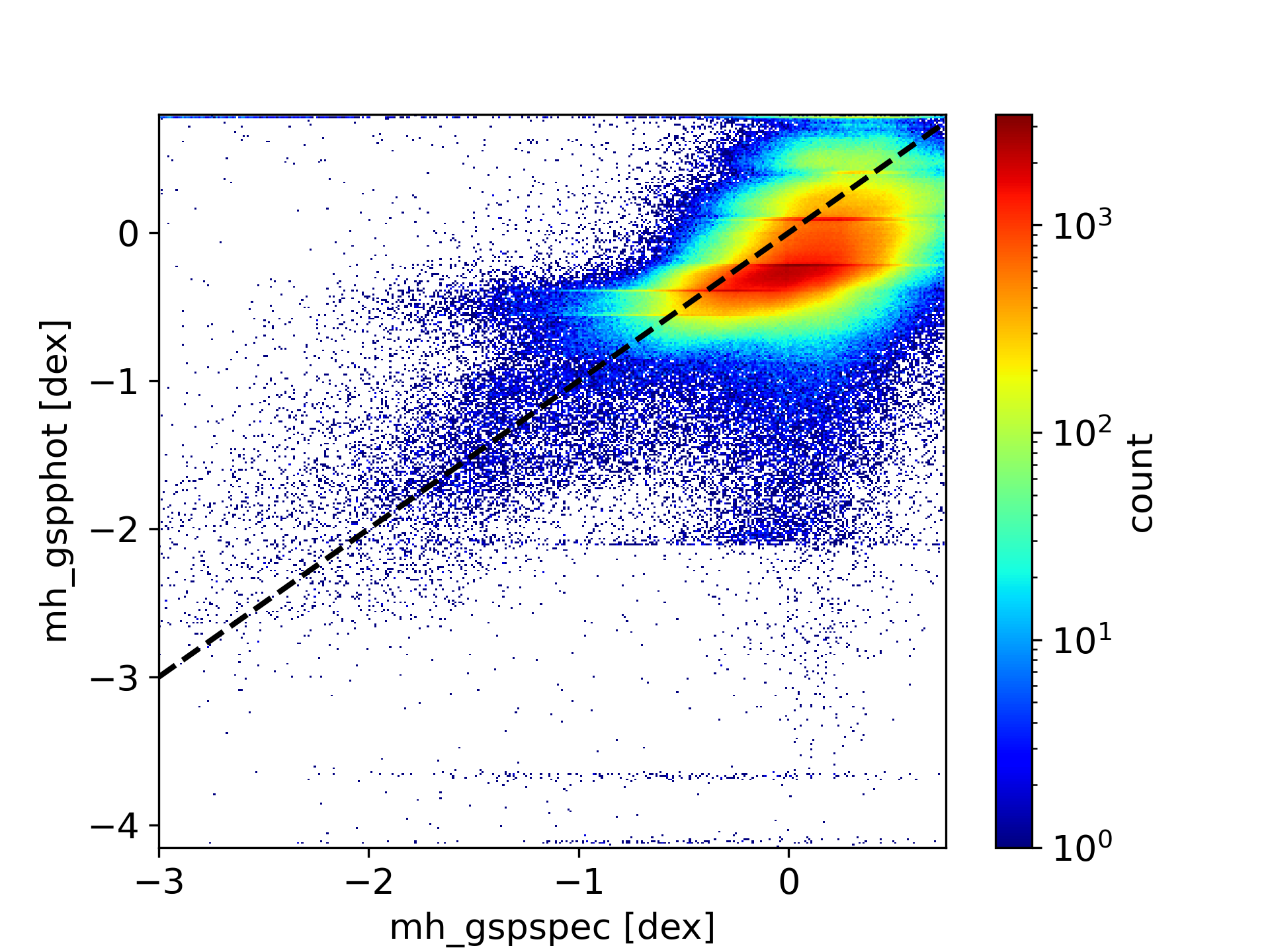}
  \caption{Density plot of the comparison of the temperature (left), surface gravity (middle) and global metallicity (right) provided by
GSP-Phot (y-axis) and GSP-Spec (x-axis). GSP-Phot has been filtered with \texttt{parallax\_over\_error}$>$5 and \texttt{teff\_gspphot}$<$10\,000. 
GSP-Spec parameters have been filtered with \texttt{flags\_gspspec}[1,4,8,13]=0 for \teff, \texttt{flags\_gspspec}[2,5,8,13]=0 for \logg,
and \texttt{flags\_gspspec}[3,6,8]=0 for [M/H]. The black dashed line shows the one-to-one correspondence.}
  \label{fig:ap_gspphot_gspspec}
  \end{center}
\end{figure*}

In \figref{fig:ap_gspphot_gspspec}, we compare the temperature, \teff, the surface gravity, \logg, and global metallicity provided by GSP-Phot 
and GSP-Spec. The results are similar to those obtained in \gdr{3}. We applied the same
filters as in \gdr{3}, as specified in the figure caption. Both methods show reasonable agreement in \teff\ and \logg, although some
trends remain in GSP-Spec. The global metallicities show substantial
dispersion, but less than in \gdr{3}.

\begin{figure}
  \begin{center}
  \includegraphics[width=6.5cm]{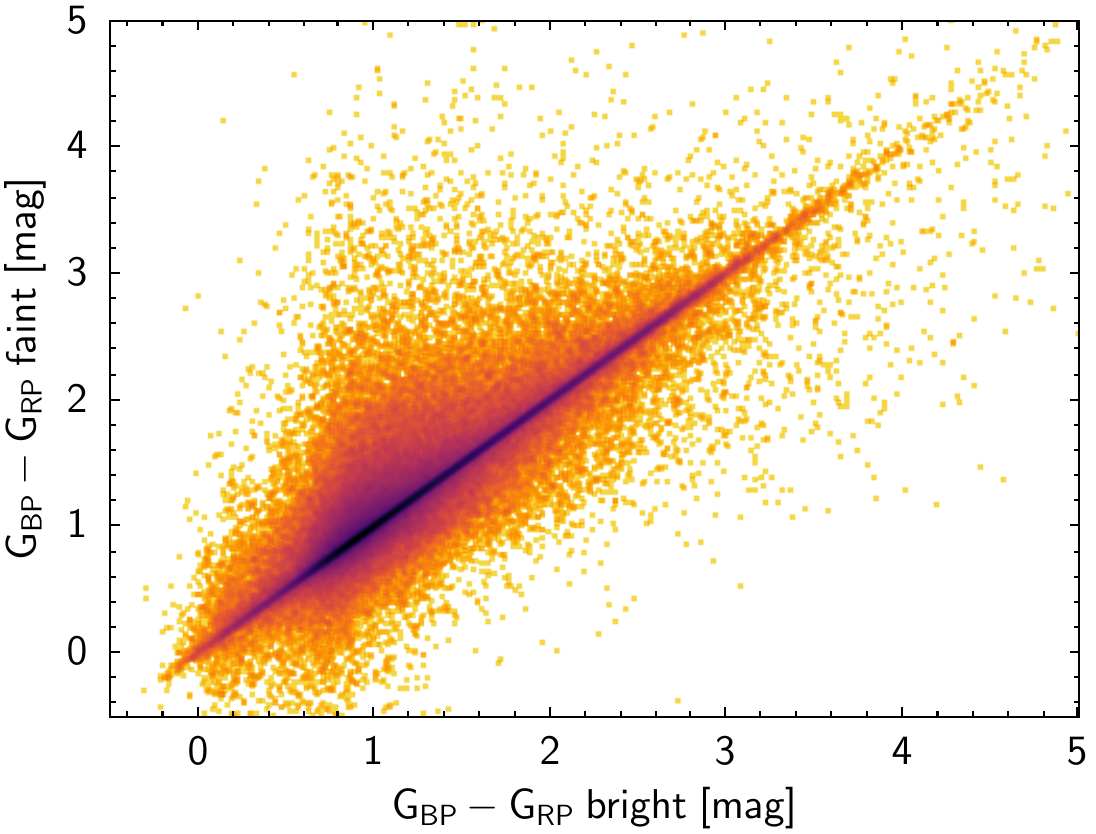}
  \includegraphics[width=6.5cm]{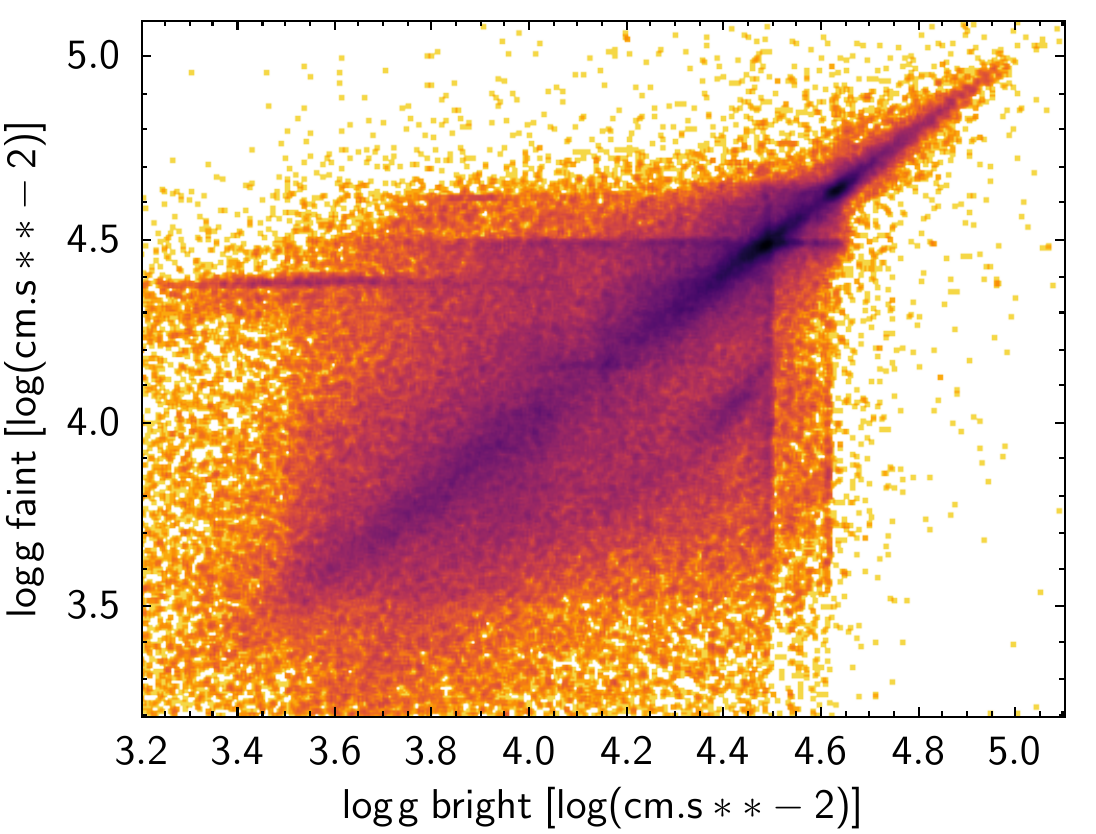}
  \includegraphics[width=6.5cm]{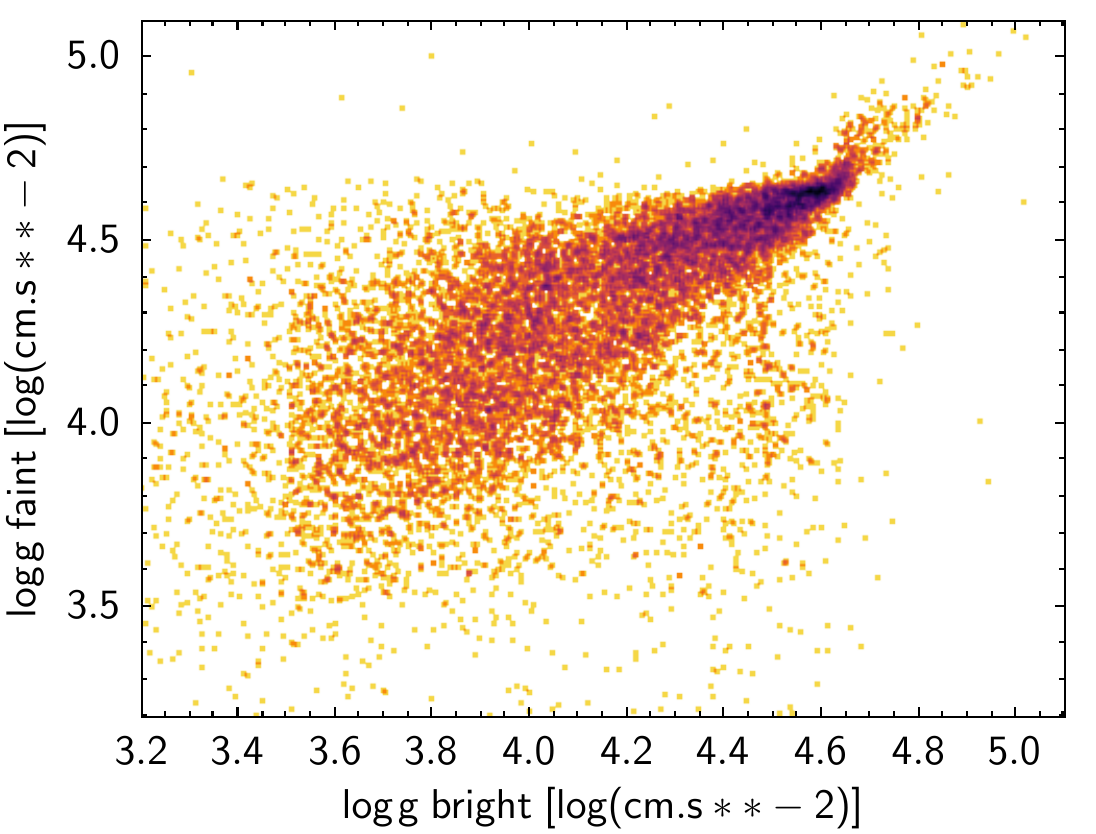}
  \caption{Density plots comparing the components of close pairs from the same dataset as \figref{fig:xp_flux_excess} but limiting the separation to 1\farcs5. {\em Top:} comparison of the colours of the components. {\em Middle:} densest region of the \logg comparison for the same sources as the top panel. {\em Bottom:} same comparison as the middle panel but only for pairs where $C^*_{\rm faint} < 0.1$. }
  \label{fig:ap_bright_faint}
  \end{center}
\end{figure}

Of special interest are the astrophysical parameters of close-pair sources. We consider a pair of sources to be close when both components fall within the same window ($3 \farcs 6$ wide). In this case, the XP spectra may be blended in some scans, and thus the astrophysical parameters derived from them might be contaminated. This possible contamination can be identified by a large flux excess $C^*$ (see \secref{ssec:xpblend}). In \figref{fig:ap_bright_faint} we show a selection of pairs from the same dataset as \figref{fig:xp_flux_excess}, 
but with an additional requirement of separation $<1\farcs5$.
The first panel shows that, in many cases, the fainter component has a colour
similar to that of the brighter component. The middle panel shows the densest
region of the \logg\ comparison for the same pairs, while the bottom panel is
restricted to pairs with $C^*_{\rm faint}<0.1$. The latter selection, for which the flux excess is small, 
yields a substantially more coherent \logg\ distribution, whereas the unfiltered 
sample contains several artificial features.
The figure illustrates that astrophysical parameters for close-pair sources
should be used with caution.

Astrophysical parameters were verified by comparing their sky distribution with the expected distribution from GOG simulations. 
The median effective temperatures, surface gravities, and metallicities from GSP-Phot are
generally close to expectations. However, in some high-extinction regions of
the second Galactic quadrant close to the plane, the metallicities show a
spatial correlation with extinction. This behaviour is not expected, and the
metallicities in these regions should therefore be used with caution.
Moreover, the extinction appears to be generally overestimated by 0.05 to 0.10  magnitudes compared with the simulations.

\subsection{Distance and absolute magnitude}

We compared the absolute magnitude in G given by GSP-Phot with the value
recomputed from the apparent magnitude, the parallax, and the GSP-Phot
extinction in G. The dispersion of this comparison is dominated by the parallax
uncertainty and is substantially reduced when a cut of
\texttt{parallax\_over\_error}\ $>$\ 5 is applied. Note that the
GSP-Phot absolute magnitude is derived from \texttt{distance\_gspphot} and not
from the parallax (see details in \cite{DR3-DPACP-156}). 
Because \texttt{distance\_gspphot} is 
itself constrained by the \gaia parallax,
the two absolute-magnitude estimates are not independent. The scatter in their
difference is therefore driven mainly by the parallax uncertainty and does not
provide an independent assessment of the GSP-Phot absolute magnitude.

\subsection{Stellar evolution parameters}

The FLAME parameters derived from RVS spectra are consistent with the expected
stellar evolutionary trends. Young sources are preferentially found on the
upper main sequence, while giants constitute a more evolved population.
Luminosity and radius increase with evolutionary state, and the highest-mass
sources are concentrated on the upper main sequence. No anomalous features
were identified in these distributions.
 
Radii, masses, luminosities, and ages were also compared with GOG simulations and
are generally consistent with expectations. The exception is the bulge region
(roughly $|b|<15\degr$ and $|l|<50\degr$), where the median stellar radii increase
towards the Galactic centre while the simulations show no such trend with either
longitude or latitude. The effect is also marginally visible in the median
luminosity. Radii and luminosities in this region should be used with caution.

\subsection{Epoch data}
  
Epoch data for astrophysical parameters are provided in
\texttt{ap\_xp\_epoch} for ultra-cool dwarfs, derived by the ESP-UCD module,
and in \texttt{ap\_rvs\_epoch} for the different abundances. The
$H_{\alpha}$ equivalent-width field in \texttt{ap\_xp\_epoch} is unpopulated
in this release, and the observation-time encoding contains anomalies that
prevent its direct use.

\begin{figure}
  \centering
  \includegraphics[width=\columnwidth]{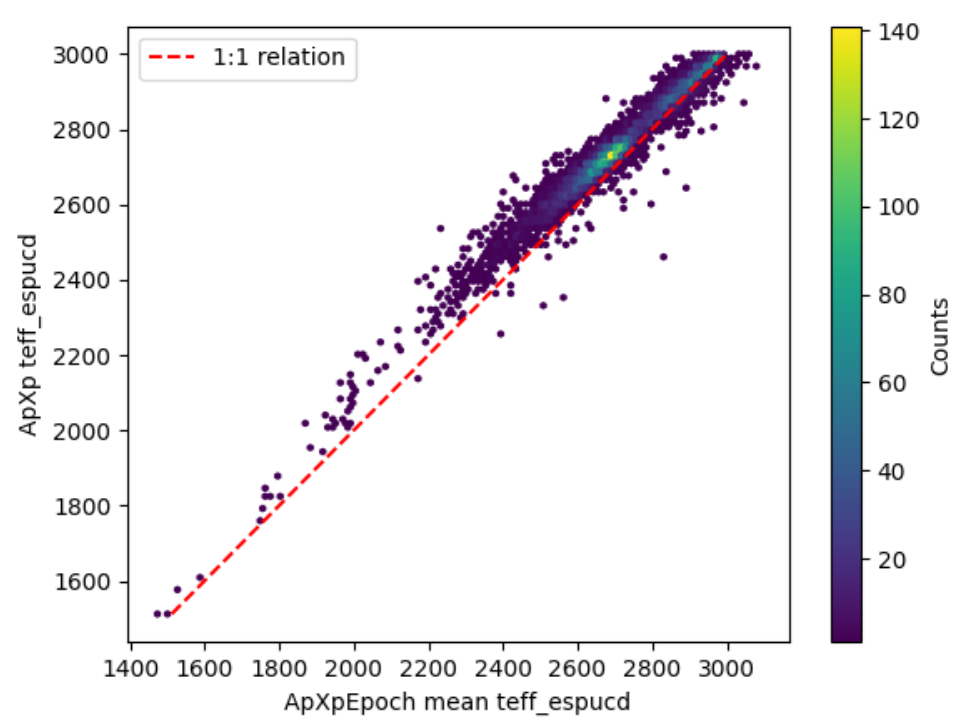}
  \caption{Comparison of the mean epoch-level \texttt{teff\_espucd} in
  \texttt{ap\_xp\_epoch} with the corresponding source-level value in
  \texttt{ap\_xp}. The dashed red line marks the one-to-one relation.}
  \label{fig:ap_ucd_epoch}
\end{figure}

In \figref{fig:ap_ucd_epoch}, we compare the mean
\texttt{teff\_espucd} from the epoch measurements of each source with the
corresponding source-level value in the \texttt{ap\_xp} table. 
The \texttt{ap\_xp} values are systematically higher, with a mean difference
$\texttt{teff\_espucd}_{\rm ap\_xp}
-\langle\texttt{teff\_espucd}_{\rm epoch}\rangle$ of 40~K and a median
absolute deviation of 27~K. The same temperature model is
used for the epoch and combined RP spectra, so the offset arises from the
spectral processing rather than from the parametrisation itself. 
In particular, the shift is associated with the regularisation required by
the weighted ridge regression of the partially calibrated epoch spectra. The bias
decreases for brighter sources and approaches zero at approximately
$G_{\rm RP}=14$--15~mag.

\subsection{Validation of the chemical abundances from RVS spectra\label{sec:rvs_ges}}

The \texttt{ap\_chem} table provides the individual chemical abundances derived
by the GSP-Spec MatisseGauguin pipeline, together with their 16th and 84th
percentiles, the number of lines used, the line-scatter uncertainty, the minimum measurable abundance, 
and the corresponding post-processed calibrated abundances and percentiles.

A known processing issue affects the calibrated abundances: for some sources,
a calibrated abundance is populated even though the corresponding
uncalibrated value is null. These calibrated values should not be used for
scientific analysis. Users should therefore require the corresponding
uncalibrated abundance to be non-null when selecting calibrated values. For
the affected individual abundances, the corresponding abundance-quality flags
in \texttt{flags\_gspspec} are set to 9.

\begin{figure}
 \begin{center}
\includegraphics[width=\hsize]{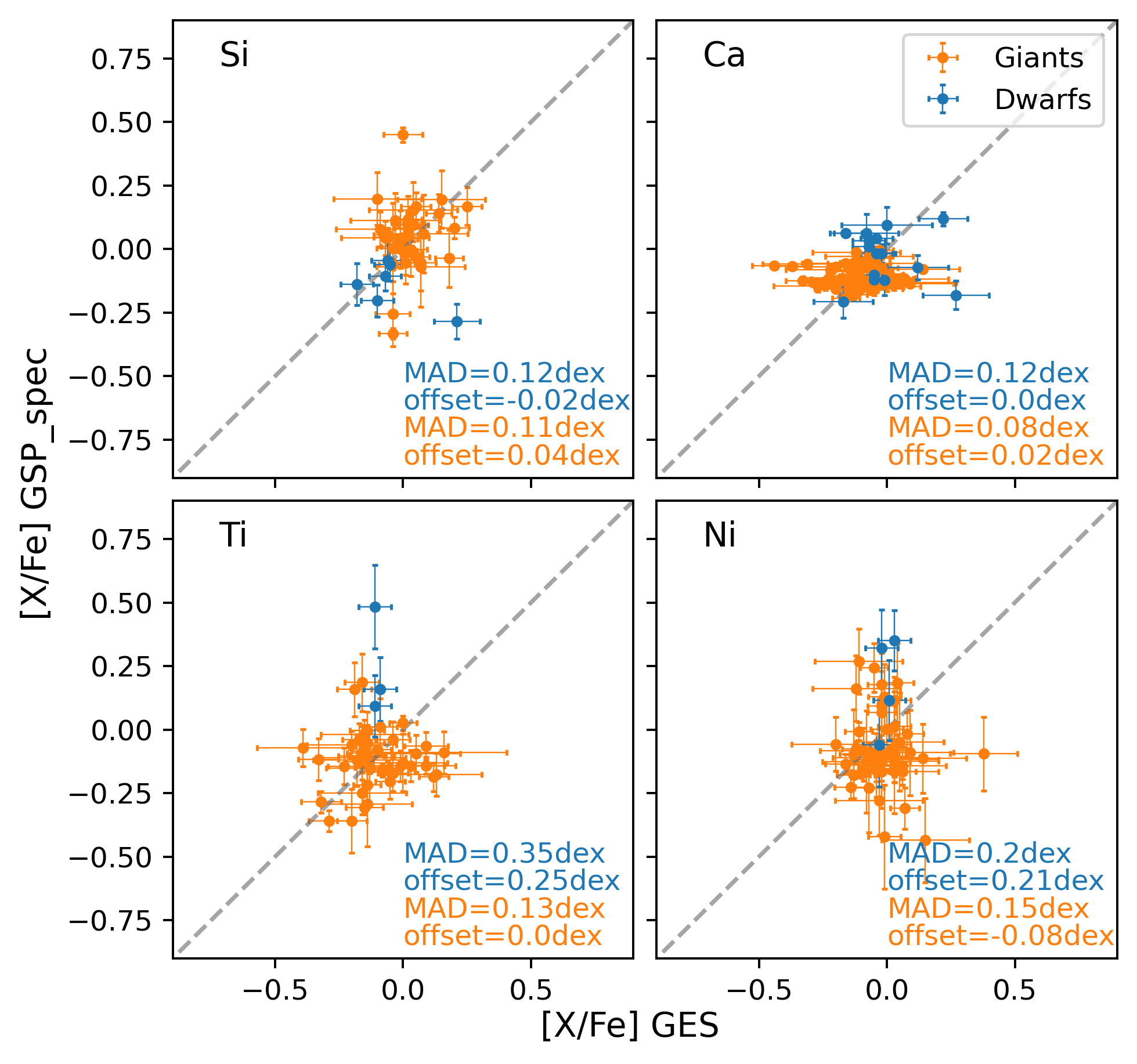}\\
\end{center}
\caption{Comparison between the \gaia\ and GES chemical abundances 
for four elements. The statistics report the MAD and
the median (offset) of the residuals, \gaia\ minus GES.}
\label{fig:ap_chem_ABD_GES_comp}
\end{figure}

The accuracy and precision of the chemical abundances were assessed through
comparison with Gaia-ESO Survey (GES) data \citep[GES,][]{2024A&A...684A.148W}.
Stars flagged as \texttt{SNR} (low signal-to-noise) or \texttt{SRP}
(spectral reduction problems) were removed from the GES sample.
After this selection, the cross-match between the GES and the \gaia\ samples found 2068 stars in
common that we used for the comparison.
For the \gaia\ abundances we consider here the uncalibrated values.
The GES abundances were scaled to the solar abundances of \citet{2009ARA&A..47..481A}.
In \figref{fig:ap_chem_ABD_GES_comp} we show the one-to-one comparison 
of four elements between \gaia\ and GES. The MAD
of the residuals (\gaia\ minus GES) is of the order of 0.1~dex or less.

\begin{figure}
 \begin{center}
\includegraphics[width=\hsize]{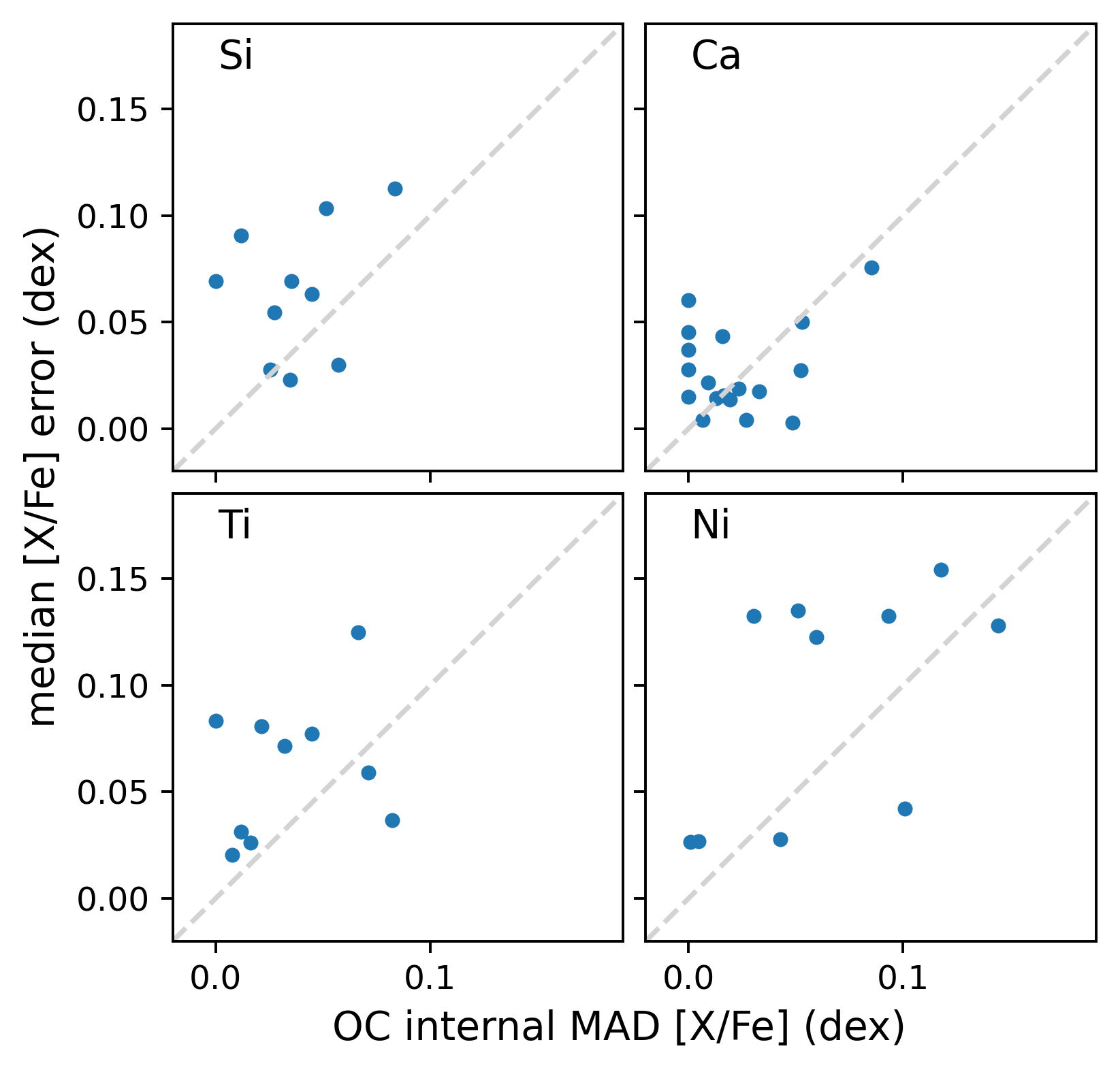}\\
\end{center}
\caption{Median reported abundance uncertainty of the OC members
($y$-axis) versus the internal abundance dispersion of the corresponding OC
($x$-axis).}
\label{fig:ap_chem_XFe_err}
\end{figure}

To assess the reliability of the chemical-abundance uncertainties, we compared
the median abundance uncertainty of the members of each open cluster (OC) with
the internal abundance dispersion of the same cluster. Assuming that the OCs
are chemically homogeneous, the internal dispersion provides an estimate of
the abundance uncertainty. In \figref{fig:ap_chem_XFe_err}, we show this
comparison for four elements; accurate uncertainty estimates should follow the
one-to-one relation. The distributions show considerable scatter around this
relation, with a slight tendency for the reported uncertainties to be
overestimated: for Si, Ti, and Ni, more clusters lie above than below the
one-to-one line.

\subsection{Astrophysical parameters of hot stars}

\begin{figure}
 \begin{center}
\includegraphics[width=\hsize]{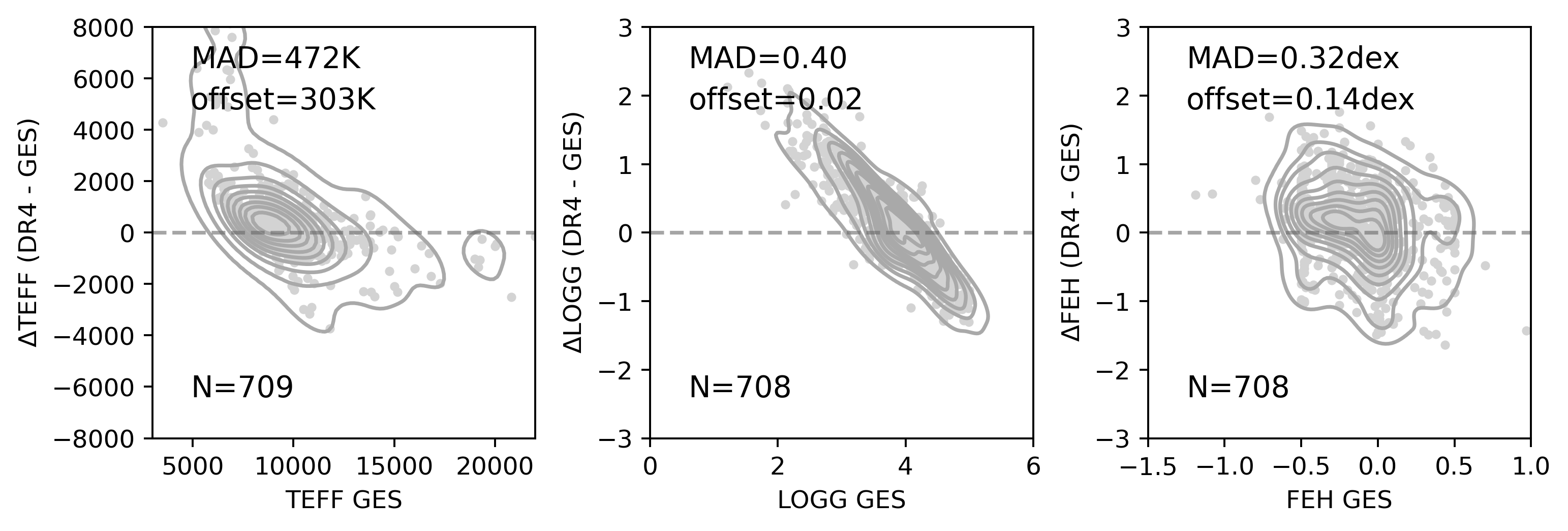}\\
\end{center}
\caption{Comparison between the GES stellar parameters ($x$-axis) and the
residuals \gaia\ minus GES ($y$-axis) for \texttt{ap\_hot} table.}
\label{fig:ap_hot_DR4RC3_GES}
\end{figure}

The stellar parameters from the table \texttt{ap\_hot} are compared to the
GES parameters. The residuals between the two samples are shown
in \figref{fig:ap_hot_DR4RC3_GES}. For \teff we observe a residual offset of
about 300~K with a MAD of 472~K, with the \gaia\ \teff\ tending to be
slightly overestimated for $\teff < 9\,000$~K and underestimated for
$\teff>9\,000$~K. No sensitivity to gravity is detected: the estimates clump 
around $\logg \sim 4$ regardless of the reference value. Metallicity has low precision
with residuals $MAD=0.32$~dex in the GES metallicity range $[-0.5,0.5]$~dex.
The \texttt{ap\_hot} \logg\ and metallicity estimates should therefore be used
with caution in analyses requiring accurate surface gravities or metallicities.

\subsection{Astrophysical parameters of stars with emission lines}
\begin{figure}
 \begin{center}
\includegraphics[width=\hsize]{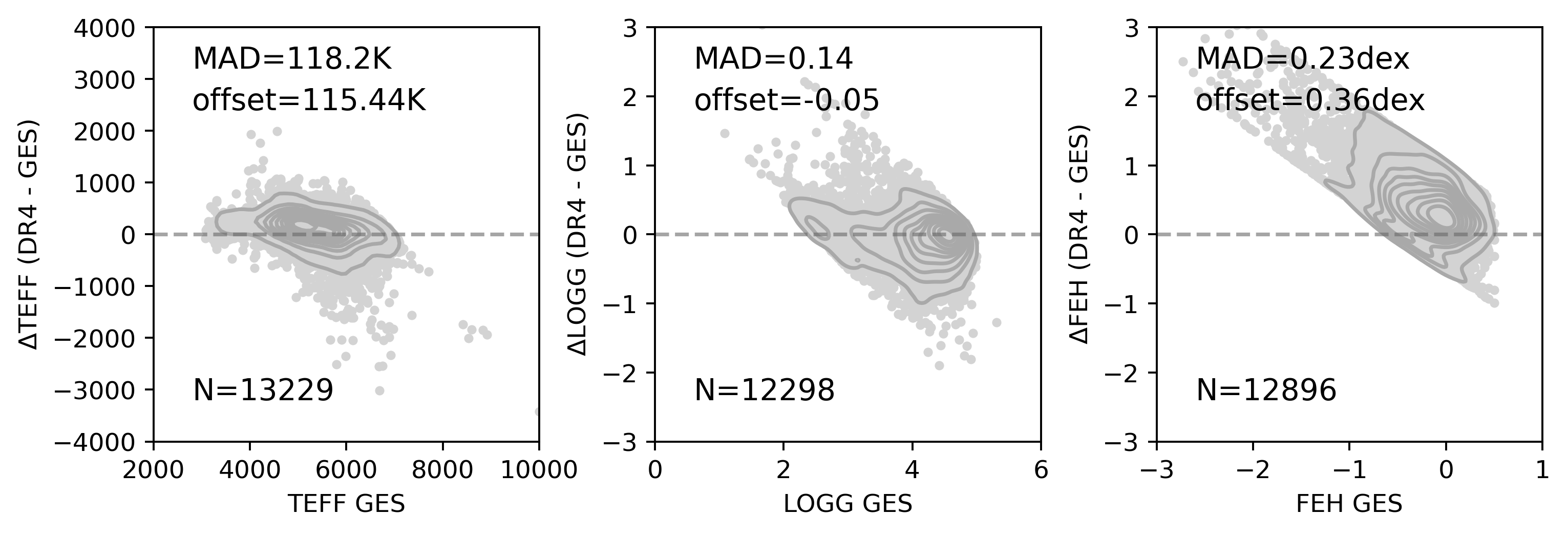}\\
\end{center}
\caption{Comparison between the GES stellar parameters ($x$-axis) and the
\gaia\ minus GES ($y$-axis) for the \texttt{ap\_emission} table.}
\label{fig:comparison_ap_emission_GES}
\end{figure}

We compared the stellar parameters from the table \texttt{ap\_emission} to
the Gaia-ESO survey parameters. The cross-match between the two samples
returns 13\,229 stars in common. The graphical comparison is illustrated in
\figref{fig:comparison_ap_emission_GES}. We observe a good match for 
\teff with a residual median offset of 118~K and a dispersion of 115~K
between 3\,000 and 8\,000~K. Note
that 57 stars with GES \teff between 8\,000 and 24\,000~K (not shown in
\figref{fig:comparison_ap_emission_GES}) have \gaia\ \teff\
estimates between 5\,500 and 7\,000~K, from which we conclude
that the \teff measures are not reliable for $\teff > 8\,000$~K.
The gravities are reasonably estimated in the \logg range 2--5. The [Fe/H]
estimates are unreliable, since all the stars with GES [Fe/H] between $-3.4$
and $0.5$~dex are estimated between $-0.5$ and $1.0$~dex. The \texttt{ap\_emission} 
metallicities should therefore not be used for
metallicity or chemical-tagging studies, while the temperature estimates
should be restricted to approximately $3\,000$--$8\,000$~K.

\section{Interstellar medium\label{sec:ism}}
\label{sec:ISM}

\begin{figure}
  \begin{center}
  \includegraphics[width=\columnwidth]{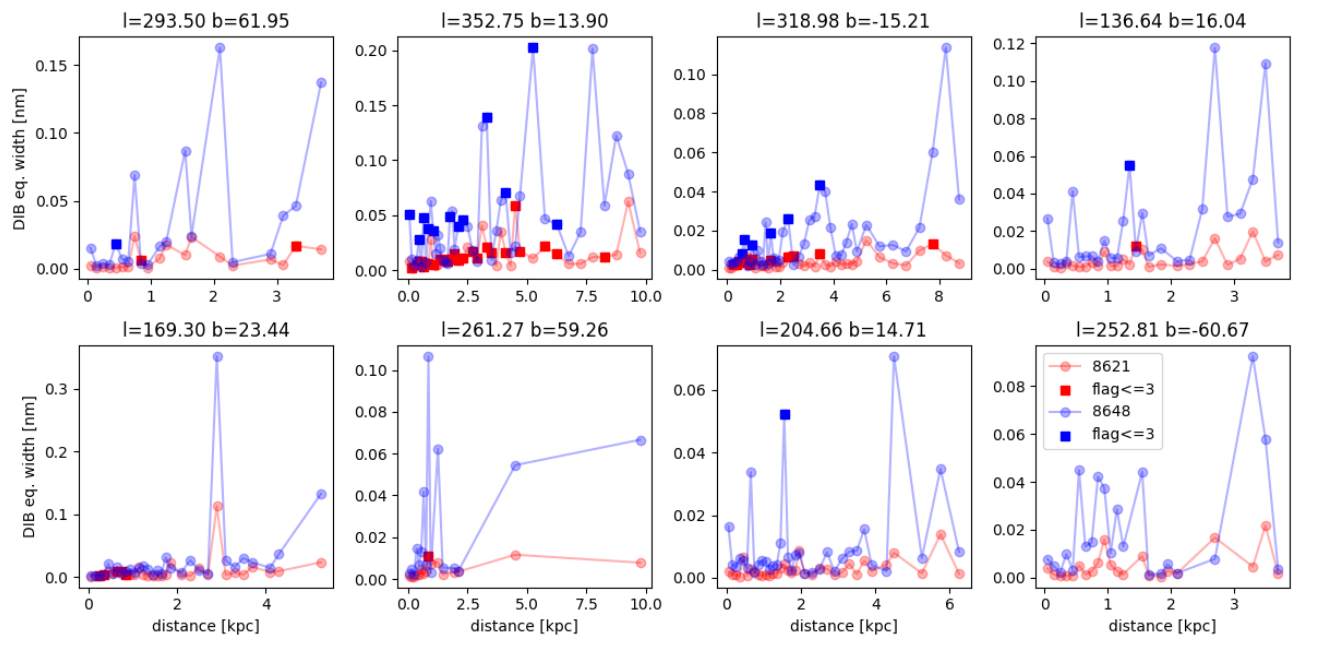}
  \includegraphics[width=\columnwidth]{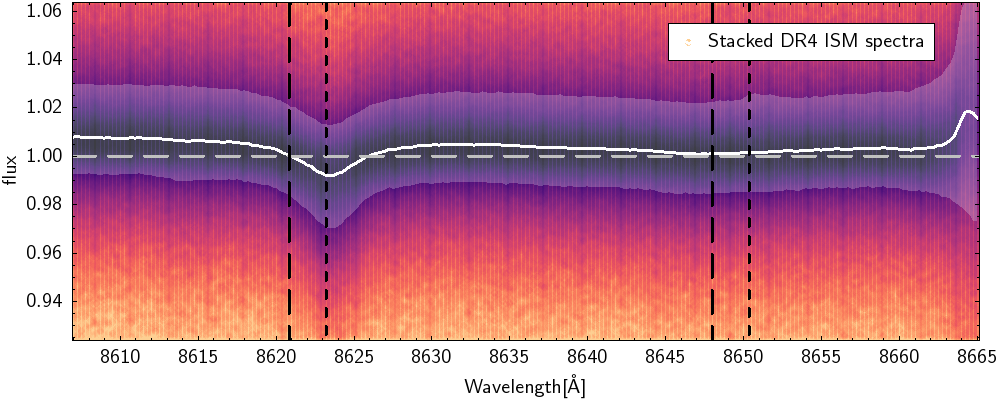}
  \caption{Top panels: DIB equivalent widths as a function of distance, for eight random sightlines. Bottom panel: stacked ISM spectra (10 million data points in the {\tt interstellar\_medium\_spectra} table), with the running median highlighted as the white line and the expected position of the two DIBs (both in air and vacuum wavelengths) highlighted as dashed vertical lines.}
  \label{fig:ism}
  \end{center}
\end{figure}

\gdr{4} contains four tables related to the Milky Way's interstellar medium. These are {\tt interstellar\_medium\_params} and {\tt interstellar\_medium\_spectra}, focusing on diffuse interstellar bands (DIBs) revealed by RVS spectra, as described in \citet{DR3-DPACP-144} and \citet{FPR-DPACP-196}, and {\tt total\_galactic\_extinction} and {\tt total\_galactic\_extinction\_opt} (TGE), containing {\it Gaia}'s full-sky, two-dimensional, multi-resolution map of integrated interstellar extinction within the Milky Way and first described in \citet{DR3-DPACP-185}.

Regarding the DIB-related tables, several minor issues already found in \gdr{3} \citep{DR3-DPACP-127} persist. Most are related to the faintness of the ISM features in the RVS spectra. As a consequence, the DIB equivalent widths as a function of Galactic coordinates and distance reported in {\tt interstellar\_medium\_params} do not always increase monotonously with distance, even when filtering the results by quality flags  to exclude unreliable voxels of the map (see Fig.~\ref{fig:ism}, top panels).

In particular, the DIB feature at 864.8\,nm is so weak that is rarely
ever credibly detected (i.e.\ {\tt flag}\ $=0$). Furthermore, the stellar distances of the sources used to construct this map were estimated as $d = 1.$/{\tt parallax}, without taking into account the recommended parallax zero point correction and without a proper statistical treatment of the parallax inversion in the presence of sizeable parallax uncertainties \citep{DR2-DPACP-38}.
In addition, the continuum normalisation of the mean ISM spectra in {\tt interstellar\_medium\_spectra} is systematically slightly off and, as a consequence, the reported uncertainties of the DIB equivalent widths are likely underestimated. The wavelength of the weaker DIB at 864.8\,nm is also globally offset towards smaller values than expected in vacuum (see Fig.~\ref{fig:ism}, bottom panel).

\begin{figure}
  \begin{center}
  \includegraphics[width=7cm]{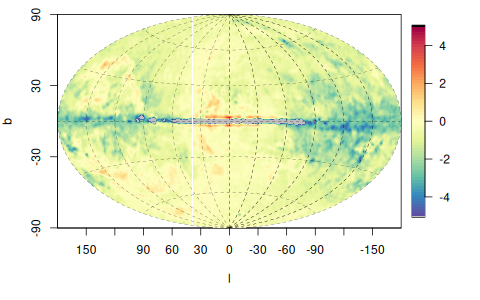}
  \caption{Comparison of TGE \texttt{opt} extinctions corrected by a constant shift of 0.1~mag with the {\it Planck} extinction map (\fieldName{a0_median} $-$ 0.1 $-$ {\it Planck} $A_0$ for pixels with \fieldName{status=0}, normalised by \fieldName{a0_mean_absolute_deviation}).}
  \label{fig:tgeVplanck}
  \end{center}
\end{figure}

The TGE map tables, derived from GSP-Phot astrophysical parameters (see Sect.~\ref{sec:ap}), show a significantly better resolution than in \gdr{3}, i.e.\ they have a better coverage at deeper HEALPix levels. They are also smoother and show fewer
artefacts (for example, the imprint of the Magellanic Clouds has disappeared from the map). Nevertheless, a global offset of $\simeq +0.1$ mag with respect to the extinction map derived by {\it Planck} has been observed, the low extinctions are strongly over-estimated due to the GSP-Phot over-estimation (see \secref{sec:ap}) and the Galactic plane extinctions are by construction under-estimated due to the fact that the \gaia observations do not cover the entire extent of the Galactic disc (Fig.~\ref{fig:tgeVplanck}). We suggest to prefer \fieldName{a0_mean_absolute_deviation} as an uncertainty measure of the TGE in a given direction over \fieldName{a0_uncertainty}.

\section{Conclusions}

\begin{table}
\begin{center}
\caption{\new{Principal recommendations for using \gdr{4}.}\label{tab:recom}}
{\small
\begin{tabular}{p{27mm}p{40mm}p{10mm}}
\hline\hline
\new{Item}  &  \new{Recommendation} & \new{Section}  \\ \hline
\new{Astrometry, AGIS} & \new{Check \texttt{unreliable\_astrometry}} & \new{\ref{ssec:astr}}\\
\new{Parallax, AGIS} & \new{Subtract \texttt{tentative\_parallax\_bias}} & \new{\ref{ssec:tbias}}\\
\new{Astrometric errors} & \new{NB they are underestimated} & \new{\ref{ssec:azero},\ref{sec:epoch_ast}}\\
\new{Faint XP spectra} & \new{NB they are too faint} & \new{\ref{sec:bprp_phot}}\\
\new{XP photometry} & \new{Avoid large $C^*$} & \new{\ref{ssec:xpblend}}\\
\new{Parallax, SEAPipe}& \new{Calculate and subtract bias} & \new{\ref{sec:apipe}}\\
\new{Parallax, SIF CF} & \new{Often best avoided} & \new{\ref{sec:apipe}}\\
\new{Prop.\ motion, SIF CF} & \new{Often best avoided} & \new{\ref{sec:apipe}}\\
\new{Close source pairs} & \new{Check if $G$ can be trusted} & \new{\ref{ssec:id}}\\
\new{Extinction} & \new{NB bias in $A_0$} & \new{\ref{sec:ap_extinction}}\\
\new{Astrophys.\ params} & \new{Avoid large $C^*$} & \new{\ref{ssec:teffetc}}\\
\hline
\end{tabular}
}
\end{center}
\end{table}

We have analysed a series of aspects of \gdr{4}, but because of the sheer
quantity of tables and fields, we make no claim to have covered them all.  For
several pipelines, information on their validation must therefore be sought in
the dedicated papers.

\new{For convenience, we summarise our principal recommendations from this
validation exercise in Table~\ref{tab:recom}.  In addition, a few dozen known
issues are reported in a dedicated web
page\footnote{\url{https://www.cosmos.esa.int/web/gaia/dr4-known-issues}},
together with advice on how to deal with them.  }

The overall completeness of the release is very high all the way down to $G =
20.6$\,mag, but a few magnitudes brighter in extreme regions like Baade's window
or the centre of globular clusters.

With the introduction of pipelines like SEAPipe, and the improved image
parameter determination in individual transits, the completeness in angular
separation is much improved as compared to \gdr{3}, but at low ecliptic
latitudes, the scanning law creates shadow regions around intermediate
magnitude stars as illustrated in \figref{fig:pair_diagram}.

As in previous releases, the astrometric solutions for parallax and proper
motion are of high quality for the majority of sources, but are distorted to
some degree for a significant minority. The new quality flag,
\fieldName{unreliable_astrometry}, is a good help when selecting clean samples,
but some additional filtering will often be needed, depending on the use-case.

The parallaxes still show a small bias, and a tentative estimation is provided
for each AGIS solution. For SEAPipe, the bias is nearly the same as for AGIS,
\new{and in both cases we recommend subtracting the bias.}
 \new{For} SIF CF it is much larger\new{, 1--2\,mas,} and different in each field\new{, cf.\ Sect.~\ref{sec:apipe}, and for many applications it is recommendable not to use SIF CF parallax and proper motion.}

\new{
The astrometric uncertainties are often underestimated. This becomes clear in
the tests involving binaries and clusters, as discussed in Sects.~\ref{ssec:azero} 
and \ref{sec:epoch_ast}.
}

The $G$ photometry will typically come  from PhotPipe and the astrometry from
AGIS, but for a close source pair, the two pipelines may target different
components, or one of them may be targeting a blend and the other not. Several
catalogue fields can help identifying such cases, as discussed in
\secref{ssec:id}.

For the \gbp and \grp photometry and spectra, contamination by close neighbours
can be checked using the corrected flux excess, available in the \gaia archive
as the function \fieldName{gaia_phot_bp_rp_excess_factor_corr}, which is
sensitive to a mismatch between the $G$ photometry and the XP photometry.
Extended objects will also show a mismatch, so an excess needs not come from a
neighbour.

\new{Comparing XP photometry with the integration of the calibrated XP spectra,
we notice a colour dependent difference in \gbp for sources brighter than 16\,mag,
 and a much larger difference for fainter sources in \gbp as well as \grp, cf.\
\secref{sec:bprp_phot}. This points to inconsistencies between the two different pipelines
processing the XP observations, but does not suggest serious issues with the photometry.
}

Studies of emission lines show that the XP epoch spectra are not optimally
aligned, but tools exist to provide the necessary corrections.

The astrophysical parameters can only be reliably derived if the XP spectra are
undisturbed, so also here, the flux excess is a useful quality indicator.
For astrophysical epoch data, there is an offset for \teff for ultra cool 
dwarfs, and some technical issues with the table.
Comparisons with the Gaia-ESO survey largely confirm the chemical abundances,
but for the astrophysical parameters they point to difficulties for hot stars
especially for \logg.

\new{
Extinction values for individual sources are overestimated for several types of
sources, cf.\ \secref{sec:ap_extinction}. Also the maps of Galactic extinction
show a general bias around 0.1~mag, cf.\ \secref{sec:ISM}.
}

The radial velocity validation confirms the general good quality of the
published measurements and the reliability of their uncertainties, but we still
see weak signatures of spectral contamination from brighter neighbours. The new
\texttt{radial\_velocity\_single\_is\_valid} flag efficiently identifies most
of the problematic measurements, removing the majority of sources with extreme
radial velocities and large uncertainties, while a fraction of potentially
valid measurements remains among the sources flagged as invalid.  We note that
statistically, the invalid velocities contain valid information for large sets
of sources. Approximately 300\,000 valid radial velocities are not propagated
into \texttt{gaia\_source} because they belong to duplicated sources.

For Solar System objects, \gdr{4} includes observations of more than 400\,000
minor planets, satellites, and comets. The astrometry, photometry, and XP spectra
are all of very high quality.

\begin{acknowledgements}
This work presents results from the European Space Agency (ESA) space mission \gaia. \gaia data are being processed by the \gaia Data Processing and Analysis Consortium (DPAC). Funding for the DPAC is provided by national institutions, in particular the institutions participating in the \gaia Multilateral Agreement (MLA). The \gaia mission website is \url{https://www.cosmos.esa.int/gaia}. The \gaia archive website is \url{https://archives.esac.esa.int/gaia}. The detailed list of acknowledgements for the \gaia mission and data processing can be found in \citet{DR4-DPACP-297} and at \url{https://gea.esac.esa.int/archive/documentation/GDR4/Miscellaneous/sec_acknowl}. Instructions for how to acknowledge the use of \gaia data are given at \url{https://www.cosmos.esa.int/web/gaia-users/credits}.

This research has made an extensive use of Aladin and the SIMBAD, VizieR
databases operated at the Centre de Donn\'ees Astronomiques (Strasbourg) in
France and of the software TOPCAT \citep{2005ASPC..347...29T}.

Support to this study has been provided by the Agenzia Spaziale Italiana (ASI) through contract ASI 2025-10-H.00.

OJA acknowledges funding from ``Swedish National Space Agency 2023-00154 David Hobbs The GaiaNIR Mission'' and ``Swedish National Space Agency 2023-00137 David Hobbs The Extended Gaia Mission.''

This work was supported by the Spanish MICIN/AEI/10.13039/501100011033 and by "ERDF A way of making Europe" by the European Union through grant PID2021-122842OB-C21 and PID2024-157964OB-C21, and the Institute of Cosmos Sciences University of Barcelona (ICCUB, Unidad de Excelencia Mar\'{\i}a de Maeztu) through grant CEX2024-001451-M and the project 2021-SGR-00679 GRC de l'Ag\`encia de Gesti\'o d'Ajuts Universitaris i de Recerca (Generalitat de Catalunya).

\end{acknowledgements}

\bibliographystyle{aa} 
\bibliography{biblio,dpac,PVP,dr4-papers,dr4_ref} 

@article{DR4-DPACP-234,
	author = {{Babusiaux}, C. and {et al.}},
	title = "{Mass-luminosity relation}",
	year = 2026,
	journal = {in prep.}
}

@article{DR4-DPACP-262,
	author = {{Tanga}, P. and {et al.}},
	title = "{Small bodies of the Solar System: astrometric quality, orbits and dynamical model}",
	year = 2026,
	journal = {in prep.}
}

@article{DR4-DPACP-263,
	author = {{Spoto}, F. and {et al.}},
	title = "{Asteroid families as seen by Gaia}",
	year = 2026,
	journal = {in prep.}
}

@article{DR4-DPACP-277,
	author = {{Clementini}, G. and {et al.}},
	title = "{Classical pulsating stars, a gold mine for exploring the Milky Way in space and time}",
	year = 2026,
	journal = {in prep.}
}

@ARTICLE{riello2021,
       author = {{Riello}, M. and {De Angeli}, F. and {Evans}, D.~W. and {Montegriffo}, P. and {Carrasco}, J.~M. and {Busso}, G. and {Palaversa}, L. and {Burgess}, P.~W. and {Diener}, C. and {Davidson}, M. and {Rowell}, N. and {Fabricius}, C. and {Jordi}, C. and {Bellazzini}, M. and {Pancino}, E. and {Harrison}, D.~L. and {Cacciari}, C. and {van Leeuwen}, F. and {Hambly}, N.~C. and {Hodgkin}, S.~T. and {Osborne}, P.~J. and {Altavilla}, G. and {Barstow}, M.~A. and {Brown}, A.~G.~A. and {Castellani}, M. and {Cowell}, S. and {De Luise}, F. and {Gilmore}, G. and {Giuffrida}, G. and {Hidalgo}, S. and {Holland}, G. and {Marinoni}, S. and {Pagani}, C. and {Piersimoni}, A.~M. and {Pulone}, L. and {Ragaini}, S. and {Rainer}, M. and {Richards}, P.~J. and {Sanna}, N. and {Walton}, N.~A. and {Weiler}, M. and {Yoldas}, A.},
        title = "{Gaia Early Data Release 3. Photometric content and validation}",
      journal = {\aap},
         year = 2021,
        month = may,
       volume = {649},
          eid = {A3},
        pages = {A3},
          doi = {10.1051/0004-6361/202039587},
archivePrefix = {arXiv},
       eprint = {2012.01916},
 primaryClass = {astro-ph.IM},
       adsurl = {https://ui.adsabs.harvard.edu/abs/2021A&A...649A...3R}
}

@ARTICLE{2016A&A...595A...1G,
   author = {{Gaia Collaboration} and {Prusti}, T. and {de Bruijne}, J.~H.~J. and 
	{Brown}, A.~G.~A. and {Vallenari}, A. and {Babusiaux}, C. and 
	{Bailer-Jones}, C.~A.~L. and {Bastian}, U. and {Biermann}, M. and 
	{Evans}, D.~W. and et al.},
    title = "{The Gaia mission}",
  journal = {\aap},
archivePrefix = "arXiv",
   eprint = {1609.04153},
 primaryClass = "astro-ph.IM",
     year = 2016,
    month = nov,
   volume = 595,
      eid = {A1},
    pages = {A1},
      doi = {10.1051/0004-6361/201629272},
   adsurl = {http://adsabs.harvard.edu/abs/2016A%26A...595A...1G}
}

@article{DR3-DPACP-156,
        author = {{Andrae}, R. and {Fouesneau}, M. and {Sordo}, R. and {Bailer-Jones}, C.~A.~L. and {Dharmawardena}, T.~E. and {Rybizki}, J. and {De Angeli}, F. and {Lindstr{\o}m}, H.~E.~P. and {Marshall}, D.~J. and {Drimmel}, R. and {Korn}, A.~J. and {Soubiran}, C. and {Brouillet}, N. and {Casamiquela}, L. and {Rix}, H.-W. and {Abreu Aramburu}, A. and {{\'A}lvarez}, M.~A. and {Bakker}, J. and {Bellas-Velidis}, I. and {Bijaoui}, A. and {Brugaletta}, E. and {Burlacu}, A. and {Carballo}, R. and {Chaoul}, L. and {Chiavassa}, A. and {Contursi}, G. and {Cooper}, W.~J. and {Creevey}, O.~L. and {Dafonte}, C. and {Dapergolas}, A. and {de Laverny}, P. and {Delchambre}, L. and {Demouchy}, C. and {Edvardsson}, B. and {Fr{\'e}mat}, Y. and {Garabato}, D. and {Garc{\'\i}a-Lario}, P. and {Garc{\'\i}a-Torres}, M. and {Gavel}, A. and {Gomez}, A. and {Gonz{\'a}lez-Santamar{\'\i}a}, I. and {Hatzidimitriou}, D. and {Heiter}, U. and {Jean-Antoine Piccolo}, A. and {Kontizas}, M. and {Kordopatis}, G. and {Lanzafame}, A.~C. and {Lebreton}, Y. and {Licata}, E.~L. and {Livanou}, E. and {Lobel}, A. and {Lorca}, A. and {Magdaleno Romeo}, A. and {Manteiga}, M. and {Marocco}, F. and {Mary}, N. and {Nicolas}, C. and {Ordenovic}, C. and {Pailler}, F. and {Palicio}, P.~A. and {Pallas-Quintela}, L. and {Panem}, C. and {Pichon}, B. and {Poggio}, E. and {Recio-Blanco}, A. and {Riclet}, F. and {Robin}, C. and {Santove{\~n}a}, R. and {Sarro}, L.~M. and {Schultheis}, M.~S. and {Segol}, M. and {Silvelo}, A. and {Slezak}, I. and {Smart}, R.~L. and {S{\"u}veges}, M. and {Th{\'e}venin}, F. and {Torralba Elipe}, G. and {Ulla}, A. and {Utrilla}, E. and {Vallenari}, A. and {van Dillen}, E. and {Zhao}, H. and {Zorec}, J.},
        title = "{Gaia Data Release 3. Analysis of the Gaia BP/RP spectra using the General Stellar Parameterizer from Photometry}",
      journal = {\aap},
         year = 2023,
        month = jun,
       volume = {674},
          eid = {A27},
        pages = {A27},
          doi = {10.1051/0004-6361/202243462},
archivePrefix = {arXiv},
       eprint = {2206.06138},
 primaryClass = {astro-ph.SR},
       adsurl = {https://ui.adsabs.harvard.edu/abs/2023A&A...674A..27A}
}

@article{lowess,
    author = { William S.   Cleveland },
    title = {Robust Locally Weighted Regression and Smoothing Scatterplots},
    journal = {Journal of the American Statistical Association},
    volume = {74},
    number = {368},
    pages = {829-836},
    year  = {1979},
    publisher = {Taylor & Francis},
    doi = {10.1080/01621459.1979.10481038},
    URL = { https://www.tandfonline.com/doi/abs/10.1080/01621459.1979.10481038}
}

@ARTICLE{2024AJ....167..290F,
       author = {{Fuentes-Mu{\~n}oz}, Oscar and {Farnocchia}, Davide and {Naidu}, Shantanu P. and {Park}, Ryan S.},
        title = "{Asteroid Orbit Determination Using Gaia FPR: Statistical Analysis}",
      journal = {\aj},
         year = 2024,
        month = jun,
       volume = {167},
       number = {6},
          eid = {290},
        pages = {290},
          doi = {10.3847/1538-3881/ad4291},
       adsurl = {https://ui.adsabs.harvard.edu/abs/2024AJ....167..290F}
}

@ARTICLE{2022A&A...659A..95T,
       author = {{Tsantaki}, M. and {Pancino}, E. and {Marrese}, P. and {Marinoni}, S. and {Rainer}, M. and {Sanna}, N. and {Turchi}, A. and {Randich}, S. and {Gallart}, C. and {Battaglia}, G. and {Masseron}, T.},
        title = "{Survey of Surveys. I. The largest compilation of radial velocities for the Galaxy}",
      journal = {\aap},
         year = 2022,
        month = mar,
       volume = {659},
          eid = {A95},
        pages = {A95},
          doi = {10.1051/0004-6361/202141702},
archivePrefix = {arXiv},
       eprint = {2110.09316},
 primaryClass = {astro-ph.GA},
       adsurl = {https://ui.adsabs.harvard.edu/abs/2022A&A...659A..95T}
}

@ARTICLE{2024A&A...684A.148W,
       author = {{Worley}, C.~C. and {Smiljanic}, R. and {Magrini}, L. and {Frasca}, A. and {Franciosini}, E. and {Montes}, D. and {Feuillet}, D.~K. and {Tabernero}, H.~M. and {Hern{\'a}ndez}, J.~I. Gonz{\'a}lez and {Villanova}, S. and {Mikolaitis}, {\v{S}}. and {Lind}, K. and {Tautvai{\v{s}}ien{\.{e}}}, G. and {Casey}, A.~R. and {Korn}, A.~J. and {Bonifacio}, P. and {Soubiran}, C. and {Caffau}, E. and {Guiglion}, G. and {Merle}, T. and {Hourihane}, A. and {Gonneau}, A. and {Fran{\c{c}}ois}, P. and {Randich}, S. and {Gilmore}, G. and {Lewis}, J.~R. and {Murphy}, D.~N.~A. and {Jeffries}, R.~D. and {Koposov}, S.~E. and {Blomme}, R. and {Lanzafame}, A.~C. and {Bensby}, T. and {Bragaglia}, A. and {Alfaro}, E.~J. and {Walton}, N.~A. and {Vallenari}, A. and {Prusti}, T. and {Biazzo}, K. and {Jofr{\'e}}, P. and {Zaggia}, S. and {Heiter}, U. and {Marfil}, E. and {Jim{\'e}nez-Esteban}, F. and {Albarr{\'a}n}, M.~L. Guti{\'e}rrez and {Morbidelli}, L.},
        title = "{The Gaia-ESO Survey: The DR5 analysis of the medium-resolution GIRAFFE and high-resolution UVES spectra of FGK-type stars}",
      journal = {\aap},
         year = 2024,
        month = apr,
       volume = {684},
          eid = {A148},
        pages = {A148},
          doi = {10.1051/0004-6361/202347558},
archivePrefix = {arXiv},
       eprint = {2402.06076},
 primaryClass = {astro-ph.SR},
       adsurl = {https://ui.adsabs.harvard.edu/abs/2024A&A...684A.148W}
}

@ARTICLE{2019ApJ...886..108F,
       author = {{Fitzpatrick}, E.~L. and {Massa}, Derck and {Gordon}, Karl D. and {Bohlin}, Ralph and {Clayton}, Geoffrey C.},
        title = "{An Analysis of the Shapes of Interstellar Extinction Curves. VII. Milky Way Spectrophotometric Optical-through-ultraviolet Extinction and Its R-dependence}",
      journal = {\apj},
         year = 2019,
        month = dec,
       volume = {886},
       number = {2},
          eid = {108},
        pages = {108},
          doi = {10.3847/1538-4357/ab4c3a},
archivePrefix = {arXiv},
       eprint = {1910.08852},
 primaryClass = {astro-ph.GA},
       adsurl = {https://ui.adsabs.harvard.edu/abs/2019ApJ...886..108F}
}

@ARTICLE{2021A&A...652A..45L,
       author = {{Lindegren}, Lennart and {Dravins}, Dainis},
        title = "{Astrometric radial velocities for nearby stars}",
      journal = {\aap},
         year = 2021,
        month = aug,
       volume = {652},
          eid = {A45},
        pages = {A45},
          doi = {10.1051/0004-6361/202141344},
archivePrefix = {arXiv},
       eprint = {2105.09014},
 primaryClass = {astro-ph.SR},
       adsurl = {https://ui.adsabs.harvard.edu/abs/2021A&A...652A..45L}
}

@ARTICLE{1997A&A...323..620K,
       author = {{Kovalevsky}, J. and {Lindegren}, L. and {Perryman}, M.~A.~C. and {Hemenway}, P.~D. and {Johnston}, K.~J. and {Kislyuk}, V.~S. and {Lestrade}, J.~F. and {Morrison}, L.~V. and {Platais}, I. and {R{\"o}ser}, S. and {Schilbach}, E. and {Tucholke}, H.-J. and {de Vegt}, C. and {Vondrak}, J. and {Arias}, F. and {Gontier}, A.~M. and {Arenou}, F. and {Brosche}, P. and {Florkowski}, D.~R. and {Garrington}, S.~T. and {Kozhurina-Platais}, V. and {Preston}, R.~A. and {Ron}, C. and {Rybka}, S.~P. and {Scholz}, R.-D. and {Zacharias}, N.},
        title = "{The HIPPARCOS catalogue as a realisation of the extragalactic reference system}",
      journal = {\aap},
         year = 1997,
        month = jul,
       volume = {323},
        pages = {620-633},
       adsurl = {https://ui.adsabs.harvard.edu/abs/1997A&A...323..620K}
}

@article{ElBadry2025,
   title={How to use Gaia parallaxes for stars with poor astrometric fits},
   volume={8},
   ISSN={2565-6120},
   url={http://dx.doi.org/10.33232/001c.138448},
   DOI={10.33232/001c.138448},
   journal={The Open Journal of Astrophysics},
   publisher={Maynooth University},
   author={El-Badry, Kareem},
   year={2025},
   month=May }

@ARTICLE{2023A&A...672A..82L,
       author = {{Leclerc}, A. and {Babusiaux}, C. and {Arenou}, F. and {van Leeuwen}, F. and {Bonnefoy}, M. and {Delfosse}, X. and {Forveille}, T. and {Le Bouquin}, J.-B. and {Rodet}, L.},
        title = "{Combining HIPPARCOS and Gaia data for the study of binaries: The BINARYS tool}",
      journal = {\aap},
         year = 2023,
        month = apr,
       volume = {672},
          eid = {A82},
        pages = {A82},
          doi = {10.1051/0004-6361/202244144},
archivePrefix = {arXiv},
       eprint = {2209.04210},
 primaryClass = {astro-ph.SR},
       adsurl = {https://ui.adsabs.harvard.edu/abs/2023A&A...672A..82L}
}

@inproceedings{seabold2010statsmodels,
  title={statsmodels: Econometric and statistical modeling with python},
  author={Seabold, Skipper and Perktold, Josef},
  booktitle={9th Python in Science Conference},
  year={2010}
}

@article{FPR-DPACP-196,
author = {{Gaia Collaboration} and {Schultheis}, M. and {et al.}},
title = "{Gaia Focused Product Release: Spatial distribution of two diffuse interstellar bands}",
      journal = {\aap},
         year = 2023,
        month = dec,
       volume = {680},
          eid = {A38},
        pages = {A38},
          doi = {10.1051/0004-6361/202347103},
archivePrefix = {arXiv},
       eprint = {2310.06175},
 primaryClass = {astro-ph.GA},
       adsurl = {https://ui.adsabs.harvard.edu/abs/2023A&A...680A..38G}
}

@article{EDR3-DPACP-126,
       author = {{Fabricius}, C. and {Luri}, X. and {Arenou}, F. and {Babusiaux}, C. and {Helmi}, A. and {Muraveva}, T. and {Reyl{\'e}}, C. and {Spoto}, F. and {Vallenari}, A. and {Antoja}, T. and {Balbinot}, E. and {Barache}, C. and {Bauchet}, N. and {Bragaglia}, A. and {Busonero}, D. and {Cantat-Gaudin}, T. and {Carrasco}, J.~M. and {Diakit{\'e}}, S. and {Fabrizio}, M. and {Figueras}, F. and {Garcia-Gutierrez}, A. and {Garofalo}, A. and {Jordi}, C. and {Kervella}, P. and {Khanna}, S. and {Leclerc}, N. and {Licata}, E. and {Lambert}, S. and {Marrese}, P.~M. and {Masip}, A. and {Ramos}, P. and {Robichon}, N. and {Robin}, A.~C. and {Romero-G{\'o}mez}, M. and {Rubele}, S. and {Weiler}, M.},
title = "{Gaia Early Data Release 3. Catalogue validation}",
journal = {\aap},
year = 2021,
month = may,
volume = {649},
eid = {A5},
pages = {A5},
doi = {10.1051/0004-6361/202039834},
archivePrefix = {arXiv},
eprint = {2012.06242},
primaryClass = {astro-ph.GA},
adsurl = {https://ui.adsabs.harvard.edu/abs/2021A&A...649A...5F}
}

@article{DR2-DPACP-38,
	Adsurl = {https://ui.adsabs.harvard.edu/abs/2018A&A...616A...9L},
	Archiveprefix = {arXiv},
	Author = {{Luri}, X. and {Brown}, A.~G.~A. and {Sarro}, L.~M. and {Arenou}, F. and {Bailer-Jones}, C.~A.~L. and {Castro-Ginard}, A. and {de Bruijne}, J. and {Prusti}, T. and {Babusiaux}, C. and {Delgado}, H.~E.},
	Doi = {10.1051/0004-6361/201832964},
	Eid = {A9},
	Eprint = {1804.09376},
	Journal = {\aap},
	Month = aug,
	Pages = {A9},
	Primaryclass = {astro-ph.IM},
	Title = {{Gaia Data Release 2. Using Gaia parallaxes}},
	Volume = {616},
	Year = 2018}

@inproceedings{2005ASPC..347...29T,
	Adsurl = {http://adsabs.harvard.edu/abs/2005ASPC..347...29T},
	Author = {{Taylor}, M.~B.},
	Booktitle = {Astronomical Data Analysis Software and Systems XIV},
	Editor = {{Shopbell}, P. and {Britton}, M. and {Ebert}, R.},
	Month = dec,
	Pages = {29},
	Series = {Astronomical Society of the Pacific Conference Series},
	Title = {{TOPCAT \& STIL: Starlink Table/VOTable Processing Software}},
	Volume = 347,
	Year = 2005}

@article{1995A&A...304...52A,
	Adsurl = {http://cdsads.u-strasbg.fr/abs/1995A%26A...304...52A},
	Author = {{Arenou}, F. and {Lindegren}, L. and {Froeschle}, M. and {Gomez}, A.~E. and {Turon}, C. and {Perryman}, M.~A.~C. and {Wielen}, R.},
	Journal = {\aap},
	Month = dec,
	Title = {{Zero-point and external errors of HIPPARCOS parallaxes}},
	Volume = 304,
	Year = 1995}

@article{2014ApJ...790..127B,
	Adsurl = {http://adsabs.harvard.edu/abs/2014ApJ...790..127B},
	Archiveprefix = {arXiv},
	Author = {{Bovy}, J. and {Nidever}, D.~L. and {Rix}, H.-W. and {Girardi}, L. and {Zasowski}, G. and {Chojnowski}, S.~D. and {Holtzman}, J. and {Epstein}, C. and {Frinchaboy}, P.~M. and {Hayden}, M.~R. and {Rodrigues}, T.~S. and {Majewski}, S.~R. and {Johnson}, J.~A. and {Pinsonneault}, M.~H. and {Stello}, D. and {Allende Prieto}, C. and {Andrews}, B. and {Basu}, S. and {Beers}, T.~C. and {Bizyaev}, D. and {Burton}, A. and {Chaplin}, W.~J. and {Cunha}, K. and {Elsworth}, Y. and {Garc{\'{\i}}a}, R.~A. and {Garc{\'{\i}}a-Her{\'n}andez}, D.~A. and {Garc{\'{\i}}a P{\'e}rez}, A.~E. and {Hearty}, F.~R. and {Hekker}, S. and {Kallinger}, T. and {Kinemuchi}, K. and {Koesterke}, L. and {M{\'e}sz{\'a}ros}, S. and {Mosser}, B. and {O'Connell}, R.~W. and {Oravetz}, D. and {Pan}, K. and {Robin}, A.~C. and {Schiavon}, R.~P. and {Schneider}, D.~P. and {Schultheis}, M. and {Serenelli}, A. and {Shetrone}, M. and {Silva Aguirre}, V. and {Simmons}, A. and {Skrutskie}, M. and {Smith}, V.~V. and {Stassun}, K. and {Weinberg}, D.~H. and {Wilson}, J.~C. and {Zamora}, O.},
	Doi = {10.1088/0004-637X/790/2/127},
	Eid = {127},
	Eprint = {1405.1032},
	Journal = {\apj},
	Month = aug,
	Pages = {127},
	Title = {{The APOGEE Red-clump Catalog: Precise Distances, Velocities, and High-resolution Elemental Abundances over a Large Area of the Milky Way's Disk}},
	Volume = 790,
	Year = 2014}

@article{2014PASP..126..711B,
	Adsurl = {https://ui.adsabs.harvard.edu/abs/2014PASP..126..711B},
	Archiveprefix = {arXiv},
	Author = {{Bohlin}, Ralph C. and {Gordon}, Karl D. and {Tremblay}, P. -E.},
	Doi = {10.1086/677655},
	Eprint = {1406.1707},
	Journal = {\pasp},
	Month = aug,
	Number = {942},
	Pages = {711},
	Primaryclass = {astro-ph.IM},
	Title = {{Techniques and Review of Absolute Flux Calibration from the Ultraviolet to the Mid-Infrared}},
	Volume = {126},
	Year = 2014}

@article{2020A&A...640A...1C,
	Adsurl = {https://ui.adsabs.harvard.edu/abs/2020A&A...640A...1C},
	Archiveprefix = {arXiv},
	Author = {{Cantat-Gaudin}, T. and {Anders}, F. and {Castro-Ginard}, A. and {Jordi}, C. and {Romero-G{\'o}mez}, M. and {Soubiran}, C. and {Casamiquela}, L. and {Tarricq}, Y. and {Moitinho}, A. and {Vallenari}, A. and {Bragaglia}, A. and {Krone-Martins}, A. and {Kounkel}, M.},
	Doi = {10.1051/0004-6361/202038192},
	Eid = {A1},
	Eprint = {2004.07274},
	Journal = {\aap},
	Month = aug,
	Pages = {A1},
	Primaryclass = {astro-ph.GA},
	Title = {{Painting a portrait of the Galactic disc with its stellar clusters}},
	Volume = {640},
	Year = 2020}

@ARTICLE{2009ARA&A..47..481A,
   author = {{Asplund}, M. and {Grevesse}, N. and {Sauval}, A.~J. and {Scott}, P.
        },
    title = "{The Chemical Composition of the Sun}",
  journal = {\araa},
archivePrefix = "arXiv",
   eprint = {0909.0948},
 primaryClass = "astro-ph.SR",
     year = 2009,
    month = sep,
   volume = 47,
    pages = {481-522},
      doi = {10.1146/annurev.astro.46.060407.145222},
   adsurl = {http://cdsads.u-strasbg.fr/abs/2009ARA%26A..47..481A}
}

@INPROCEEDINGS{2016ASPC..503..211H,
       author = {{Heap}, S.~R. and {Lindler}, D.},
        title = "{From Hubble's Next Generation Spectral Library (NGSL) to Absolute Fluxes}",
    booktitle = {The Science of Calibration},
         year = 2016,
       editor = {{Deustua}, S. and {Allam}, S. and {Tucker}, D. and {Smith}, J.~A.},
       series = {Astronomical Society of the Pacific Conference Series},
       volume = {503},
        month = may,
        pages = {211},
       adsurl = {https://ui.adsabs.harvard.edu/abs/2016ASPC..503..211H}
}

@ARTICLE{2021MNRAS.506.2269E,
       author = {{El-Badry}, Kareem and {Rix}, Hans-Walter and {Heintz}, Tyler M.},
        title = "{A million binaries from Gaia eDR3: sample selection and validation of Gaia parallax uncertainties}",
      journal = {\mnras},
         year = 2021,
        month = sep,
       volume = {506},
       number = {2},
        pages = {2269-2295},
          doi = {10.1093/mnras/stab323},
archivePrefix = {arXiv},
       eprint = {2101.05282},
 primaryClass = {astro-ph.SR},
       adsurl = {https://ui.adsabs.harvard.edu/abs/2021MNRAS.506.2269E}
}

@ARTICLE{DR3-DPACP-185,
	author = {{Gaia Collaboration} and {Vallenari}, A. and {Brown}, A.~G.~A. and {Prusti}, T. and {de Bruijne}, J.~H.~J. and {Arenou}, F. and {et al.}},
	title = "{Gaia Data Release 3. Summary of the content and survey properties}",
	journal = {\aap},
	year = 2023,
	month = jun,
	volume = {674},
	eid = {A1},
	pages = {A1},
	doi = {10.1051/0004-6361/202243940},
	archivePrefix = {arXiv},
	eprint = {2208.00211},
	primaryClass = {astro-ph.GA},
	adsurl = {https://ui.adsabs.harvard.edu/abs/2023A&A...674A...1G}
}

@ARTICLE{DR3-DPACP-164,
	author = {{Holl}, B. and {Fabricius}, C. and {Portell}, J. and {Lindegren}, L. and {Panuzzo}, P. and {et al.}},
	title = "{Gaia Data Release 3. Gaia scan-angle-dependent signals and spurious periods}",
	journal = {\aap},
	year = 2023,
	month = jun,
	volume = {674},
	eid = {A25},
	pages = {A25},
	doi = {10.1051/0004-6361/202245353},
	archivePrefix = {arXiv},
	eprint = {2212.11971},
	primaryClass = {astro-ph.IM},
	adsurl = {https://ui.adsabs.harvard.edu/abs/2023A&A...674A..25H}
}

@ARTICLE{DR3-DPACP-127,
	author = {{Babusiaux}, C. and {Fabricius}, C. and {Khanna}, S. and {Muraveva}, T. and {Reyl{\'e}}, C. and {et al.}},
	title = "{Gaia Data Release 3. Catalogue validation}",
	journal = {\aap},
	year = 2023,
	month = jun,
	volume = {674},
	eid = {A32},
	pages = {A32},
	doi = {10.1051/0004-6361/202243790},
	archivePrefix = {arXiv},
	eprint = {2206.05989},
	primaryClass = {astro-ph.SR},
	adsurl = {https://ui.adsabs.harvard.edu/abs/2023A&A...674A..32B}
}

@ARTICLE{DR3-DPACP-144,
	author = {{Gaia Collaboration} and {Schultheis}, M. and {Zhao}, H. and {Zwitter}, T. and {Marshall}, D.~J. and {Drimmel}, R. and {et al.}},
	title = "{Gaia Data Release 3. Exploring and mapping the diffuse interstellar band at 862 nm}",
	journal = {\aap},
	year = 2023,
	month = jun,
	volume = {674},
	eid = {A40},
	pages = {A40},
	doi = {10.1051/0004-6361/202243283},
	archivePrefix = {arXiv},
	eprint = {2206.05536},
	primaryClass = {astro-ph.GA},
	adsurl = {https://ui.adsabs.harvard.edu/abs/2023A&A...674A..40G}
}

@ARTICLE{DR3-DPACP-101,
	author = {{Gaia Collaboration} and {Bailer-Jones}, C.~A.~L. and {Teyssier}, D. and {Delchambre}, L. and {Ducourant}, C. and {Garabato}, D. and {et al.}},
	title = "{Gaia Data Release 3. The extragalactic content}",
	journal = {\aap},
	year = 2023,
	month = jun,
	volume = {674},
	eid = {A41},
	pages = {A41},
	doi = {10.1051/0004-6361/202243232},
	archivePrefix = {arXiv},
	eprint = {2206.05681},
	primaryClass = {astro-ph.GA},
	adsurl = {https://ui.adsabs.harvard.edu/abs/2023A&A...674A..41G}
}

@ARTICLE{2022ApJ...934..150L,
       author = {{Libralato}, Mattia and {Bellini}, Andrea and {Vesperini}, Enrico and {Piotto}, Giampaolo and {Milone}, Antonino P. and {van der Marel}, Roeland P. and {Anderson}, Jay and {Aparicio}, Antonio and {Barbuy}, Beatriz and {Bedin}, Luigi R. and {Borsato}, Luca and {Cassisi}, Santi and {Dalessandro}, Emanuele and {Ferraro}, Francesco R. and {King}, Ivan R. and {Lanzoni}, Barbara and {Nardiello}, Domenico and {Ortolani}, Sergio and {Sarajedini}, Ata and {Sohn}, Sangmo Tony},
        title = "{The Hubble Space Telescope UV Legacy Survey of Galactic Globular Clusters. XXIII. Proper-motion Catalogs and Internal Kinematics}",
      journal = {\apj},
         year = 2022,
        month = aug,
       volume = {934},
       number = {2},
          eid = {150},
        pages = {150},
          doi = {10.3847/1538-4357/ac7727},
archivePrefix = {arXiv},
       eprint = {2206.09924},
 primaryClass = {astro-ph.GA},
       adsurl = {https://ui.adsabs.harvard.edu/abs/2022ApJ...934..150L}
}

@ARTICLE{2024A&A...686A..42H,
author = {{Hunt}, Emily L. and {Reffert}, Sabine},
title = "{Improving the open cluster census. III. Using cluster masses, radii, and dynamics to create a cleaned open cluster catalogue}",
journal = {\aap},
year = 2024,
month = jun,
volume = {686},
eid = {A42},
pages = {A42},
doi = {10.1051/0004-6361/202348662},
archivePrefix = {arXiv},
eprint = {2403.05143},
primaryClass = {astro-ph.GA},
adsurl = {https://ui.adsabs.harvard.edu/abs/2024A&A...686A..42H}
}

@article{DR4-DPACP-204,
	author = {{Mints}, A. and {et al.}},
	title = "{Gaia Data Release 4: Crowded Field Image Analysis}",
	year = 2026,
	journal = {in prep.}
}

@article{DR4-DPACP-237,
	author = {{Creevey}, O. and {et al.}},
	title = "{Gaia Data Release 4: The astrophysical parameters}",
	year = 2026,
	journal = {in prep.}
}

@article{DR4-DPACP-297,
	author = {{Gaia Collaboration} and {et al.}},
	title = "{Gaia Data Release 4: content and properties}",
	year = 2026,
	journal = {in prep.}
}

@article{DR4-DPACP-273,
	author = {{Jamal}, S. and {Bailer-Jones}, C. and {et al.}},
	title = "{The Discrete Source Classifier (DSC)}",
	year = 2026,
	journal = {in prep.}
}

@article{DR4-DPACP-206,
	author = {{Galluccio}, L. and {et al.}},
	title = "{Gaia Data Release 4: A catalogue of sources around quasars for the discovery of strong gravitational lensing systems}",
	year = 2026,
	journal = {in prep.}
}

@article{DR4-DPACP-207,
	author = {{Lindegren}, L. and {et al.}},
	title = "{Gaia Data Release 4: A tentative recipy for the parallax bias versus magnitude, colour, and position}",
	year = 2026,
	journal = {in prep.}
}

@article{DR4-DPACP-208,
	author = {{Hernandez}, J. and {et al.}},
	title = "{Gaia Data Release 4: The astrometric solution}",
	year = 2026,
	journal = {in prep.}
}

@article{DR4-DPACP-223,
	author = {{Sahlmann}, J. and {et al.}},
	title = "{Gaia Data Release 4: Astrometric orbit determination for exoplanet discovery}",
	year = 2026,
	journal = {in prep.}
}

@article{DR4-DPACP-240,
	author = {{Blomme}, R. and {et al.}},
	title = "{Gaia Data Release 4: Epoch RVS spectra and radial velocities}",
	year = 2026,
	journal = {in prep.}
}

@article{DR4-DPACP-241,
	author = {{Sartoretti}, P. and {et al.}},
	title = "{Gaia Data Release 4: Derivation and publication of RVS data products}",
	year = 2026,
	journal = {in prep.}
}

@article{DR4-DPACP-244,
	author = {{Gavras}, P. and {et al.}},
	title = "{Gaia Data Release 4: General variability detection}",
	year = 2026,
	journal = {in prep.}
}

@article{DR4-DPACP-245,
	author = {{Heiter}, U. and {et al.}},
	title = "{Gaia Data Release 4: Apsis validation.}",
	year = 2026,
	journal = {in prep.}
}

@article{DR4-DPACP-249,
	author = {{Katz}, D. and {et al.}},
	title = "{Gaia Data Release 4: Properties and validation of the radial velocities}",
	year = 2026,
	journal = {in prep.}
}

@article{DR4-DPACP-216,
	author = {{Arenou}, F. and {et al.}},
	title = "{Gaia Data Release 4: Astrometric binaries}",
	year = 2026,
	journal = {in prep.}
}

@article{DR4-DPACP-250,
	author = {{Audard}, M. and {et al.}},
	title = "{Gaia Data Release 4: Young Stellar Objects}",
	year = 2026,
	journal = {in prep.}
}

@article{DR4-DPACP-251,
	author = {{Wyrzykowski}, {\L}. and {et al.}},
	title = "{Gaia Data Release 4: Microlensing Events from All Over the Sky with Photometry, Astrometry, and Lens Masses}",
	year = 2026,
	journal = {in prep.}
}

@article{DR4-DPACP-254,
	author = {{Mowlavi}, N. and {et al.}},
	title = "{Gaia Data Release 4: Long Period Variables}",
	year = 2026,
	journal = {in prep.}
}

@article{DR4-DPACP-255,
	author = {{Eyer}, L. and {et al.}},
	title = "{Gaia Data Release 4: Summary of the variability processing and analysis}",
	year = 2026,
	journal = {in prep.}
}

@article{DR4-DPACP-256,
	author = {{Binnenfeld}, A. and {et al.}},
	title = "{Gaia Data Release 4: Exoplanetary transits}",
	year = 2026,
	journal = {in prep.}
}

@article{DR4-DPACP-258,
	author = {{Chornay}, N. and {et al.}},
	title = "{Gaia Data Release 4: Variable Source Classification Methods and Results}",
	year = 2026,
	journal = {in prep.}
}

@article{DR4-DPACP-264,
	author = {{Ceraj}, L. and {et al.}},
	title = "{Gaia Data Release 4: Eclipsing binary processing. Paper 2.}",
	year = 2026,
	journal = {in prep.}
}

@article{DR4-DPACP-266,
	author = {{Pawlak}, M. and {et al.}},
	title = "{Gaia Data Release 4: Compact companions}",
	year = 2026,
	journal = {in prep.}
}

@article{DR4-DPACP-267,
	author = {{Carnerero}, M.~I. and {et al.}},
	title = "{Gaia Data Release 4: The second Gaia catalogue of variable active galactic nuclei}",
	year = 2026,
	journal = {in prep.}
}

@article{DR4-DPACP-270,
	author = {{Damerdji}, Y. and {et al.}},
	title = "{Gaia Data Release 4: Spectroscopic multiple star processing}",
	year = 2026,
	journal = {in prep.}
}

@article{DR4-DPACP-271,
	author = {{Galluccio}, L. and {et al.}},
	title = "{Gaia Data Release 4: Reflectance spectra and taxonomy of Solar System small bodies}",
	year = 2026,
	journal = {in prep.}
}

@article{DR4-DPACP-272,
	author = {{Cellino}, A. and {et al.}},
	title = "{Gaia Data Release 4: Physical properties of small Solar System bodies from G, BP, and RP photometry}",
	year = 2026,
	journal = {in prep.}
}

@article{DR4-DPACP-274,
	author = {{Clementini}, G. and {et al.}},
	title = "{Gaia Data Release 4: Specific processing and validation of all-sky RR Lyrae and Cepheid stars - The RR Lyrae sample}",
	year = 2026,
	journal = {in prep.}
}

@article{DR4-DPACP-275,
	author = {{Ripepi}, V. and {et al.}},
	title = "{Gaia Data Release 4: Specific processing and validation of all-sky RR Lyrae and Cepheid stars - The Cepheid sample}",
	year = 2026,
	journal = {in prep.}
}

@article{DR4-DPACP-276,
	author = {{Leccia}, S. and {et al.}},
	title = "{Gaia Data Release 4: Specific processing and validation of pre-main sequence oscillators}",
	year = 2026,
	journal = {in prep.}
}

@article{DR4-DPACP-281,
	author = {{Evans}, D.W. and {et al.}},
	title = "{Gaia Data Release 4: Photometric calibrations and catalogue}",
	year = 2026,
	journal = {in prep.}
}

@article{DR4-DPACP-282,
	author = {{De Angeli}, F. and {et al.}},
	title = "{Gaia Data Release 4: BP/RP spectra calibration and catalogue}",
	year = 2026,
	journal = {in prep.}
}

@article{DR4-DPACP-283,
	author = {{Harrison}, D.L. and {et al.}},
	title = "{Gaia Data Release 4: Source environment analysis}",
	year = 2026,
	journal = {in prep.}
}

@article{DR4-DPACP-286,
	author = {{Bellazzini}, M. and {et al.}},
	title = "{Gaia Data Release 4: Synthetic photometry from Gaia BP/RP spectra and the Gaia-DR4 Synthetic Photometry Catalogue}",
	year = 2026,
	journal = {in prep.}
}

@article{DR4-DPACP-287,
	author = {{Montegriffo}, P. and {et al.}},
	title = "{Gaia Data Release 4: External calibration of BP/RP low-resolution spectroscopic data}",
	year = 2026,
	journal = {in prep.}
}

@article{DR4-DPACP-288,
	author = {{Busso}, G. and {et al.}},
	title = "{Gaia Data Release 4: Preprocessing of the BP/RP spectra}",
	year = 2026,
	journal = {in prep.}
}

@article{DR4-DPACP-291,
	author = {{Merc}, J. and {Gavras}, P. and {Rimoldini}, L. and {Eyer}, L. and {et al.}},
	title = "{Gaia Data Release 4: Processing and validation of symbiotic star candidates}",
	year = 2026,
	journal = {in prep.}
}

@ARTICLE{DR4-DPACP-195,
        author = {{Rowell}, N. and {Davidson}, M. and {Hambly}, N.~C. and {Lindegren}, L. and {Casta{\~n}eda}, J. and {Fabricius}, C. and {Hern{\'a}ndez}, J. and {Evans}, D.~W.},
        title = "{Gaia Data Release 4: Modelling of drift-scan-related effects in Gaia's point spread function}",
        journal = {\aap},
        year = 2026,
        month = apr,
        volume = {708},
        eid = {A174},
        pages = {A174},
        doi = {10.1051/0004-6361/202558618},
        archivePrefix = {arXiv},
        eprint = {2602.20906},
        primaryClass = {astro-ph.IM},
        adsurl = {https://ui.adsabs.harvard.edu/abs/2026A&A...708A.174R}
}

@article{DR4-DPACP-300,
	author = {{Siopis}, C. and {et al.}},
	title = "{Gaia Data Release 4: Eclipsing Binaries}",
	year = 2026,
	journal = {in prep.}
}

@article{DR4-DPACP-299,
	author = {{Dsilva}, K. and {et al.}},
	title = "{Gaia DR4: Resolved pairs}",
	year = 2026,
	journal = {in prep.}
}

@MISC{2026gdr4.reptE...1D,
       author = {{de Bruijne}, J. and {et al.}},
        title = "{Gaia DR4 documentation Chapter 1: Introduction}",
 howpublished = {Gaia DR4 documentation, European Space Agency; Gaia Data Processing and Analysis Consortium. Online at \url{https://gea.esac.esa.int/archive/documentation/GDR4/Introduction/chap_cu0int/index.html}, id. 1},
         year = 2026,
        month = dec,
          eid = {1},
        pages = {60},
       adsurl = {https://ui.adsabs.harvard.edu/abs/2026gdr4.reptE...1D}
}

@MISC{2026dr4reptE...3C,
       author = {{Casta{\~n}eda}, J. and {et al.}},
        title = "{Gaia DR4 documentation Chapter 3: Pre-processing}",
 howpublished = {Gaia DR4 documentation, European Space Agency; Gaia Data Processing and Analysis Consortium. Online at \url{https://gea.esac.esa.int/archive/documentation/GDR4/Data_processing/chap_cu3pre/index.html}, id. 3},
         year = 2026,
        month = dec,
          eid = {3},
        pages = {3},
       adsurl = {https://ui.adsabs.harvard.edu/abs/2026gdr4reptE...3C}
}

@MISC{2026dr4reptE...5B,
       author = {{Busso}, G. and {et al.}},
        title = "{Gaia DR4 documentation Chapter 5: Photometric data}",
 howpublished = {Gaia DR4 documentation, European Space Agency; Gaia Data Processing and Analysis Consortium. Online at \url{https://gea.esac.esa.int/archive/documentation/GDR4/Data_processing/chap_cu5pho/index.html}, id. 5},
         year = 2026,
        month = dec,
          eid = {5},
        pages = {5},
       adsurl = {https://ui.adsabs.harvard.edu/abs/2026gdr4reptE...5B}
}

@MISC{2026dr4reptE...6S,
       author = {{Sartoretti}, P. and {et al.}},
        title = "{Gaia DR4 documentation Chapter 6: Spectroscopy}",
 howpublished = {Gaia DR4 documentation, European Space Agency; Gaia Data Processing and Analysis Consortium. Online at \url{https://gea.esac.esa.int/archive/documentation/GDR4/Data_processing/chap_cu6spe/index.html}, id. 6},
         year = 2026,
        month = dec,
          eid = {6},
        pages = {6},
       adsurl = {https://ui.adsabs.harvard.edu/abs/2026gdr4.reptE...6S}
}

@MISC{2026gdr4.reptE..11A,
       author = {{Arenou}, F. and {et al.}},
        title = "{Gaia DR4 documentation Chapter 11: Non-single stars}",
 howpublished = {Gaia DR4 documentation, European Space Agency; Gaia Data Processing and Analysis Consortium. Online at \url{https://gea.esac.esa.int/archive/documentation/GDR4/Data_analysis/chap_cu4nss/index.html}, id. 11},
         year = 2026,
        month = dec,
          eid = {11},
        pages = {11},
       adsurl = {https://ui.adsabs.harvard.edu/abs/2026gdr4.reptE..11A}
}

@MISC{2026gdr4.reptE..14G,
       author = {{Galluccio}, L. and {et al.}},
        title = "{Gaia DR4 documentation Chapter 14: Environment of quasars}",
 howpublished = {Gaia DR4 documentation, European Space Agency; Gaia Data Processing and Analysis Consortium. Online at \url{https://gea.esac.esa.int/archive/documentation/GDR4/Data_analysis/chap_cu4eoenv/index.html}, id. 14},
         year = 2026,
        month = dec,
          eid = {14},
        pages = {14},
       adsurl = {https://ui.adsabs.harvard.edu/abs/2026gdr4.reptE..14G}
}

@MISC{2026gdr4.reptE..15A,
       author = {{Audard}, M. and {Eyer}, L. and {et al.}},
        title = "{Gaia DR4 documentation Chapter 15: Variability}",
 howpublished = {Gaia DR4 documentation, European Space Agency; Gaia Data Processing and Analysis Consortium. Online at \url{https://gea.esac.esa.int/archive/documentation/GDR4/Data_analysis/chap_cu7var/index.html}, id. 15},
         year = 2026,
        month = dec,
          eid = {15},
        pages = {15},
       adsurl = {https://ui.adsabs.harvard.edu/abs/2026gdr4.reptE..15A},
}

@MISC{2026gdr4.reptE..16U,
       author = {{Ulla}, A. and {et al.}},
        title = "{Gaia DR4 documentation Chapter 16: Astrophysical parameters}",
 howpublished = {Gaia DR4 documentation, European Space Agency; Gaia Data Processing and Analysis Consortium. Online at \url{https://gea.esac.esa.int/archive/documentation/GDR4/Data_analysis/chap_cu8par/index.html}, id. 16},
         year = 2026,
        month = dec,
          eid = {16},
        pages = {16},
       adsurl = {https://ui.adsabs.harvard.edu/abs/2026gdr4.reptE..16U}
}

@MISC{2026gdr4.reptE..22F,
       author = {{Fabricius}, C. and {et al.}},
        title = "{Gaia DR4 documentation Chapter 22: Catalogue statistics and plots}",
 howpublished = {Gaia DR4 documentation, European Space Agency; Gaia Data Processing and Analysis Consortium. Online at \url{https://gea.esac.esa.int/archive/documentation/GDR4/Catalogue_consolidation/chap_cu9gat/index.html}, id. 22},
         year = 2026,
        month = dec,
          eid = {22},
        pages = {22},
       adsurl = {https://ui.adsabs.harvard.edu/abs/2026gdr4.reptE..22F}
}

\begin{appendix}

\onecolumn
\section{Table of  acronyms}
\tabref{tab:acronyms} contains a list of acronyms used in the paper.
\begin{longtable}{ll}

\caption{List of acronyms}\\
\label{tab:acronyms}\\ 
\hline\hline
Acronym  & Description  \\
\hline
\endfirsthead
\caption{continued.}\\
\hline 
Acronym & Description \\
\hline
\endhead
\hline
\endfoot
AF&Astrometric Field (in Astro) \\
AGIS&Astrometric Global Iterative Solution \\
AP&Astrophysical Parameter \\
BP&Blue Photometer \\
CCD&Charge-Coupled Device \\
CF&Crowded Field \\
DIB&Diffuse Interstellar Band \\
DPAC&Data Processing and Analysis Consortium \\
DR3&Gaia Data Release 3 \\
DR4&Gaia Data Release 4 \\
DSC&Discrete Source Classifier \\
FLAME&Final Luminosity, Age, and Mass Estimator \\
GC&Globular Cluster \\
GOG&Gaia Object Generator \\
GSP-Phot&Generalised Stellar Parametrizer PHOTometry \\
GSP-Spec&Generalised Stellar Parametrizer SPECtroscopy \\
HEALPix&Hierarchical Equal-Area iso-Latitude Pixelisation \\
HST&Hubble Space Telescope \\
IDU&Intermediate Data Update \\
ISM&InterStellar Medium \\
JPL&Jet Propulsion Laboratory (DE ephemerides) \\
LMC&Large Magellanic Cloud\\
\new{LOWESS}&\new{Locally Weighted Scatterplot Smoothing} \\
LSF&Line Spread Function \\
MAD&Median Absolute Deviation \\
MPC&Minor Planet Center \\
NGC&New General Catalogue  \\
NSS&Non-Single Star \\
OA&Outlier Analysis \\
OC&Open Cluster \\
PhotPipe&Photometric Pipeline \\ 
pwl&Pseudo-wavelength \\
QSO&Quasi-Stellar Object \\
RP&Red Photometer \\
RUWE&Re-normalised UWE \\
RVS&Radial Velocity Spectrometer \\
SB2&Double-lined Spectroscopic Binary \\
SDSS&Sloan Digital Sky Survey \\
SEAPipe&Source Environment Analysis Pipeline \\
SGR&Sagittarius\\
SIF&Service Interface Function \\
SM&Sky Mapper \\
SMC&Small Magellanic Cloud\\
SSO&Solar-System Object \\
TGE&Total Galactic Extinction \\
UCA&Unsupervised Classification Analysis \\
UCD&Ultra-Cool Dwarf \\
UWE&Unit-Weight Error \\
VIM&Variability-Induced Mover \\
XP&Shortcut for BP and/or RP  \\
\end{longtable} 

\FloatBarrier
\twocolumn
\end{appendix}

\end{document}